\documentclass[10pt,twocolumn,letterpaper]{article}

\usepackage{preprint}

\usepackage{booktabs,array,graphicx,xcolor,placeins}
\definecolor{EWgreen}{HTML}{166534}
\definecolor{EWred}{HTML}{A61B1B}
\definecolor{EWgray}{HTML}{4B5563}
\newcommand{\EWdown}{\ensuremath{\downarrow}}
\newcommand{\EWup}{\ensuremath{\uparrow}}
\newcommand{\EWgain}[1]{\textcolor{EWgreen}{#1}}
\newcommand{\EWloss}[1]{\textcolor{EWred}{#1}}
\newcommand{\EWneutral}[1]{\textcolor{EWgray}{#1}}
\newcommand{\EWbest}[1]{\textcolor{EWgreen}{#1}}
\newcommand{\EWcell}[2]{\begin{tabular}[c]{@{}c@{}}#1\\[-1pt]{\scriptsize #2}\end{tabular}}
\newcommand{\EWhead}[2]{\begin{tabular}[c]{@{}c@{}}\textbf{#1}\\#2\end{tabular}}
\newcommand{\EWtablesize}{\small}

\usepackage{pgfplots}
\pgfplotsset{compat=1.18}
 
\definecolor{linkblue}{rgb}{0.21,0.49,0.74}
\usepackage[pagebackref,breaklinks,colorlinks,allcolors=linkblue]{hyperref}
\hypersetup{
  pdftitle={EditableWorlds: Editing Infinite Diffusion Worlds Without Retraining},
  pdfauthor={Vardhan Dongre, Chirag Jitendra Chandnani, Songwen Chen, Ryan A. Rossi, John Reid, Dilek Hakkani-Tür}
}
\newcommand{\method}{\textsc{EditableWorlds}\xspace}

\title{\textbf{EditableWorlds:\\ Editing Infinite Diffusion Worlds Without Retraining}}

\author{Vardhan Dongre$^{1,*}$ \quad
Chirag Jitendra Chandnani$^{1,*}$ \quad
Songwen Chen$^{1}$\\[2pt]
Ryan A. Rossi$^{2}$ \quad
John Reid$^{1}$ \quad
Dilek Hakkani-T\"ur$^{1}$\\[6pt]
\normalsize $^{1}$University of Illinois Urbana-Champaign \qquad $^{2}$Zillow\\[2pt]
\normalsize $^{*}$Equal contribution}
\date{}

\begin{document}
\maketitle
\begin{abstract}

Diffusion models can generate large and diverse worlds, but making persistent edits to specific regions remains difficult. We introduce EditableWorlds, a training-free framework for making local, persistent edits to diffusion-generated worlds using natural language. EditableWorlds represents a world with a seed and an ordered edit history. It updates the desired region while reusing unaffected content and recomputing only the parts needed for the edit. In terrain experiments, EditableWorlds meets the fidelity criterion against full regeneration on the four scored edit families and roughly halves the median boundary score of feathered pasting. In terrain comparisons, EditableWorlds preserves every pixel outside the edit footprint, while full regeneration changes a median of 96.7\% of those pixels by at least one metre. Replay matches from-scratch output in all 100 tested edit histories. Local updates regenerate about 81\% to 99\% fewer windows than full regeneration across the tested edit sizes. We also study the trade-off between following an edit closely and preserving the character of the generated terrain. We extend the approach to a Stable Diffusion canvas and use edited Minecraft worlds to study embodied-agent learning. EditableWorlds offers a practical way to create and modify persistent worlds without retraining the underlying model.

\end{abstract}
 \section{Introduction}
\label{sec:intro}
\begin{figure}
    \centering
    \includegraphics[width=0.8\linewidth]{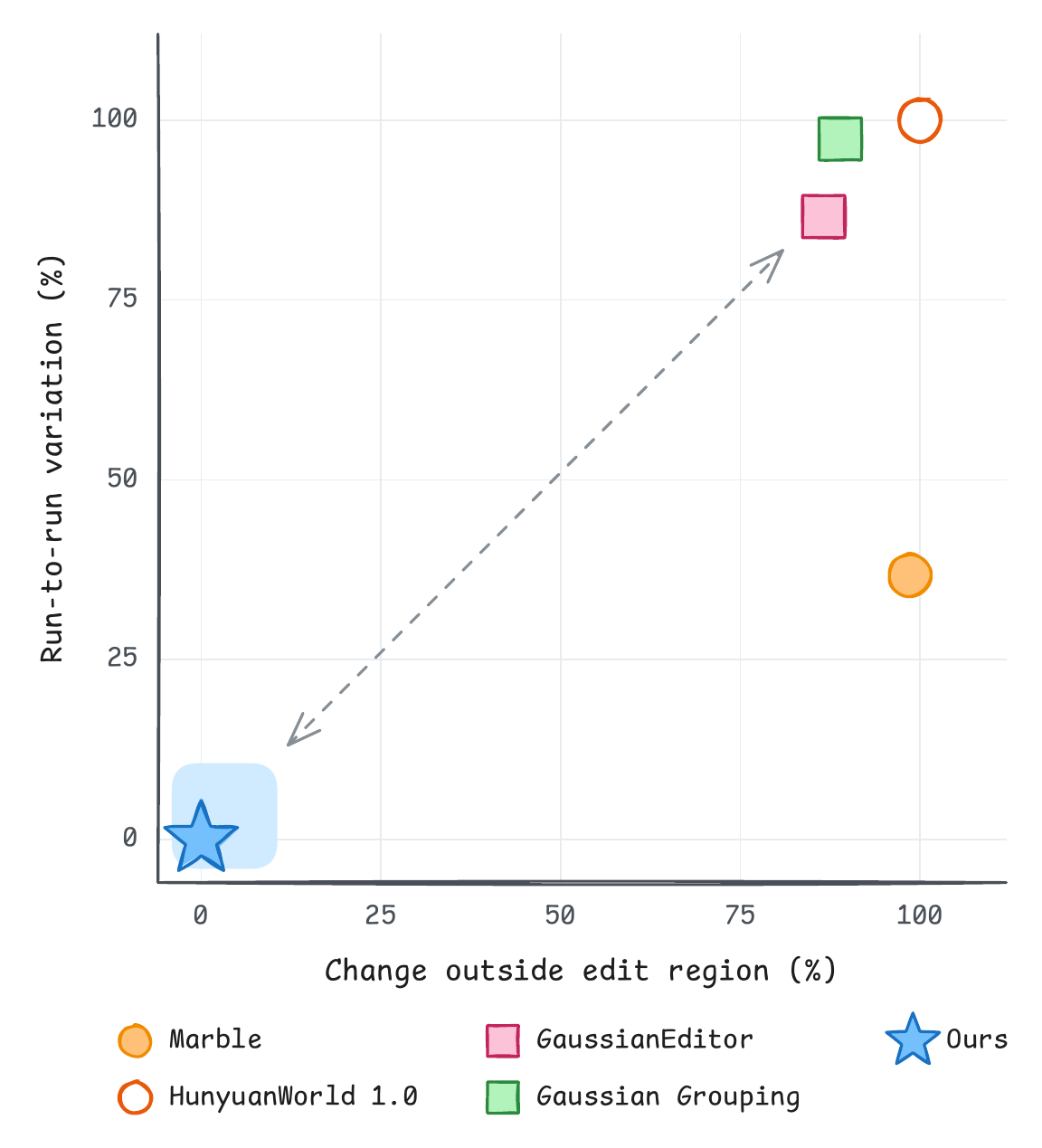}
    \caption{Edit locality and replay for selected world generators and 3D scene editors. The horizontal axis measures changes outside the edit region, and the vertical axis measures variation on replay. Lower is better on both axes \cite{worldlabs2025marble, chen2024gaussianeditor, ye2024gaussian, team2025hunyuanworld}.}
    \label{fig:placeholder}
\end{figure}
Constructing an interactive world requires more than generating a plausible landscape. Users must be able to modify specific regions while preserving previously created or explored areas. For example, requests to add a lake, raise a mountain, or alter a region's climate should produce coherent revisions that persist across subsequent visits. The ability to perform controlled edits also benefits embodied agents that use these open worlds as training grounds, as modifying selected environmental features can create new learning opportunities and enable controlled experimental conditions. Prior work on environment curricula demonstrates the advantages of adapting environments to an agent's capabilities~\cite{parker2022evolving,zala2024envgen}. Applying these principles to diffusion-generated worlds requires edits that are persistent, localized, seamlessly integrated with their surroundings, repeatable, and efficient as exploration progresses.

Recent work on diffusion and world models provides essential foundations for achieving this objective. MultiDiffusion integrates diffusion processes to generate images with user-defined spatial controls and aspect ratios~\cite{bar2023multidiffusion}. InfiniteDiffusion extends sampling to unbounded regions that can be generated as needed, while Terrain Diffusion applies this approach to hierarchical terrain generation~\cite{goslin2025terrain}. WorldWeave maintains an expandable geometric world independently from the video generated from it~\cite{huang2026worldweave}. Blended Latent Diffusion supports masked image editing, InstructPix2Pix follows natural-language instructions, and diffusion-based terrain authoring supports sketches and revisions of existing heightfields~\cite{avrahami2023blended,brooks2023instructpix2pix,lochner2023interactive}. In on-demand generated worlds, edits must also remain valid when a region is revisited, when adjacent content is generated for the first time, or when cached content is removed. Figure~\ref{fig:placeholder} highlights this gap: the other systems shown change much of the scene outside the requested edit and produce different outputs on replay.

\begin{figure}
    \centering
    \includegraphics[width=\linewidth]{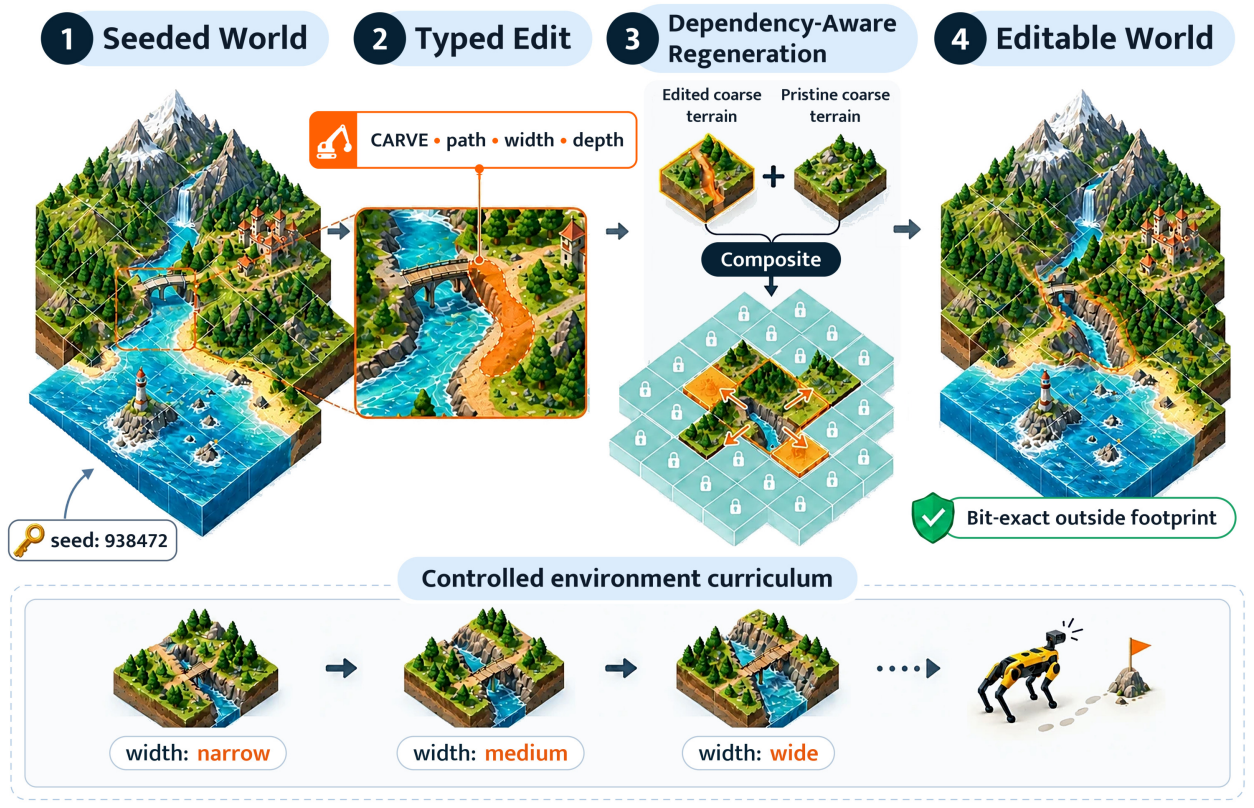}
    \caption{\textbf{EditableWorlds} turns a seeded world into a function of the seed and an edit log. A typed edit is composited into the coarse terrain, tiles that depend on it are regenerated, and leaving the rest bit-identical. Varying edit parameter yields a controlled curriculum of environments for simulations.}
    \label{fig:editableworldsillustration}
\end{figure}

\begin{figure*}[t]
  \centering
  \includegraphics[width=\linewidth]{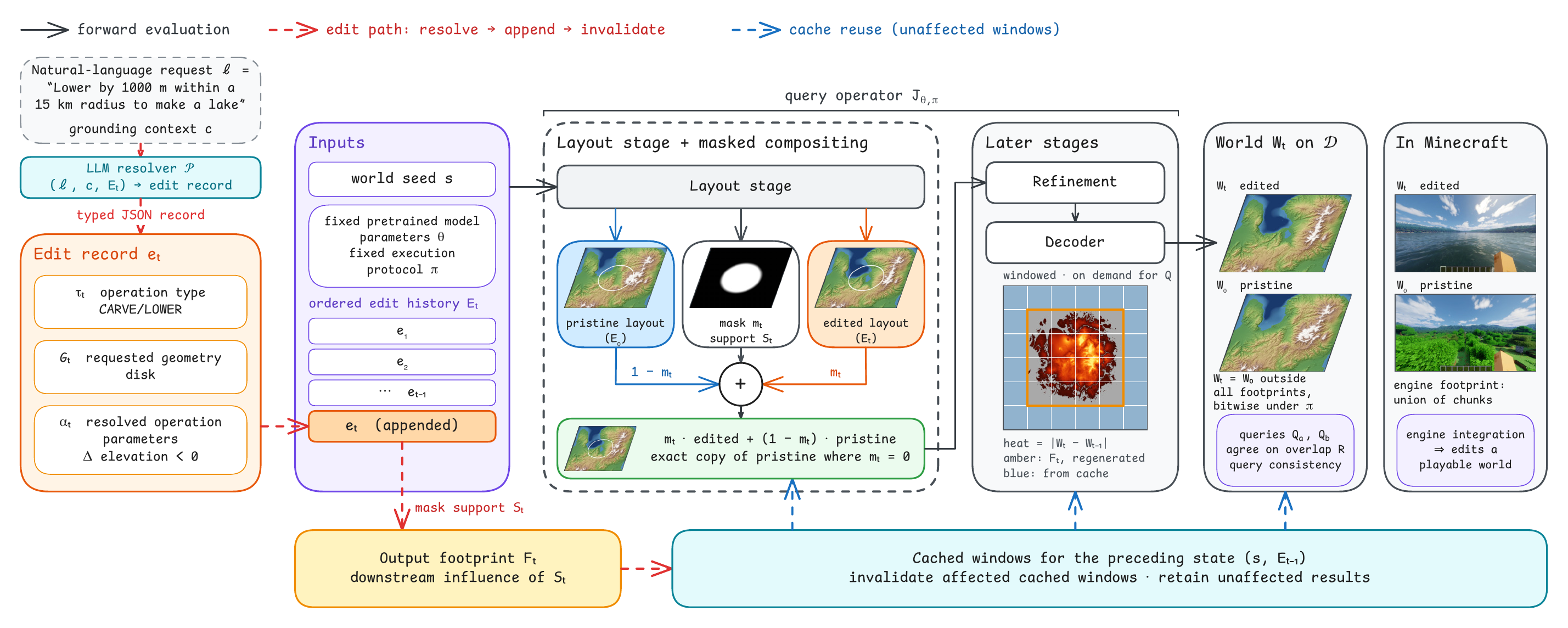}
  \caption{\textbf{Method overview.} An edit request becomes a typed record $e_t$
appended to the log $E_t$. The layout stage runs with the full log and without the edits, and the
two outputs are composited under the feathered mask $m_t$, so the layout is an exact
copy of the pristine one wherever $m_t=0$. Later stages regenerate affected windows and reuse unaffected cached content. }

\label{fig:maps}
\end{figure*}

We introduce \method, a training-free framework for local, persistent editing of diffusion-generated worlds. In this comparison, \method preserves the terrain outside the edit footprint and reproduces the edited terrain from the same seed and edit history. Figure~\ref{fig:editableworldsillustration} illustrates the editing workflow. \method encodes a world using a seed and an ordered edit history. A user's natural-language requests are resolved into typed edit records that specify the operation, its spatial extent, and its parameters. For terrain generation, these records modify coarse conditioning, and masked compositing combines the edited and original coarse outputs before refinement. Our framework then traces downstream dependencies, invalidates affected cached windows, and reuses the remaining results. Figure~\ref{fig:maps} provides an overview of this pipeline. A fixed deterministic execution protocol allows the edited world to be reconstructed from its seed and edit history without retaining the previous cache or retraining the underlying model.

We evaluate how closely terrain edits follow the request, how well they blend with their surroundings, and whether the edited terrain can be reproduced efficiently. We also test the approach on a Stable Diffusion canvas and use Minecraft to study how terrain changes affect exploration and skill acquisition by Voyager~\cite{wang2023voyager}. Our main contributions are:
\begin{itemize}
    \item We formulate an editable, on-demand world as a function of a seed and an ordered history of edits.
    \item We propose a training-free method that blends edited and unedited terrain, refines and recomputes only the windows affected by an edit, and reuses the other cached windows. Across all 100 edit histories, replaying the edits from an empty cache reproduced the queried terrain exactly.
    \item We show that the method meets the fidelity criterion relative to full regeneration on all four scored edit types, and roughly halves the median boundary score of feathered pasting while regenerating about 81\% to 99\% fewer windows than full regeneration across the tested edit sizes.
    \item Beyond terrain, we test the applicability of the method in two settings: a Stable Diffusion canvas, where we reproduce the same latent values on replay, and Minecraft, where edited terrain variants yield more distinct skills and items than the unedited world in Voyager's open-ended exploration.
\end{itemize}

 \section{Related Work}
\label{sec:related}

\paragraph{Infinite World Generation.}
Perlin noise has been used for efficient, seed-reproducible terrain generation \cite{perlin1985image, 10.1145/566654.566636}. In contrast, diffusion models capture the spatial structure of natural terrain that noise-based generators often fail to represent. MultiDiffusion \cite{bar2023multidiffusion}, Mixture of Diffusers \cite{jimenez2023mixture}, and DiffCollage \cite{zhang2023diffcollage} generate larger images by reconciling overlapping crops during the denoising process. These methods generate bounded canvases. They do not address how to carry edits forward as an on-demand world grows. InfiniteDiffusion enables unbounded generation by computing windows on demand and caching them for reuse~\cite{goslin2025terrain}. It refines coarse elevation and climate data into elaborate, seed-consistent terrain maps. We extend this approach with an ordered edit history and a local update procedure.

\paragraph{Localized generative editing.}
Prior work on localized editing, such as RePaint~\cite{lugmayr2022repaint}, fills masked regions while conditioning on known pixels by alternating forward and reverse diffusion steps to improve consistency with the rest of the image. SDEdit, Blended Latent Diffusion and InstructPix2Pix all guide the editing process via noisy user inputs, masked latent blending and natural language instructions respectively~\cite{meng2021sdedit,avrahami2023blended,brooks2023instructpix2pix}. SpotEdit~\cite{qin2026spotedit} speeds up instruction-based editing by updating the relevant tokens and reusing the cached key/value features during the denoising process, before restoring the inactive latent tokens prior to decoding. On a bounded canvas, Layered Diffusion Brushes~\cite{gholami2025layered} store settings and cached latents for each layer and recompute later layers when an earlier layer changes. In our on-demand setting, spatial dependencies determine which cached tiles to update after each edit. The seed and edit history also let us reconstruct the edited world from an empty cache.

\paragraph{Open-ended agents and environment curricula.} Controlled world edits also provide environment variants for studying embodied agents. MineDojo provides thousands of Minecraft tasks and internet-scale knowledge, and Voyager couples an automatic task curriculum with a growing library of executable skills~\cite{fan2022minedojo,wang2023voyager}. Prioritized Level Replay selects levels with high estimated learning potential, PAIRED generates environments that maximize regret, and ACCEL evolves curricula through small level edits~\cite{jiang2021prioritized, dennis2020emergent, parker2022evolving}. EnvGen adapts Crafter and Heist environments with an LLM, while SimWorld Studio uses an evolving coding agent to build Unreal Engine scenes and curricula from agent feedback~\cite{zala2024envgen,kang2026simworld}. These systems select or construct environments for learning. Our editing mechanism creates variants of an on-demand world. We use these variants to study exploration and skill acquisition in Minecraft.

\section{Problem Formulation}
\label{sec:formulation}

\method represents a generated world by a seed and an ordered history of edits. A user's natural-language edit requests are resolved into typed records that modify the conditioning of a fixed pretrained generator. As summarized in Figure~\ref{fig:maps}, the world is evaluated on demand, with cached computation reused across queries and edits. We distinguish agreement across overlapping queries, preservation outside an edit's footprint, and reconstruction from an empty cache.

\subsection{Persistent World States}

Let $\mathcal{D}=\mathbb{Z}^{2}$ be the world-coordinate lattice, where $\mathbb{Z}$ denotes the integers, and let $\mathcal{Y}$ be the queried value space, such as scalar elevation in metres. Let $s$ be the world seed, $\theta$ the fixed pretrained model parameters, and $\pi$ the fixed execution protocol, including the coordinate grid, noise construction, batching, numerical precision, and decoding rules. Let $t$ count accepted edit records, $e_i$ denote the record at position $i$ for $1\leq i\leq t$, and $E_t=(e_1,\ldots,e_t)$ be the ordered edit history. The empty history is denoted by $E_0$.

For fixed $\theta$ and $\pi$, the pair $(s,E_t)$ identifies a world state $W_t:\mathcal{D}\rightarrow\mathcal{Y}$. We write the query operator $J_{\theta,\pi}$ for a finite region $Q\subset\mathcal{D}$ as:
\begin{equation}
    J_{\theta,\pi}(s,E_t;Q)=W_t|_Q,
    \label{eq:world_query}
\end{equation}
where $W_t|_Q$ denotes the values of $W_t$ restricted to $Q$. For finite query regions $Q_a$ and $Q_b$ with nonempty overlap $R=Q_a\cap Q_b$, query consistency is expressed by
\begin{equation}
    J_{\theta,\pi}(s,E_t;Q_a)|_R
    =J_{\theta,\pi}(s,E_t;Q_b)|_R.
    \label{eq:query_consistency}
\end{equation}
This equality expresses agreement at shared coordinates across query extents. The seed and edit history define the world state, while cached tiles store reusable intermediate and output values.

\subsection{Sequential Edits and Locality}\label{sec:locality}

For $t\geq1$, an edit record is represented as
\begin{equation}
    e_t=(\tau_t,G_t,\alpha_t),
    \label{eq:edit_record}
\end{equation}
$\tau_t\in\{\textsc{Raise},\textsc{Carve/Lower},\textsc{Flatten},\textsc{Coast},\textsc{Climate}\}$ is the operation, $G_t\subset\mathbb{R}^2$ is a bounded region in world coordinates (a disk, rectangle or stroke), and $\alpha_t$ holds the operation's parameters, such as the height change and the width of the feathered boundary. $W_t$ is the world after $t$ edits, and $W_0$ is the unedited world.

Each edit $e_t$ has a feathered layout mask $m_t:\mathcal{D}\to[0,1]$ derived from its geometry $G_t$ and feather width. At a world coordinate $x\in\mathcal{D}$, $m_t(x)=1$ selects the edited layout, $m_t(x)=0$ leaves the layout unchanged by that edit, and intermediate values blend the two. The set of coordinates with nonzero edit weight is the mask support:
\begin{equation}
    S_t=\{x\in\mathcal{D}:m_t(x)>0\}.
    \label{eq:edit_support}
\end{equation}

The mask support $S_t$ describes influence at the layout stage. The output footprint $F_t\subset\mathcal{D}$ also accounts for downstream influence through overlapping windows, refinement, and decoding. $F_t$ is computed
before generation, from $E_t$ and the window structure fixed by $\pi$. Locality of the edit is then defined as:
  \begin{equation}
      W_t(x)=W_{t-1}(x)\quad\text{for every }x\in\mathcal{D}\setminus F_t .
      \label{eq:exterior_preservation}
  \end{equation}

\subsection{Requests to Edit Records}
\label{sec:language}

Let $\ell$ be a request and $c$ its grounding context, such as a selected region or a referenced location. \method accepts unambiguous requests that fix the operation, the region and the magnitude, either in the text or through $c$ and the current history $E_t$. For example, ``raise the selected region by 500\,m across a radius of 30 km''. A resolver $\mathcal{P}$ maps the request to the records,
  \begin{equation}
      \Delta E=\mathcal{P}(\ell,c,E_t),
      \qquad
      E_{t+k}=E_t\mathbin{\Vert}\Delta E ,
      \label{eq:language_to_edit}
  \end{equation}
an ordered sequence of $k\ge 0$ records, where $\Vert$ denotes concatenation. Because $\mathcal{P}$ sees $E_t$, a request can refer to regions changed by earlier edits, for example ``make the earlier raised area 2\,km bigger in radius''.

\subsection{Incremental Evaluation and Replay}

The world is generated in overlapping windows, which are cached. When an edit is added, we discard only the cached windows that depend on it and recompute them on the next query, while reusing all the other windows. For a fixed query $Q$, incremental consistency means that the cached update returns the same output as a from-scratch evaluation:

\begin{equation}
    \mathsf{Inc}_{\theta,\pi}(s,E_{t-1},e_t;Q)=J_{\theta,\pi}(s,E_t;Q).
    \label{eq:incremental_replay}
\end{equation}

Reusing a cached window is valid when its inputs are unchanged and the fixed protocol $\pi$ gives the same output for those inputs. Replay is a separate test: it compares executions of the same seed, edit history, and query from an empty cache. Section~\ref{sec:experiments} describes both tests and how we measure update cost.

 \section{Experiments}
\label{sec:experiments}

\subsection{Design}\label{sec:experimental-design}
We evaluate the formulation in Section~\ref{sec:formulation} through four questions. \textbf{Q1:} Does containment preserve edit fidelity and boundary quality? \textbf{Q2:} Are edits local and replayable? \textbf{Q3:} How much computation does an update require? \textbf{Q4:} How do edited worlds change an agent's behavior and acquired skills?

We study the first three questions using the pretrained Terrain Diffusion generator~\cite{goslin2025terrain}. We evaluate RAISE, CARVE, FLATTEN, COAST, and CLIMATE across three edit radii (30, 150 and 600 km) and held-out sites. For each condition, we compare full regeneration, our composite method (\method), hard paste, feathered paste, procedural brush and masked SDEdit~\cite{meng2021sdedit} in height-field space. In a paired comparison of 40 terrain conditions, we query tiles that cross the edit footprint and compare exterior elevation with the unedited terrain. To test replay, we repeat the same query from an empty cache. To test incremental consistency, we compare a cached update with from-scratch generation. To measure update cost, we vary edit radius and explored area. We also test transfer to an image canvas using Stable Diffusion.

\subsection{Minecraft and Embodied-Agent Evaluation}\label{sec:agent-evaluation}

We first check how local terrain edits affect the generated Minecraft world. We then test how the edited terrain changes what an agent explores and learns. Terrain shape is compared across 5,376 chunks in three Minecraft environments: the original unedited world, its edited version, and an independently regenerated copy of the unedited world. Each of the latter two environments is compared with the original, both inside and outside the edit footprint. For open-ended exploration, Voyager~\cite{wang2023voyager} with GPT-4.1 is run in an unedited world and five edited variants (lake, land lowered by 300 m, land raised by 1,000 m, desert, and lake followed by desert). All runs share the same spawn point and configuration. Voyager begins each run with an empty inventory and skill library, autonomously selecting tasks and learning new skills for up to 160 iterations. The analysis compares exploration locations, acquired items and skills, and progression through tool tiers. To test skill transfer, we initialize Voyager at a held-out spawn with an empty inventory and the skill library from either the unedited exploration run or the run with both edits. The evaluation records whether Voyager obtains a golden sword within 50 iterations and the iteration at which it is first acquired.

\subsection{Metrics}
\label{sec:metrics}
\paragraph{Terrain.}
We measure edit fidelity with a type-specific error between the requested and achieved change inside the edit, excluding the feathered transition. The boundary score is a Fr\'echet-style distance between slope, curvature, and pit density near the edit boundary and the unedited reference. Lower values are better for both measures. To measure locality, we report the maximum absolute elevation change outside the edit footprint and the fraction of exterior pixels that change by at least 1\,m. We test exact replay by comparing two empty-cache runs of the same edit history, and incremental consistency by comparing the cached update with an empty-cache run. We count the generation windows affected by an edit and time cache invalidation and the subsequent tile query separately.

\paragraph{Embodied agents.}
An iteration covers task selection, code generation, execution, and verification. Skills are Mineflayer JavaScript programs, verified and revised using game feedback. The agent retrieves relevant skills by description similarity when writing new programs. Distinct skill families group programs for the same action and target that differ only in quantity, version suffix, or naming. We also count unique item types held during a run and record the first iteration reaching each tool tier: wood, stone, iron, and diamond. Exploration distance is the farthest point reached from spawn.

\subsection{Human Perceptual Study}
We used 30 terrain edits across five held-out sites to test whether people notice edit seams and which outputs look more natural. Raters viewed relief images without method labels. Each rater first judged whether a seam was visible in each of 30 individual images, then chose the more natural terrain in each of 30 side-by-side comparisons. Unedited images served as a control for seam reports. We analyzed 960 judgments from 16 raters. Table~\ref{tab:image-space} reports seam-report rates and pairwise realism win rates. This study involved only anonymous judgments of terrain images by volunteer raters, collected no personal or identifying information.

 \section{Results}
\label{sec:results}

\subsection{Terrain quality and update cost}\label{sec:terrain-results}

The composite's median edit-edge score is 4.90, about half the score of feathered paste (10.12) and close to full regeneration (5.16; Table~\ref{tab:terrain-editing}). Hard paste scores much higher than feathered paste, so softening the transition helps, but the composite still gives a closer match to the surrounding terrain statistics. Across the four edit types with a scalar fidelity measure, the composite also meets the prespecified fidelity criterion against full regeneration (Appendix Table~\ref{tab:ew-fidelity-uncertainty}).

\begin{table}[h!]
\centering\EWtablesize
\setlength{\tabcolsep}{5pt}
\begin{tabular}{@{}lrc@{}}
\toprule
\textbf{Method} & \EWhead{Edit-edge}{score \EWdown} & \EWhead{Change}{vs. feather}\\
\midrule
Full regeneration & 5.16 & \EWdown\ 49.0\%\\
Composite (Ours) & \EWbest{4.90} & \EWgain{\EWdown\ 51.6\%}\\
Hard paste & 1065.3 & \EWloss{\EWup\ 10426.7\%}\\
Feathered paste & 10.12 & NA\\
\bottomrule
\end{tabular}
\caption{Terrain boundary quality across the evaluated edits. We report median edit-edge scores (lower is better) and percentage changes relative to feathered paste.}
\label{tab:terrain-editing}
\end{table}

\begin{table}[t]
\centering\EWtablesize
\setlength{\tabcolsep}{4pt}
\begin{tabular}{@{}lrr@{}}
\toprule
\textbf{Method} & \textbf{Faith.\ err.\,\EWdown} & \textbf{Boundary\,\EWdown}\\
\midrule
\multicolumn{3}{c}{\textit{Composited under the mask}}\\
\cmidrule{1-3}
Feathered paste   & 1.11 & 9.17 \\
Hard paste        & 1.11 & 11.6 \\
Procedural brush  & 0.04 & 13.9 \\
SDEdit (masked)   & 1.01 & 30.2 \\
\midrule
\multicolumn{3}{c}{\textit{Re-synthesized around the edit}}\\
\cmidrule{1-3}
Full regeneration & 0.54 & 6.43 \\
Ours              & 0.24 & 5.82 \\
\bottomrule
\end{tabular}
\caption{Comparison of terrain editing methods in elevation space. Lower faithfulness error indicates closer agreement with the requested edit, and a lower boundary score indicates a closer match to the unedited terrain near the boundary.}
\label{tab:elevation-space}
\end{table} \begin{table}[t]
\centering\EWtablesize
\setlength{\tabcolsep}{4pt}
\begin{tabular}{@{}lrr@{}}
\toprule
\textbf{Method} & \textbf{Seam rep.\ (\%)\,\EWdown} & \textbf{Win rate (\%)\,\EWup}\\
\midrule
\multicolumn{3}{c}{\textit{Compositing and procedural}}\\
\cmidrule{1-3}
Procedural brush  & 62 & 18\\
\midrule
\multicolumn{3}{c}{\textit{Generative}}\\
\cmidrule{1-3}
SD inpainting     & 29 & 48\\
InstructPix2Pix   & 43 & 42\\
Full regeneration & 24 & 54\\
Ours              & 17 & 73\\
\bottomrule
\end{tabular}
\caption{Human judgments of terrain edits. The seam-report rate is the percentage of images judged to have a visible seam. The win rate is the percentage of paired comparisons in which a method's output was judged more natural.}
\label{tab:image-space}
\end{table} \begin{table*}[t]
\centering\EWtablesize
\setlength{\tabcolsep}{6pt}
\begin{tabular}{@{}lrrrrcc@{}}
\toprule
& \multicolumn{2}{c}{\textbf{Regenerated windows} \EWdown} & \multicolumn{2}{c}{\textbf{Estimated minutes} \EWdown} & \textbf{Window change} & \textbf{Paired window ratio}\\
\cmidrule(lr){2-3}\cmidrule(lr){4-5}
\textbf{Edit size} & Full & Composite & Full & Composite & vs. full & median \EWup\\
\midrule
Small & 19{,}618 & \EWbest{283} & 36.3 & \EWbest{0.5} & \EWgain{\EWdown\ 98.6\%} & \EWgain{83.8$\times$}\\
Medium & 33{,}314 & \EWbest{1{,}042} & 61.6 & \EWbest{1.9} & \EWgain{\EWdown\ 96.9\%} & \EWgain{31.5$\times$}\\
Large & 47{,}010 & \EWbest{8{,}966} & 87.0 & \EWbest{16.6} & \EWgain{\EWdown\ 80.9\%} & \EWgain{5.2$\times$}\\
\bottomrule
\end{tabular}
\caption{Local-update cost over 100 episodes per edit size. Estimated minutes assume 0.111 seconds per window. The paired ratio is the median of the full-to-composite window-count ratios.}
\label{tab:update-cost}
\end{table*}
 
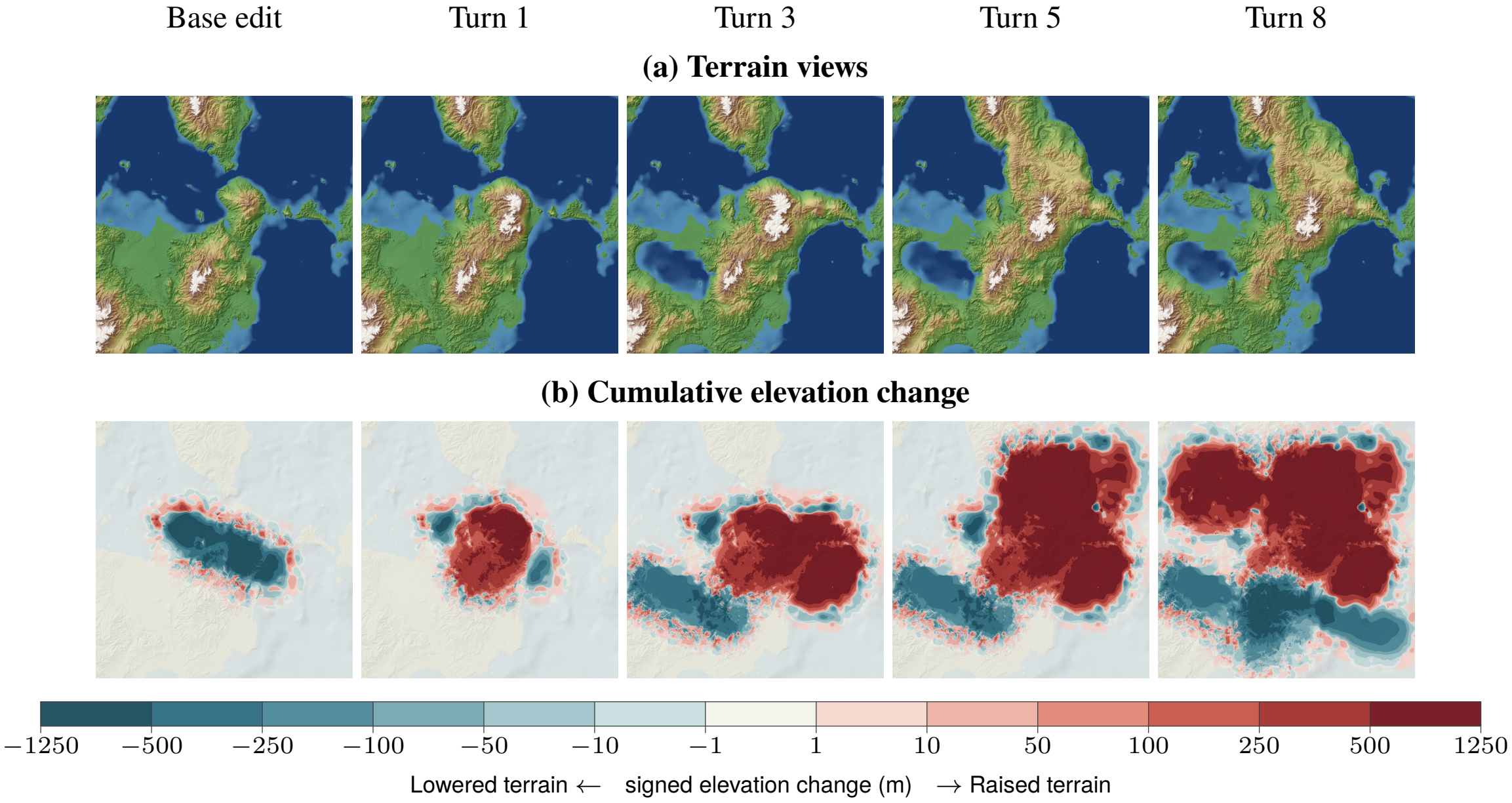
\begin{figure*}[t]
  \centering
  \setlength{\tabcolsep}{1.25pt}
  \begin{tabular}{@{}ccccc@{}}
    \small Base edit & \small Turn 1 & \small Turn 3 & \small Turn 5 & \small Turn 8 \\[2pt]
    \multicolumn{5}{c}{\small\textbf{(a) Terrain views}} \\[2pt]
    \includegraphics[width=0.195\linewidth,height=1.02in,keepaspectratio]{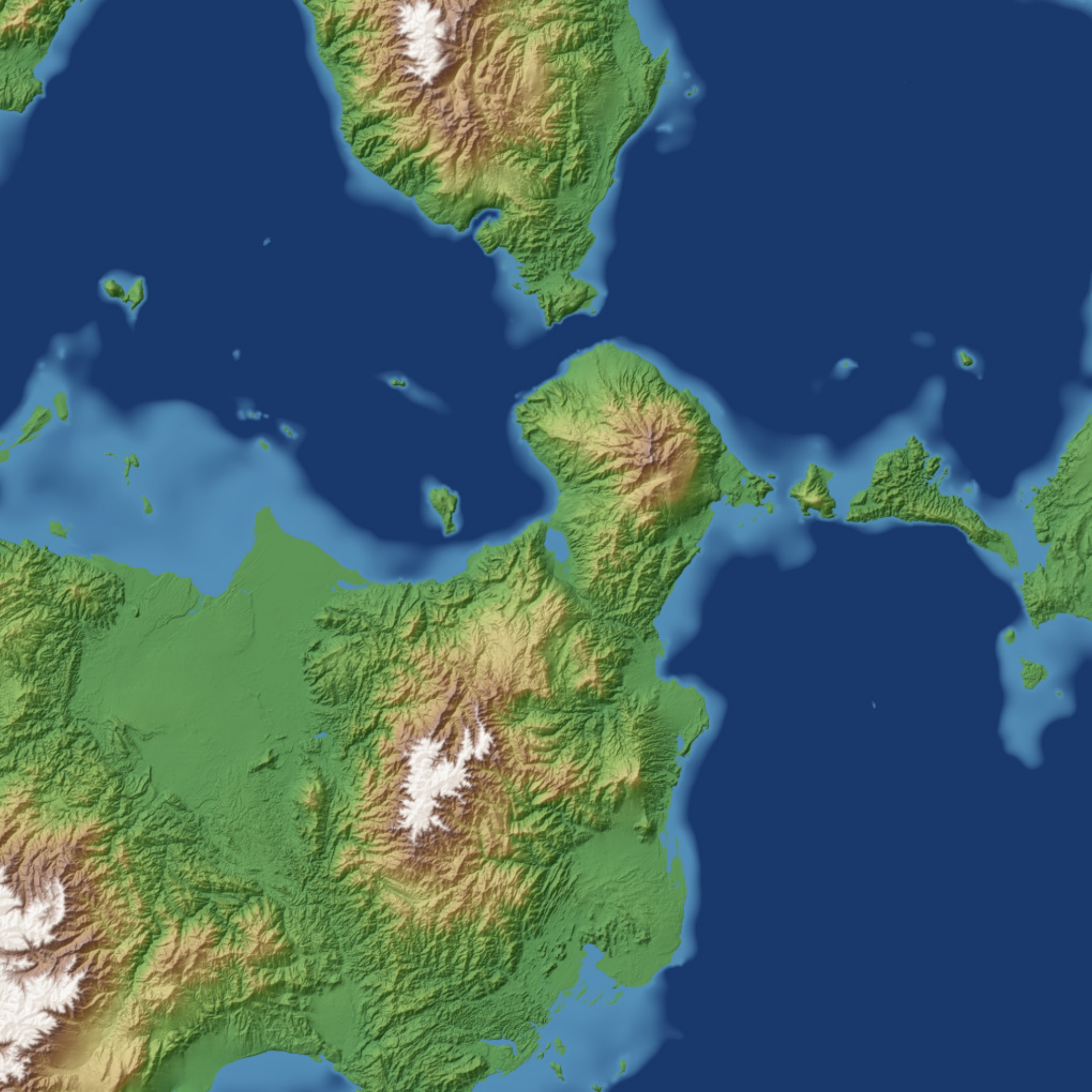} &
    \includegraphics[width=0.195\linewidth,height=1.02in,keepaspectratio]{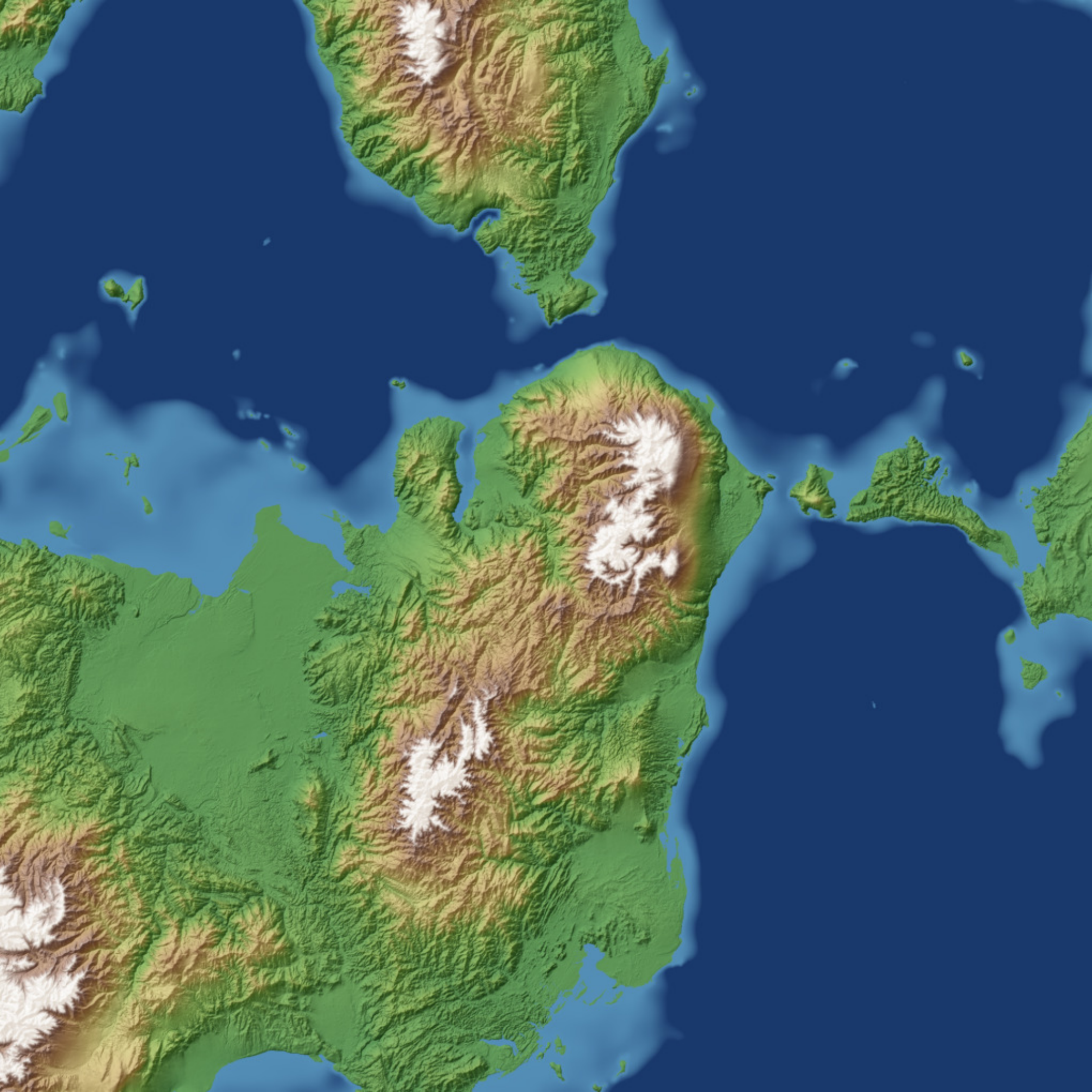} &
    \includegraphics[width=0.195\linewidth,height=1.02in,keepaspectratio]{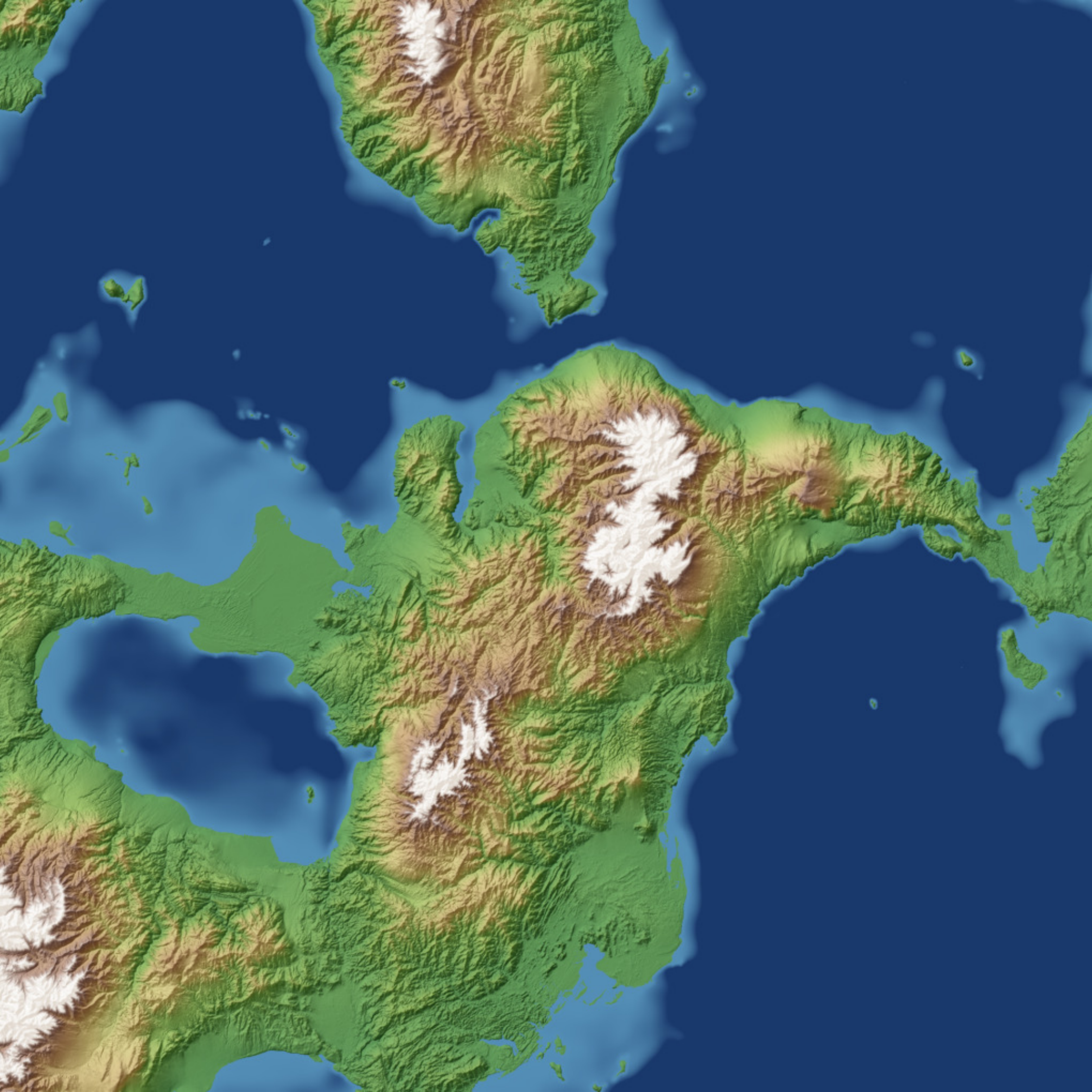} &
    \includegraphics[width=0.195\linewidth,height=1.02in,keepaspectratio]{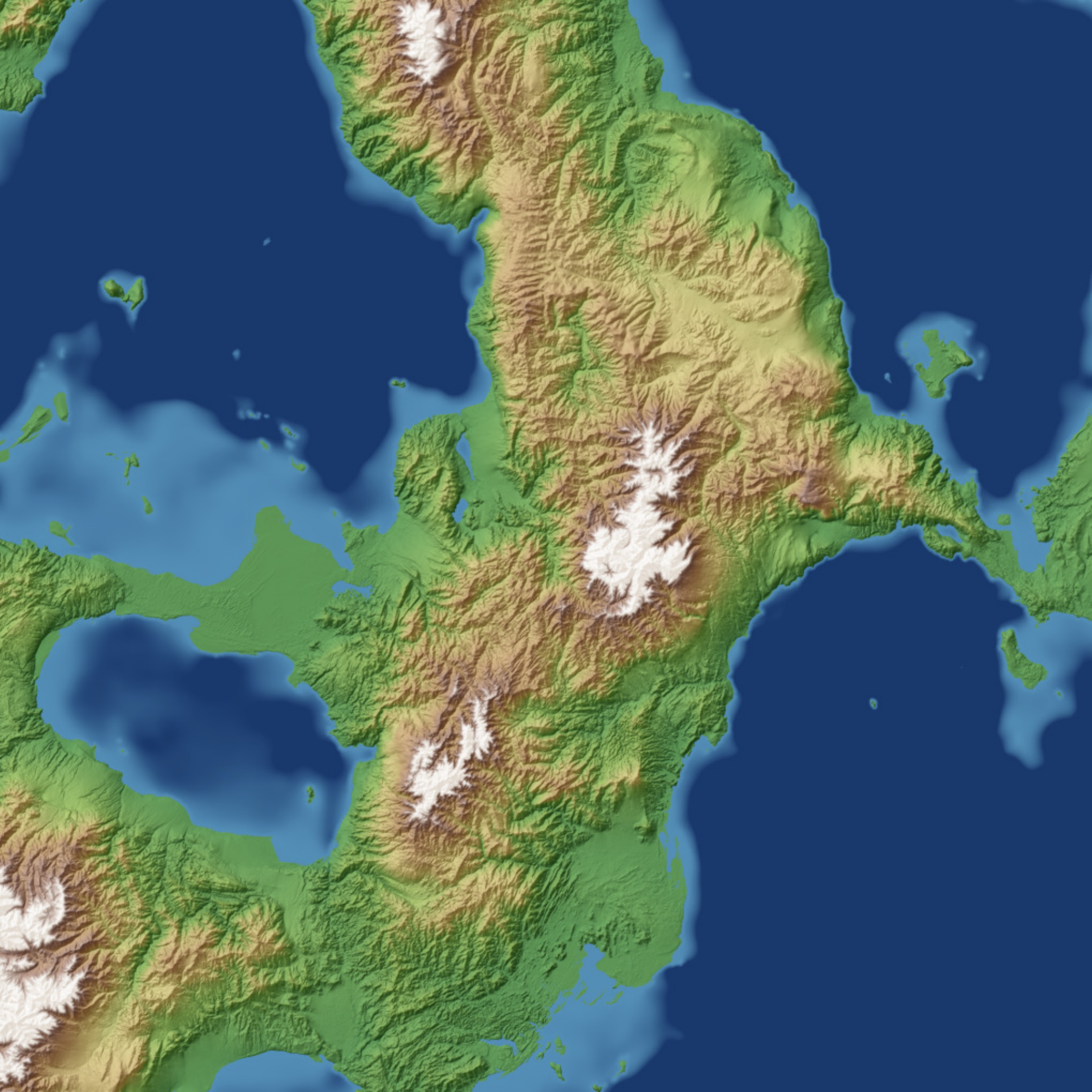} &
    \includegraphics[width=0.195\linewidth,height=1.02in,keepaspectratio]{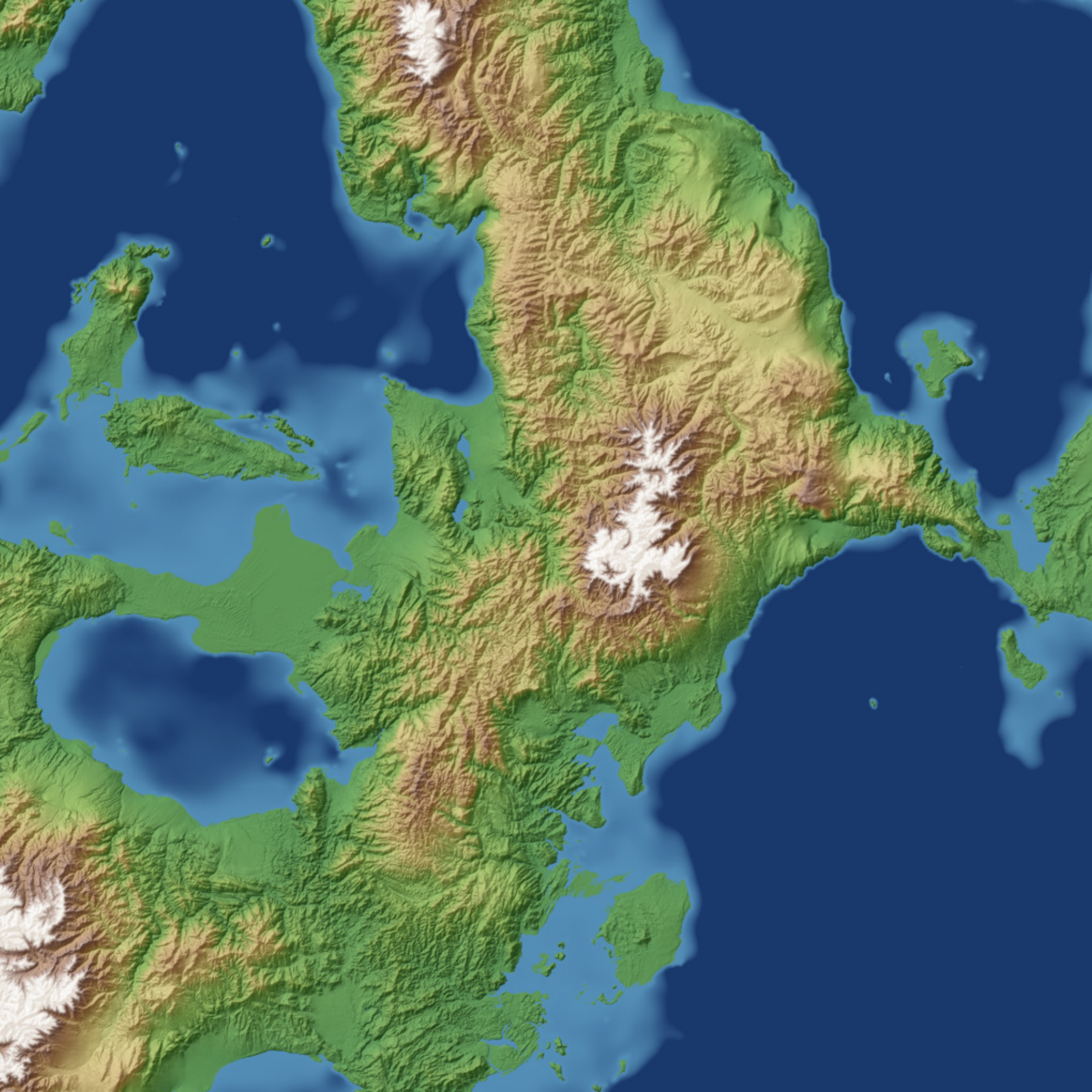} \\[2pt]
    \multicolumn{5}{c}{\small\textbf{(b) Cumulative elevation change}} \\[2pt]
    \includegraphics[width=0.195\linewidth,height=1.02in,keepaspectratio]{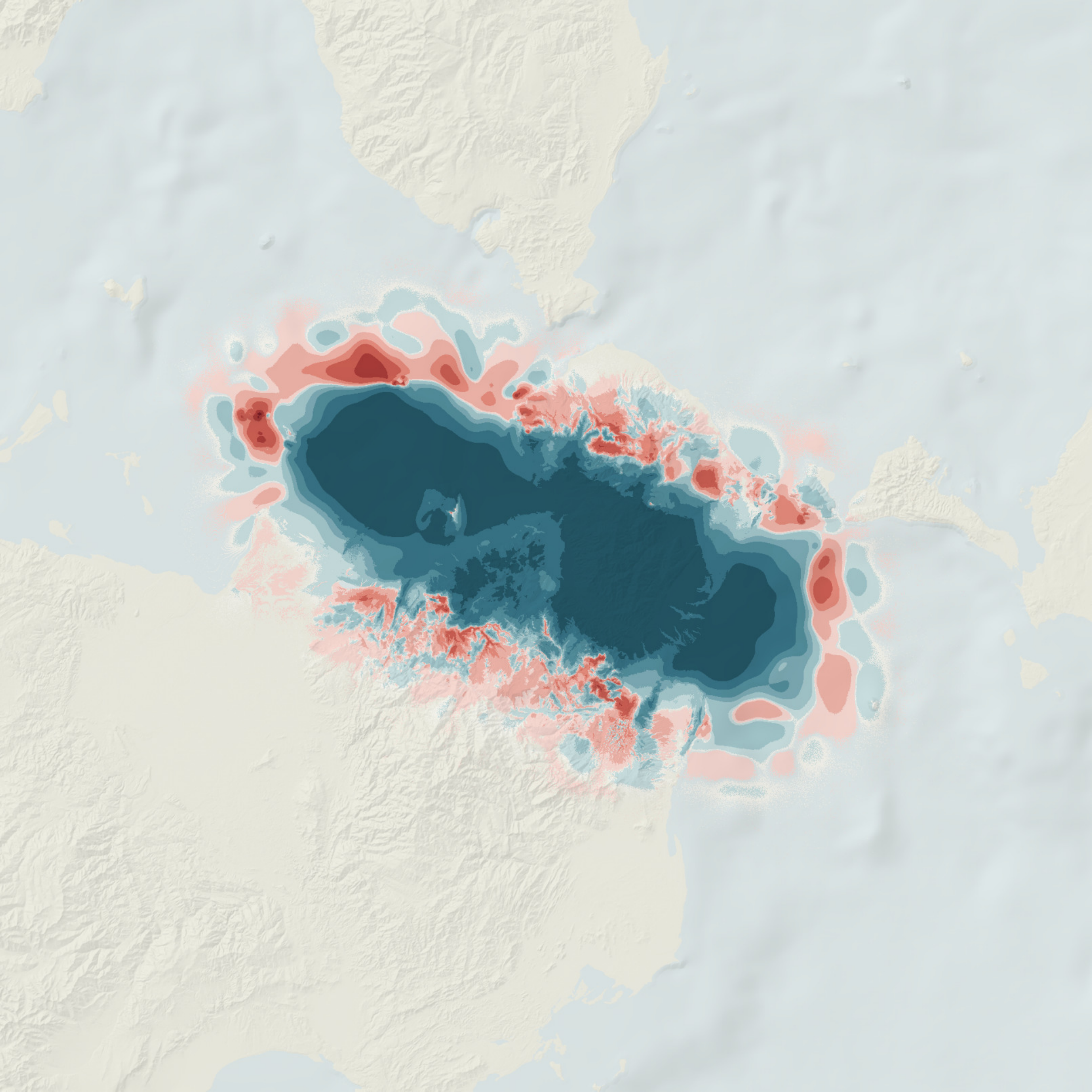} &
    \includegraphics[width=0.195\linewidth,height=1.02in,keepaspectratio]{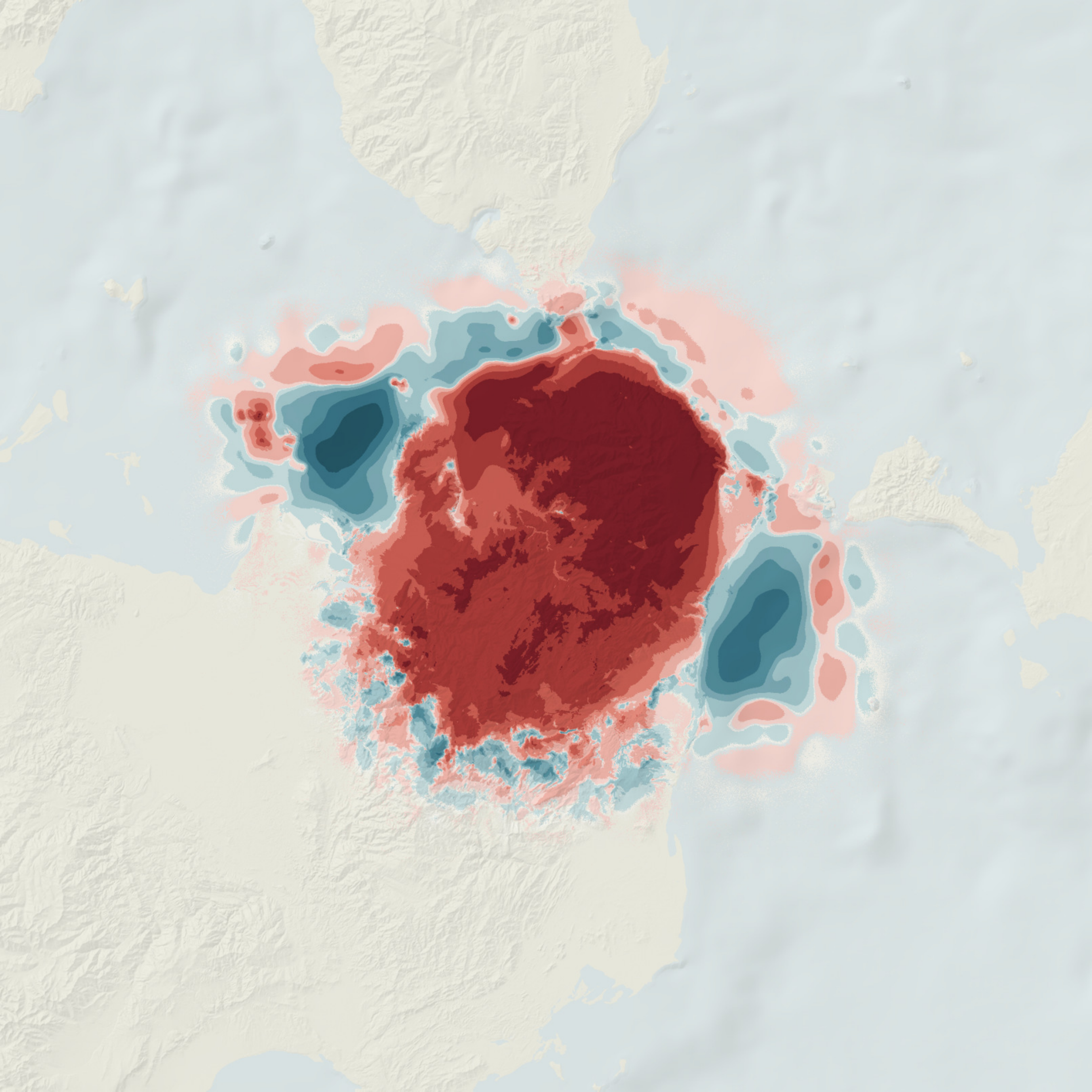} &
    \includegraphics[width=0.195\linewidth,height=1.02in,keepaspectratio]{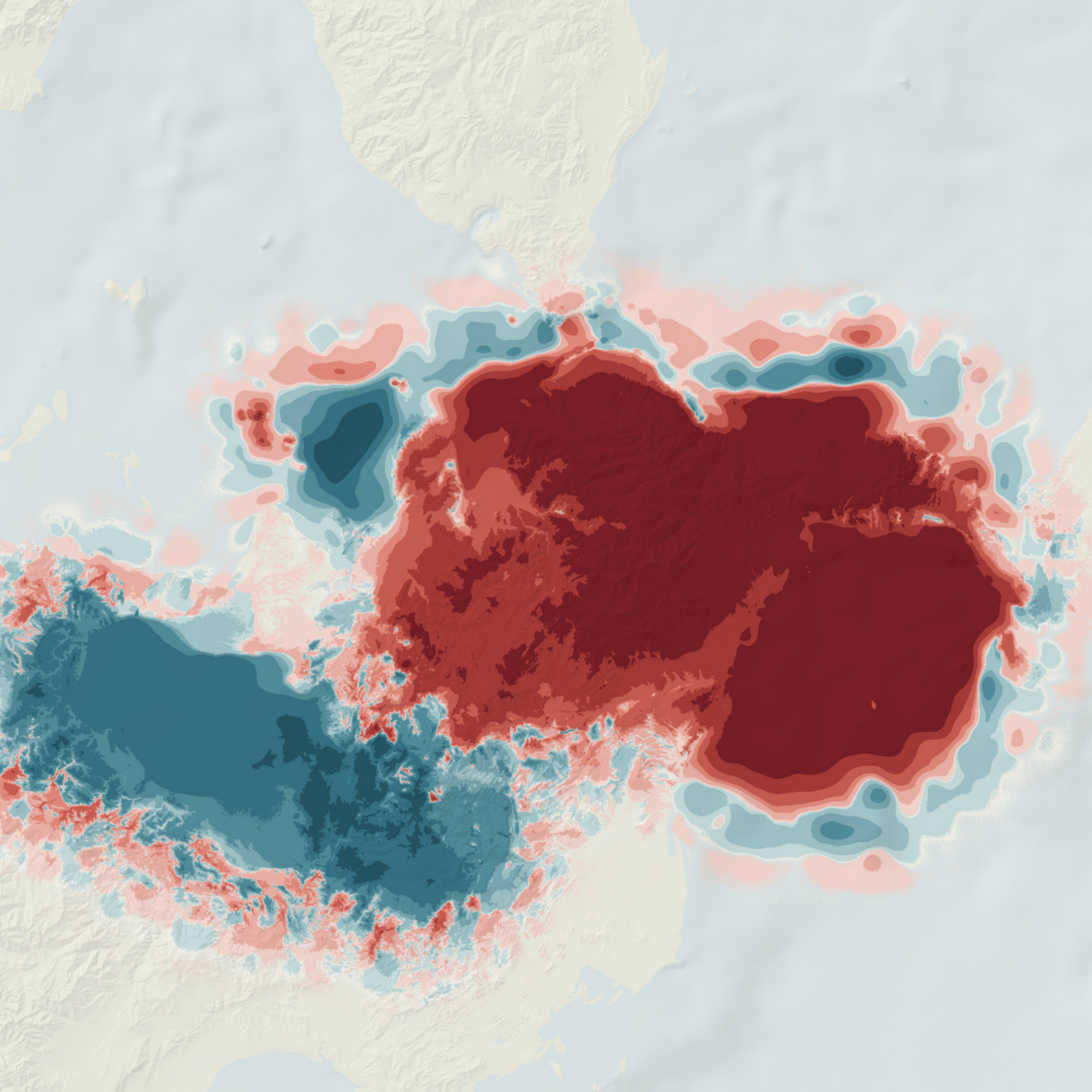} &
    \includegraphics[width=0.195\linewidth,height=1.02in,keepaspectratio]{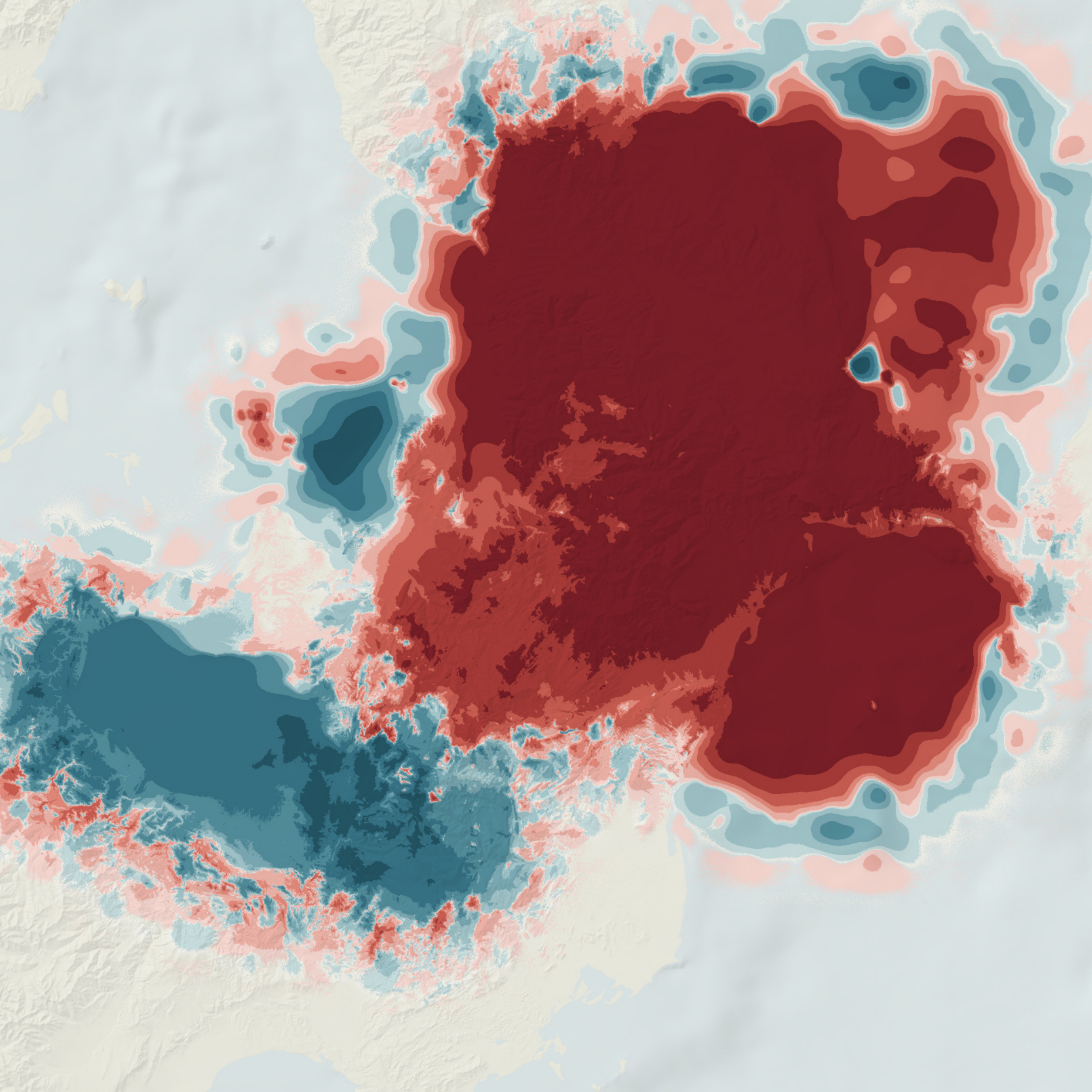} &
    \includegraphics[width=0.195\linewidth,height=1.02in,keepaspectratio]{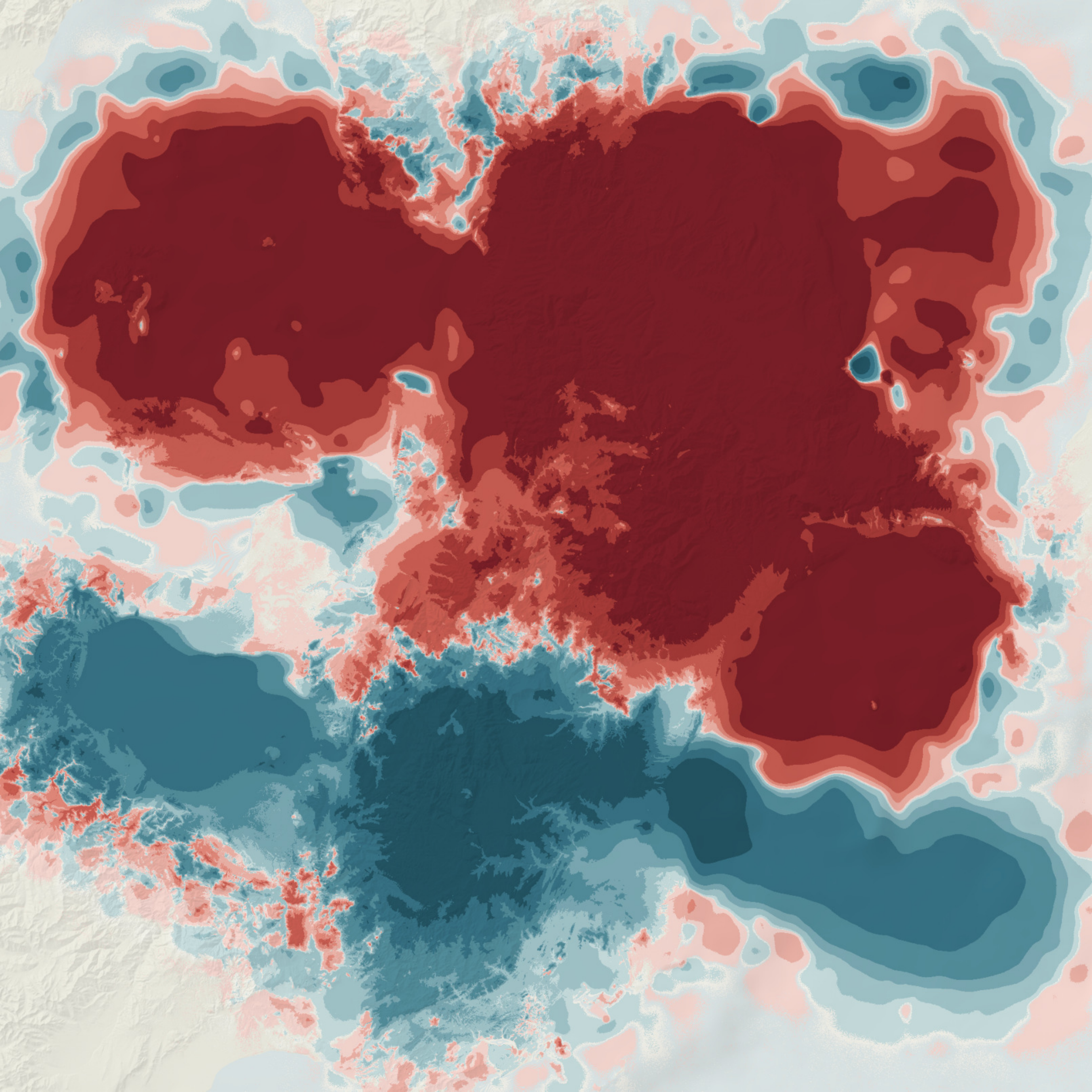} \\
  \end{tabular}
  \par\vspace{2pt}
  \begingroup
  \definecolor{ewdeltaA}{HTML}{245665}
  \definecolor{ewdeltaB}{HTML}{377386}
  \definecolor{ewdeltaC}{HTML}{538E9C}
  \definecolor{ewdeltaD}{HTML}{7CABB5}
  \definecolor{ewdeltaE}{HTML}{A3C7CC}
  \definecolor{ewdeltaF}{HTML}{C9DFE0}
  \definecolor{ewdeltaG}{HTML}{F4F3EC}
  \definecolor{ewdeltaH}{HTML}{F8D9D2}
  \definecolor{ewdeltaI}{HTML}{EFB4A9}
  \definecolor{ewdeltaJ}{HTML}{E58B7C}
  \definecolor{ewdeltaK}{HTML}{CB5E53}
  \definecolor{ewdeltaL}{HTML}{A83B38}
  \definecolor{ewdeltaM}{HTML}{7B1F28}
  \begin{tikzpicture}[x=0.064\linewidth,y=1pt,font=\sffamily\scriptsize]
    \foreach \i/\c in {0/A,1/B,2/C,3/D,4/E,5/F,6/G,7/H,8/I,9/J,10/K,11/L,12/M}
      \fill[ewdelta\c] (\i,0) rectangle ++(1,7);
    \draw[black!75,line width=0.25pt] (0,0) rectangle (13,7);
    \foreach \i/\v in {0/-1250,1/-500,2/-250,3/-100,4/-50,5/-10,6/-1,7/1,8/10,9/50,10/100,11/250,12/500,13/1250} {
      \draw[black!75,line width=0.25pt] (\i,7) -- (\i,-2);
      \node[anchor=north,inner sep=1pt] at (\i,-2) {$\v$};
    }
    \node[anchor=north,inner sep=0pt] at (6.5,-14)
      {Lowered terrain $\leftarrow$\quad signed elevation change (m)\quad$\rightarrow$ Raised terrain};
  \end{tikzpicture}
  \endgroup
  \caption{One multi-turn terrain editing session, starting with a valley carve. Columns show the base edit and turns 1, 3, 5, and 8. The maps show cumulative signed elevation change from the unedited world, including the base edit.}
  \label{fig:terrain-sequence-main}
\end{figure*}

The elevation-space comparison shows why edit faithfulness and boundary quality are useful to report separately (Table~\ref{tab:elevation-space}). The procedural brush follows the requested change most closely, with an error of 0.04 versus 0.24 for the composite. Its boundary score, however, is 13.9 versus 5.82 for the composite. Masked SDEdit scores higher than the composite on both errors. The composite ranks second in faithfulness and first on the boundary score among the methods in this table. Figure~\ref{fig:terrain-sequence-main} shows a valley carve through successive edits. The terrain views show the resulting landscape, and the maps show where elevation has changed relative to the unedited world.

In the paired locality test, our method preserves every exterior pixel in all 40 conditions. Full regeneration changes a median of 96.7\% of those pixels by at least one metre. Replaying the same query reproduced the from-scratch terrain in all 100 tested edit histories (Appendix Section~\ref{sec:appendix-stress}). The window counts show where local updates save the most work (Table~\ref{tab:update-cost}). For small edits, the composite uses 283 windows compared with 19{,}618 for full regeneration, a reduction of 98.6\%. The gap narrows as the edited region grows, but the composite still uses about one-fifth as many windows for large edits. Larger edits therefore reduce the relative benefit of reuse without eliminating it.

\subsection{Human perceptual study}
In the human study, the composite has the highest overall realism win rate (73\%) and the lowest seam-report rate (17\%; Table~\ref{tab:image-space}). Full regeneration ranks second on both measures, with a 54\% win rate and a 24\% seam-report rate. The procedural brush, which has the lowest elevation-space faithfulness error, has the lowest realism win rate (18\%) and the highest seam-report rate (62\%). In these comparisons, following the requested elevation change more closely does not necessarily make an edit look more natural.

\begin{table*}[t]
\centering\EWtablesize
\renewcommand{\arraystretch}{1.15}
\setlength{\tabcolsep}{4.4pt}
\begin{tabular}{@{}lccccccc@{}}
\toprule
& \multicolumn{2}{c}{\textbf{Learning counts} \EWup} & \textbf{Reach} & \multicolumn{4}{c}{\textbf{Iterations to tool tier} \EWdown}\\
\cmidrule(lr){2-3}\cmidrule(lr){5-8}
\textbf{World} & \EWhead{Distinct}{skills} & \EWhead{Unique}{items} & \EWhead{Max. distance}{km} & \textbf{Wood} & \textbf{Stone} & \textbf{Iron} & \EWhead{Diamond}{reached / 3}\\
\midrule
Pristine & 30.7 & 36.3 & 4.2 & 6.7 & 10.3 & 36.7 & N/A (0/3)\\
Lake & \EWcell{\EWbest{45.3}}{\EWgain{\EWup\ 47.6\%}} & \EWcell{\EWbest{54.7}}{\EWgain{\EWup\ 50.7\%}} & \EWcell{12.4}{\EWneutral{\EWup\ 195.2\%}} & \EWcell{6.7}{\EWneutral{= 0.0\%}} & \EWcell{8.7}{\EWgain{\EWdown\ 15.5\%}} & \EWcell{\EWbest{19.0}}{\EWgain{\EWdown\ 48.2\%}} & N/A (0/3)\\
Lower $-300$ m & \EWcell{44.3}{\EWgain{\EWup\ 44.3\%}} & \EWcell{52.0}{\EWgain{\EWup\ 43.3\%}} & \EWcell{18.3}{\EWneutral{\EWup\ 335.7\%}} & \EWcell{5.3}{\EWgain{\EWdown\ 20.9\%}} & \EWcell{9.0}{\EWgain{\EWdown\ 12.6\%}} & \EWcell{22.0}{\EWgain{\EWdown\ 40.1\%}} & 115.5 (2/3)\\
Raise $+1000$ m & \EWcell{33.7}{\EWgain{\EWup\ 9.8\%}} & \EWcell{38.7}{\EWgain{\EWup\ 6.6\%}} & \EWcell{4.6}{\EWneutral{\EWup\ 9.5\%}} & \EWcell{5.7}{\EWgain{\EWdown\ 14.9\%}} & \EWcell{9.3}{\EWgain{\EWdown\ 9.7\%}} & \EWcell{19.3}{\EWgain{\EWdown\ 47.4\%}} & N/A (0/3)\\
Desert & \EWcell{39.3}{\EWgain{\EWup\ 28.0\%}} & \EWcell{44.0}{\EWgain{\EWup\ 21.2\%}} & \EWcell{13.2}{\EWneutral{\EWup\ 214.3\%}} & \EWcell{\EWbest{5.0}}{\EWgain{\EWdown\ 25.4\%}} & \EWcell{\EWbest{8.0}}{\EWgain{\EWdown\ 22.3\%}} & \EWcell{22.3}{\EWgain{\EWdown\ 39.2\%}} & 86.5 (2/3)\\
Ordered edits & \EWcell{30.3}{\EWloss{\EWdown\ 1.3\%}} & \EWcell{35.0}{\EWloss{\EWdown\ 3.6\%}} & \EWcell{21.4}{\EWneutral{\EWup\ 409.5\%}} & \EWcell{8.3}{\EWloss{\EWup\ 23.9\%}} & \EWcell{10.7}{\EWloss{\EWup\ 3.9\%}} & \EWcell{50.3}{\EWloss{\EWup\ 37.1\%}} & 103.0 (1/3)\\
\bottomrule
\end{tabular}
\caption{Open-ended Minecraft exploration. Means over three 160-iteration Voyager trials per world. Percentages show changes from the unedited world; green marks higher learning counts or fewer iterations. Diamond times average only trials that reached the tier, with counts in parentheses. N/A means no trial reached it.}
\label{tab:voyager}
\end{table*}
 \begin{table}[t]
\centering\EWtablesize
\renewcommand{\arraystretch}{1.15}
\setlength{\tabcolsep}{3.7pt}
\begin{tabular}{@{}lccc@{}}
\toprule
\textbf{Library} & \EWhead{Goal reached}{iteration \EWdown} & \EWhead{Total}{iterations \EWdown} & \EWhead{Unique}{items}\\
\midrule
Pristine & 27.7 & 28.3 & 21.0\\
Ordered edits & \EWbest{18.3} & \EWbest{18.3} & 19.0\\
\bottomrule
\end{tabular}
\caption{Skill transfer to a held-out spawn. Means of three trials per library, a golden-sword goal, and a 50-iteration budget.}
\label{tab:transfer}
\end{table}

\subsection{Transfer to an image canvas}\label{sec:canvas-results}
We apply the same editing procedure to a Stable Diffusion canvas to test whether local editing carries over beyond terrain generation. In the panorama examples, MultiDiffusion changes content across the image, while our method concentrates changes around the requested edit ( Appendix Figures~\ref{fig:panorama-compare} and~\ref{fig:panorama-compare-2}). Figure~\ref{fig:canvas-story} shows how edits accumulate on the same canvas as a lake, village, and flowers are added.

In the consistency tests, replaying the same edit history reproduces the same latent values at both tested batch sizes. When we process one window at a time, overlapping queries also return identical latent values at shared locations. When we batch eight windows, overlapping queries can disagree even though replay remains exact. The canvas thus shows that local editing and replay carry over to a second generator, while agreement across queries depends on how the windows are processed.

\subsection{Minecraft and embodied agents}\label{sec:agent-results}
Figure~\ref{fig:engine-edits} shows how successive edits create different versions of the same Minecraft world. This lets us vary the terrain while keeping the agent configuration fixed. We use these variants to ask two questions: how terrain changes what Voyager acquires during open-ended exploration, and how skill libraries learned in different versions compare on the same goal at a held-out location.

\begin{figure}
    \centering
    \includegraphics[width=\linewidth]{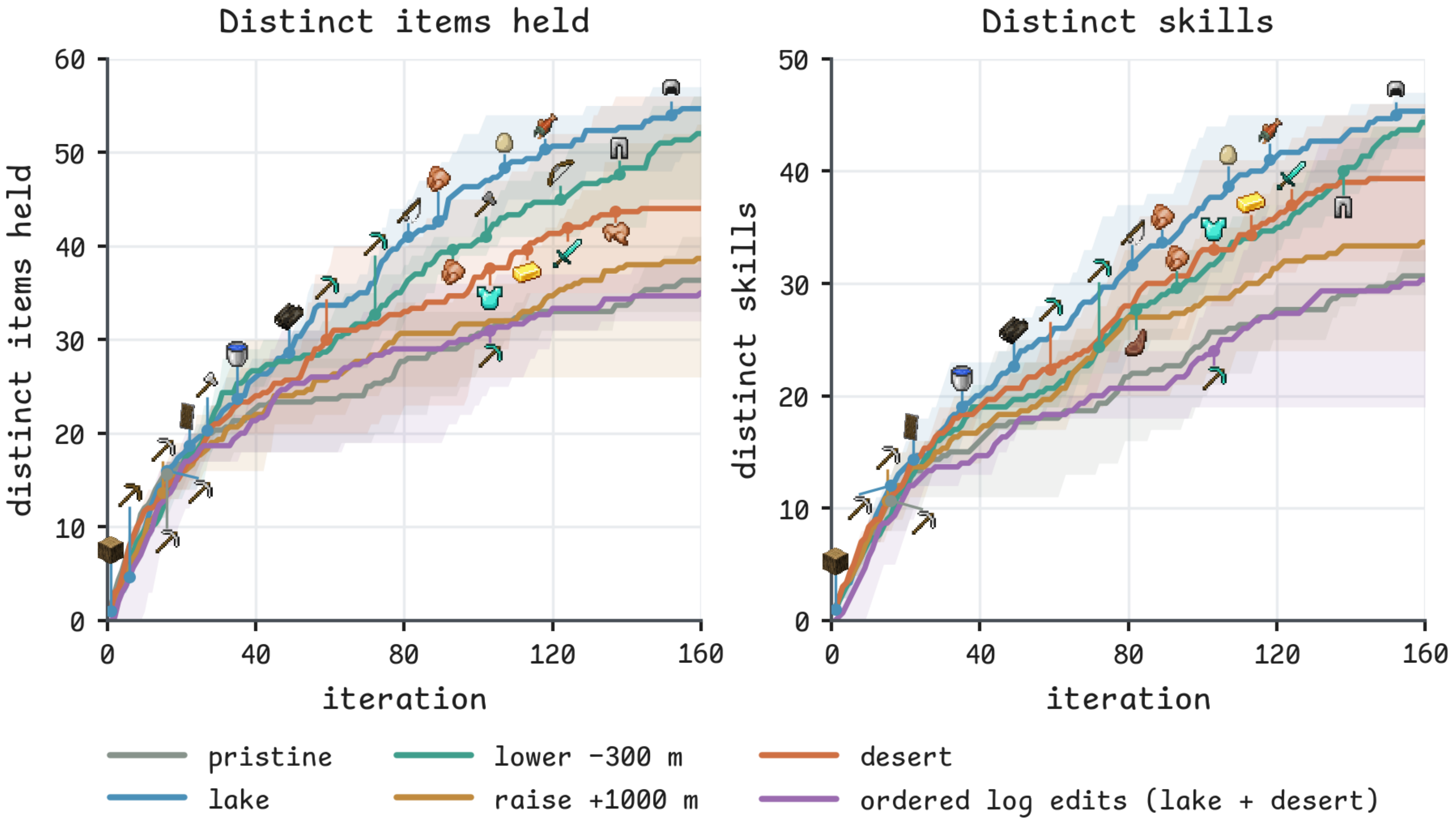}
    \caption{Cumulative unique items and distinct skill families over 160 iterations. Lines are three-trial means; shading shows minima and maxima, not confidence intervals.}
    \label{fig:voyager_skills}
\end{figure}

Voyager acquires more skills and items than in the unedited world in four of the five terrain variants (Table~\ref{tab:voyager}; Figure~\ref{fig:voyager_skills}). The lake increases the mean skill count from 30.7 to 45.3 and the mean item count from 36.3 to 54.7, the highest counts in the study. Yet none of the three lake runs reaches diamond, while two of three runs reach it in both the lowered and desert worlds. The ordered edits also yield slightly fewer skills and items than the unedited world. A larger repertoire and deeper tool progression are therefore distinct outcomes of changing the terrain.

\begin{figure}
    \centering
    \includegraphics[width=\linewidth]{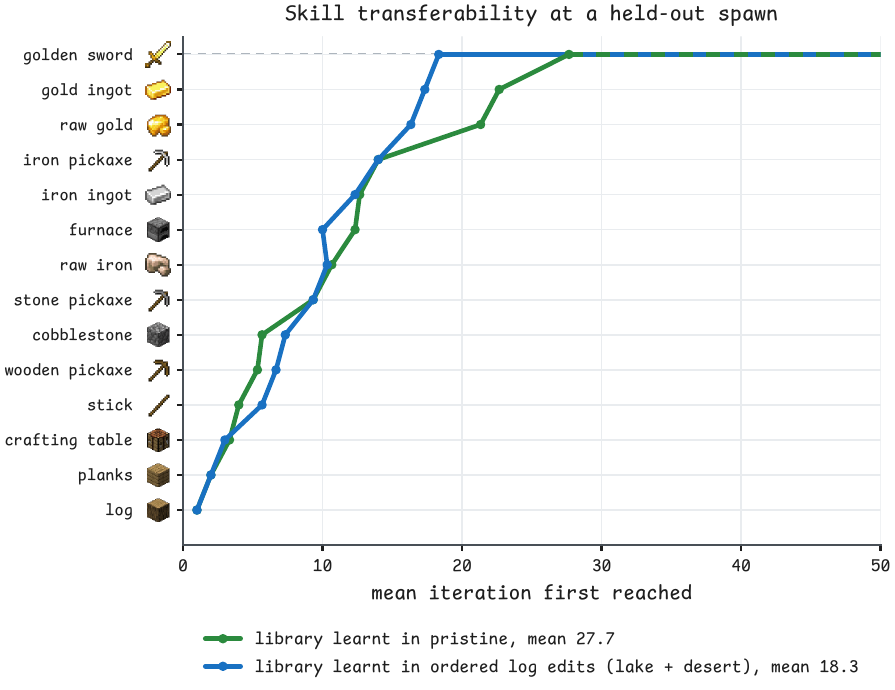}
    \caption{Golden-sword progression at a held-out spawn. Lines summarize three-trial mean progress through ordered milestones. Legend values give mean first-goal-reaching iteration.}
    \label{fig:voyager_golden_sword}
\end{figure}

With the ordered-edit library, Voyager first obtains the golden sword after 18.3 iterations on average, compared with 27.7 for the unedited-world library (Table~\ref{tab:transfer}; Figure~\ref{fig:voyager_golden_sword}). The unedited-world library yields more unique items (21.0 vs. 19.0). The edited-world library helped Voyager reach this goal sooner without collecting more item types.

 \section{Conclusion}
\label{sec:conclusion}

We introduced \method, a training-free method for making persistent local edits to diffusion-generated worlds. Edited terrains can be reproduced on demand via a seed value and an ordered edit history, along with the reuse of cached windows outside the edit footprint. The method met the fidelity criterion against full regeneration on all four scored edit types, producing lower boundary scores than feathered pasting, and also reducing the number of generated windows affected by an edit. In Minecraft, we studied how terrain variants changed what a Voyager agent learned, how many distinct unique skills it accumulated along the way, also experimenting on one held out transfer based task. Future work could test whether edits preserve other parts of the game world, such as biomes and block states, and compare skill transfer across more goals.

 \FloatBarrier
\section{LLM Usage Statement}
\label{sec:LLM Usage Statement}

We have used large language model (LLM) AI assistants namely Anthropic's Claude Opus 5.5 to polish the grammar, sentence structuring, and coherence in the text. All suggested edits were reviewed by the authors of this manuscript. OpenAI's GPT-5.6 has been used to generate a draft visual illustration (Figure \ref{fig:editableworldsillustration}) for the manuscript, which was reviewed and refined by the authors. Voyager experiments used OpenAI's GPT-4.1 for the runs.

 {
    \small
    \bibliographystyle{plainnat}

}

\clearpage
\renewcommand{\topfraction}{0.9}
\renewcommand{\dbltopfraction}{0.95}
\renewcommand{\bottomfraction}{0.8}
\renewcommand{\textfraction}{0.07}
\renewcommand{\floatpagefraction}{0.85}
\renewcommand{\dblfloatpagefraction}{0.85}
\setcounter{topnumber}{3}
\setcounter{dbltopnumber}{3}
\setcounter{totalnumber}{5}
\appendix
\raggedbottom
\section*{Supplementary Material}
\label{sec:appendix}
This supplement describes the execution settings and assumptions including evaluation, giving additional terrain and image experiment's examples, and expanding the Minecraft agent experiments. There are two parts to this supplement: Part~I describes the terrain and image editing experiments, and the design of the human perceptual study. Part~II covers the Minecraft embodied-agent exploration experiments and describes how we connect the game engine and how edits are made during gameplay. Both parts have three sections: method, evaluation, and results.

\section*{Part I: Terrain and image editing}
\addcontentsline{toc}{section}{Part I: Terrain and image editing}

\section{Method}
\label{sec:appendix-implementation}

\subsection{World state and edit records}
\label{sec:appendix-records}
As defined in Section~\ref{sec:formulation}, a world is identified by its seed value $s$ and ordered edit history $E_t$ under a pretrained generator. Accepted requests are stored as edit records containing an operation, a finite geometry, and resolved parameters. The terrain interface supports $\tau_t\in\{\textsc{Raise},\textsc{Carve/Lower},\textsc{Flatten},\textsc{Coast},\textsc{Climate}\}$ edits. Each record $e_t=(\tau_t,G_t,\alpha_t)$ is stored as a JSON object. The geometry $G_t$ is given in kilometres with different geometries for example:  a disk with its centre and radius or, a rectangle with its centre, width, and height, or a stroke with a polyline and its width. The parameters $\alpha_t$ hold the feather width and one parameter to be changed per operation: an elevation change in metres for different kinds of terrain edits; a target elevation in metres for flattening; and, for climate edits shifts in temperature, temperature variability, precipitation, and precipitation variability. Climate and precipitation edits are given in terms of standard deviations and converted to physical units using the generator's saved statistics. Replaying the edits from scratch executes the stored records in order from an empty cache. It can directly utilize the saved JSON objects to rebuild the edits. 

\subsection{Containment and downstream influence}
\label{sec:appendix-containment}
Locality consists of a containment mask $m_t$ which defines the edit boundary and an output footprint $F_t$ which is used to calculate the cells to be regenerated during the edit. $m_t=1$ inside $G_t$ and decays across the feather width $f$ to 0 following the expression $\tfrac{1}{2}\bigl(1+\cos(\pi d/f)\bigr)$, where $d$ is the distance outside $G_t$. To apply the history, we start from the pristine Perlin-noise-based conditioning and add the change set by each record's parameters $\alpha_t$, weighted by that record's own mask, in the order the records appear in $E_t$; every edit in the log therefore contributes to the edited conditioning. This is followed by the layout stage, which generates both a pristine world using $E_0$, and an edit conditioned world, and does a weighted addition of the two generated worlds using the elementwise maximum of the masks of all edits in in the log. This ensures that the pristine map is maintained where the mask values equals 0. Later stages depend on overlapping windows beyond the mask as well, since refinement and decoding windows overlap with their neighbors on their respective scales (Section~\ref{sec:appendix-generator}). The output footprint $F_t$ therefore starts from the coarse cells covered by $G_t$ and its feather of width $f$, is stretched beyond $f$ to include earlier edits masks that share a coarse window, and is extended to every refinement and decoding window that reads these cells, such that the regeneration of its neighbouring pixels keeps the coherence. Section~\ref{sec:appendix-stress} compares $W_t$ with $W_{t-1}$ outside $F_t$.

\subsection{Ordered updates and cache reuse}
\label{sec:appendix-ordering}

Each update request received by the generator contains an edit $e_t$ which is appended to the edit log $E_t$, with each log entry being unmodified. We then perform an invalidation step, which keeps the windows outside of $F_t$ bit exact and only invalidates and recomputes the region within $F_t$. Edits on the map are applied when the request query $Q$ asks for the terrain coordinates to be rendered. The edit order also carries relevance for the flatten operation only, which pulls conditioning toward its target weighted by its own mask. Flatten's sequential positioning in the log also affects other types of edits which strictly don't possess sequential dependency, like climate and elevation based edits (being commutative in nature). Full replay rebuilds everything from the seed and history after clearing the cache.

\section{Evaluation}
\label{sec:appendix-protocols}

\subsection{Terrain comparisons}
\label{sec:appendix-terrain-comparisons}

The terrain boundary comparison reported in Table \ref{tab:terrain-editing} comprises 300 conditions: five edit families—RAISE, CARVE, FLATTEN, COAST, and CLIMATE—evaluated at three radii (30, 150, and 600 km) across twenty held-out sites. Every condition is evaluated with all six methods: full regeneration, EditableWorlds, hard paste, feathered paste, procedural brush, and masked SDEdit, with the last two applied in height-field space. Table~\ref{tab:terrain-editing} reports the median edit-edge score across these conditions for full regeneration, EditableWorlds, hard paste, and feathered paste. For our runs, we have used feather width value of $f=23km$. The three radius values are $r = 30$, $150$, or $600$ km. centered on the site. Raising adds 1{,}500\,m, flattening sets a target elevation of 400\,m, coastline edits add 700\,m at coastal sites, and climate edits lower precipitation by one standard deviation. Carving lowers the terrain by 1{,}000\,m along a straight stroke about $2.2r$ long and $\max(r/3, 15\,\text{km})$ wide, where $r$ is the radius value. The elevation-space comparison reported in Table~\ref{tab:elevation-space} uses thirty of these conditions: RAISE, CARVE, and FLATTEN, each evaluated at two radii (30 and 150 km) across five held-out sites. Table~\ref{tab:elevation-space} reports faithfulness error and boundary score for all six methods on this subset. The paired locality comparison reported in Table~\ref{tab:exactness} uses forty of the 300 conditions: the 150\,km RAISE, CARVE, FLATTEN, and COAST edits at ten of the held-out sites. For each condition, we query a tile that crosses the edit footprint and compare the exterior elevation of EditableWorlds and of full regeneration with the unedited terrain.

\subsection{Fidelity and terrain features}
\label{sec:appendix-fidelity}
We report three terrain measures. Fidelity error measures agreement with the requested edit (Tables~\ref{tab:elevation-space} and~\ref{tab:ew-fidelity-uncertainty}). Boundary quality is summarized by the median edit-edge score in Table ~\ref{tab:terrain-editing} for the 300-condition terrain comparison and by the boundary score in Table ~\ref{tab:elevation-space} for the thirty-condition elevation-space comparison. Matched interior feature distance measures the similarity of terrain features inside the edited region to the reference terrain (Section~\ref{sec:appendix-frontier}). The fidelity error for raising and carving is the median absolute difference between the achieved and requested elevation change, divided by the requested change. For flattening, the requested change at each pixel is the difference between the target and the original elevation, and the error is normalized by the median magnitude of that change. Coastline edits are scored by the fraction of pixels inside the edit that end up at or below the sea level, and climate edits have no scalar fidelity measure. The prespecified fidelity criterion tests whether the composite is non-inferior to full regeneration: for each edit family, its median fidelity error may exceed that of full regeneration by at most 10\% of the full-regeneration median.

\subsection{Human perceptual study}
\begin{figure}[!htbp]
  \centering
  \begin{subfigure}[h!]{\linewidth}
    \centering
    \includegraphics[width=\linewidth]{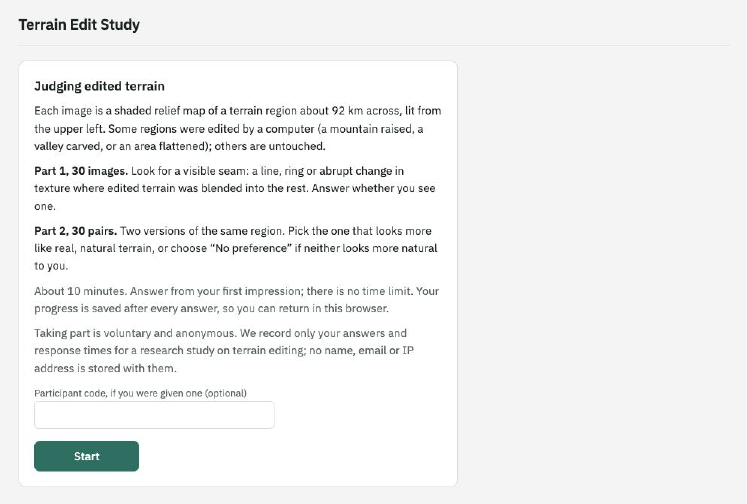}
    \caption{Instructions shown to the participants before the study.}
    \label{fig:human-study-instructions}
  \end{subfigure}\\[6pt]
  \begin{subfigure}[h!]{\linewidth}
    \centering
    \includegraphics[width=\linewidth]{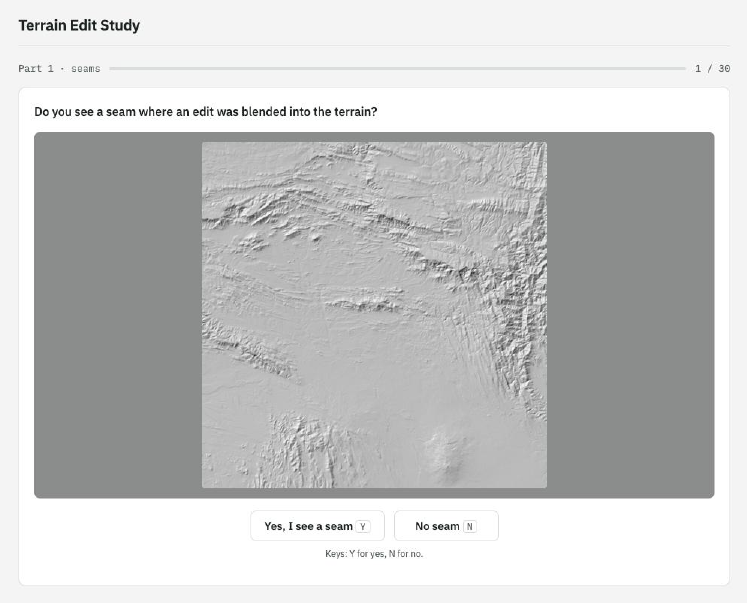}
    \caption{Part 1: Seam detection on a single relief image.}
    \label{fig:human-study-seam}
  \end{subfigure}\\[6pt]
  \begin{subfigure}[h!]{\linewidth}
    \centering
    \includegraphics[width=\linewidth]{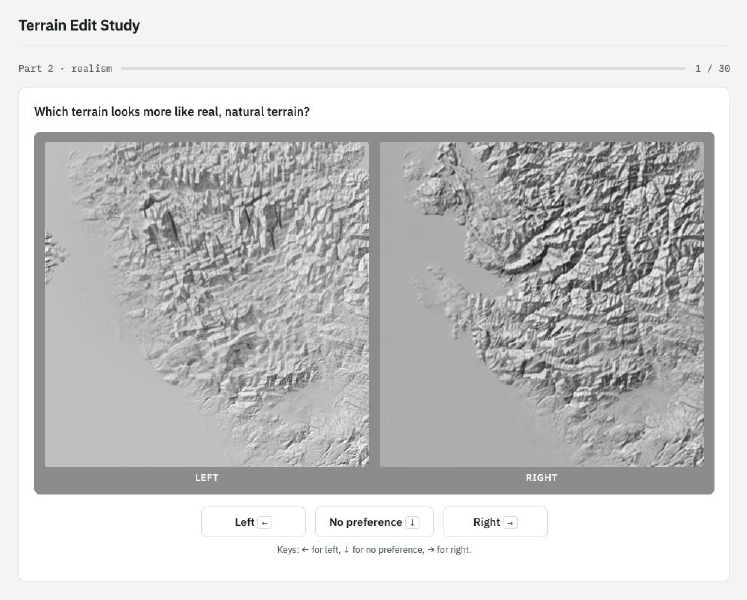}
    \caption{Part 2: Realism comparison of the same region.}
    \label{fig:human-study-realism}
  \end{subfigure}
  \caption{Interface of the human perceptual study. Raters first judge whether a seam is visible in each of 30 shaded relief images, then choose the more natural terrain in each of 30 side-by-side pairs, or select no preference.}
  \label{fig:human-study}
\end{figure}

To analyze the naturality of the edits, we conducted a blind web-based study with human observers. The study images were selected from the 30 edits in the elevation-space comparison (Section~\ref{sec:appendix-terrain-comparisons}): raise, carve and flatten, each at small (30 km radius) and medium (150 km radius) size, at 5 held-out sites. This covered images edited from procedural brush, SD inpainting, InstructPix2Pix, full regeneration, and EditableWorlds, with the unedited terrain as a control. Every image is a grayscale shaded-relief render lit from the upper left (315° azimuth, 45° elevation). Each render covers a 1,024-pixel tile, about 92 km across, and is shown at 512 pixels. Each study session with an anonymous participant begins with a task description and consent statement as shown in Figure ~\ref{fig:human-study-instructions}. 

Each session has two parts, which measure Seam detection (Part 1) and Realism (Part 2). Part 1 of the study covers whether the boundary of an edit is visible where participants are shown 30 single terrain images on a neutral grey background and they have to pick Yes or No as a response to the prompt "Do you see a seam where an edit was blended into the terrain?" Figure ~\ref{fig:human-study-seam}. In Part 2, participants judged whether the terrain as a whole looked natural relative to another method's output for the same edit. Participants were shown 30 side-by-side pairs of two methods' outputs for the same edit, where the picked an image as response to "Which terrain looks more like real, natural terrain?" Figure ~\ref{fig:human-study-realism}.

\subsection{Generator and execution parameters}
\label{sec:appendix-generator}
\label{sec:appendix-exact}

There are three stages to how a generator processes an edit in a world (Figure \ref{fig:maps}), each utilizing overlapping windows, first being the layout stage, where the edit is conditioned and composed in tiles of $64\times64$ coarse cells with stride 48. Refinement stage conditions $64\times64$ latent pixels with stride 32 using $4\times4$ coarse cells from the layout stage, with an overlap of 32 pixels in the latent space and the process denoises for two steps, and averages the overlapping latents between the passes. Decoder stage runs on this averaged denoised latents, to produce a $512\times512$ native pixels terrain, with stride 384.  An edit affects and generates the windows that read the edited coarse cells with all other cached windows remaining valid.

Exact locality and replay require that the same seed, history, and location always produce identical values. The execution protocol $\pi$ therefore fixes how the generator is run: latent windows are processed one at a time, and every comparison queries the identical tile, $1024\times1024$ native pixels at the same origin. Noise for every step is also sampled from a fixed field indexed by the world seed and position, making it query agnostic.

\begin{table*}[t]
\centering\EWtablesize
\begin{tabular}{@{}lrrr@{}}
\toprule
\textbf{Edit family} & \EWhead{Full regeneration}{error \EWdown} & \EWhead{Composite}{error \EWdown} & \EWhead{Non-inferiority}{margin} \\
\midrule
Raise & 0.54 & 0.24 & $5.42\times10^{-2}$ \\
Carve & 0.51 & 0.22 & $5.1\times10^{-2}$ \\
Flatten & 0.61 & 0.31 & $6.1\times10^{-2}$ \\
Coast & $2.18\times10^{-3}$ & $2.18\times10^{-3}$ & $2.2\times10^{-4}$ \\
\bottomrule
\end{tabular}
\caption{Fidelity tests for different edit types, five site pairs per type, at conditioning noise level $\rho = 0.1$ (Section~\ref{sec:appendix-frontier}). The non-inferiority margin is 10\% of the full-regeneration median. In every family, the composite median error is at most the full-regeneration median plus this margin (Section~\ref{sec:appendix-fidelity}). Coastline error shown here is the fraction of pixels inside the edit that remain at or below sea level.}
\label{tab:ew-fidelity-uncertainty}
\end{table*}

\section{Results}
\label{sec:appendix-terrain}

\subsection{Locality, replay, and incremental evaluation}
\label{sec:appendix-stress}
The edit locality test setting queries a $1024\times1024$-pixel tile which is positioned across the boundary of an edit, so that each comparison contains interior, transition, and exterior pixels. In the forty-condition paired subset (Section~\ref{sec:appendix-terrain-comparisons}), the composite output is unchanged at every exterior pixel, whereas full regeneration changes a median of 96.7\% of exterior pixels by at least one meter (Table~\ref{tab:exactness}). The randomized replay study evaluates 100 edit logs, divided equally among four cases: edits placed on a footprint boundary, overlapping pairs of edits, ordinary placements, and edits smaller than a coarse cell. The logs use disk, rectangle, and stroke geometries; 79 include negative coordinates and 61 contain more than one edit, including every overlapping case. Incremental evaluation and replay from scratch both agree with from-scratch generation in all 100 logs.

\begin{table}[h!]
    \centering
    \scriptsize
    \setlength{\tabcolsep}{4pt}
    \resizebox{\linewidth}{!}{\begin{tabular}{@{}lrrr@{}}
      \toprule
      & \multicolumn{2}{c}{Paired subset} & All conditions \\
      \cmidrule(lr){2-3}\cmidrule(l){4-4}
      & Global regen. & \method & \method \\
      \midrule
      Exterior pixels compared & $20{,}971{,}520$ & $20{,}971{,}520$ & $157{,}286{,}400$ \\
      Exterior pixels changed & $20{,}971{,}382$ & $0$ & $0$ \\
      Median changed by $\geq$1\,m & $96.7\%$ & $0\%$ & $0\%$ \\
      Largest change (m) & $259.7$ & $0$ & $0$ \\
      Conditions unchanged & $0$ of $40$ & $40$ of $40$ & $300$ of $300$ \\
      \bottomrule
    \end{tabular}}
    \caption{Exterior locality. Change outside the certified footprint $F_t$ between the
    edited and unedited worlds, on a $1024\times1024$-pixel tile placed across the edit's
    boundary.}
    \label{tab:exactness}
  \end{table}

\subsection{Sequential terrain edits}
\label{sec:appendix-gallery}
\begin{figure*}[!t]
  \centering
  \setlength{\tabcolsep}{1pt}
  \renewcommand{\arraystretch}{0.5}
  {\small\textbf{(a) Terrain views}}\par\vspace{2pt}
  \begin{tabular}{@{}cccccc@{}}
    & \small Base edit & \small Turn 1 & \small Turn 3 & \small Turn 5 & \small Turn 8 \\[3pt]
    \rotatebox{90}{\makebox[0.161\linewidth][c]{\small Carve a valley}} &
    \includegraphics[width=0.161\linewidth]{figures_pdfs_new/carve/terrain/k0_terrain.pdf} &
    \includegraphics[width=0.161\linewidth]{figures_pdfs_new/carve/terrain/k1_terrain.pdf} &
    \includegraphics[width=0.161\linewidth]{figures_pdfs_new/carve/terrain/k3_terrain.pdf} &
    \includegraphics[width=0.161\linewidth]{figures_pdfs_new/carve/terrain/k5_terrain.pdf} &
    \includegraphics[width=0.161\linewidth]{figures_pdfs_new/carve/terrain/k8_terrain.pdf} \\[2pt]
    \rotatebox{90}{\makebox[0.161\linewidth][c]{\small Raise mountains}} &
    \includegraphics[width=0.161\linewidth]{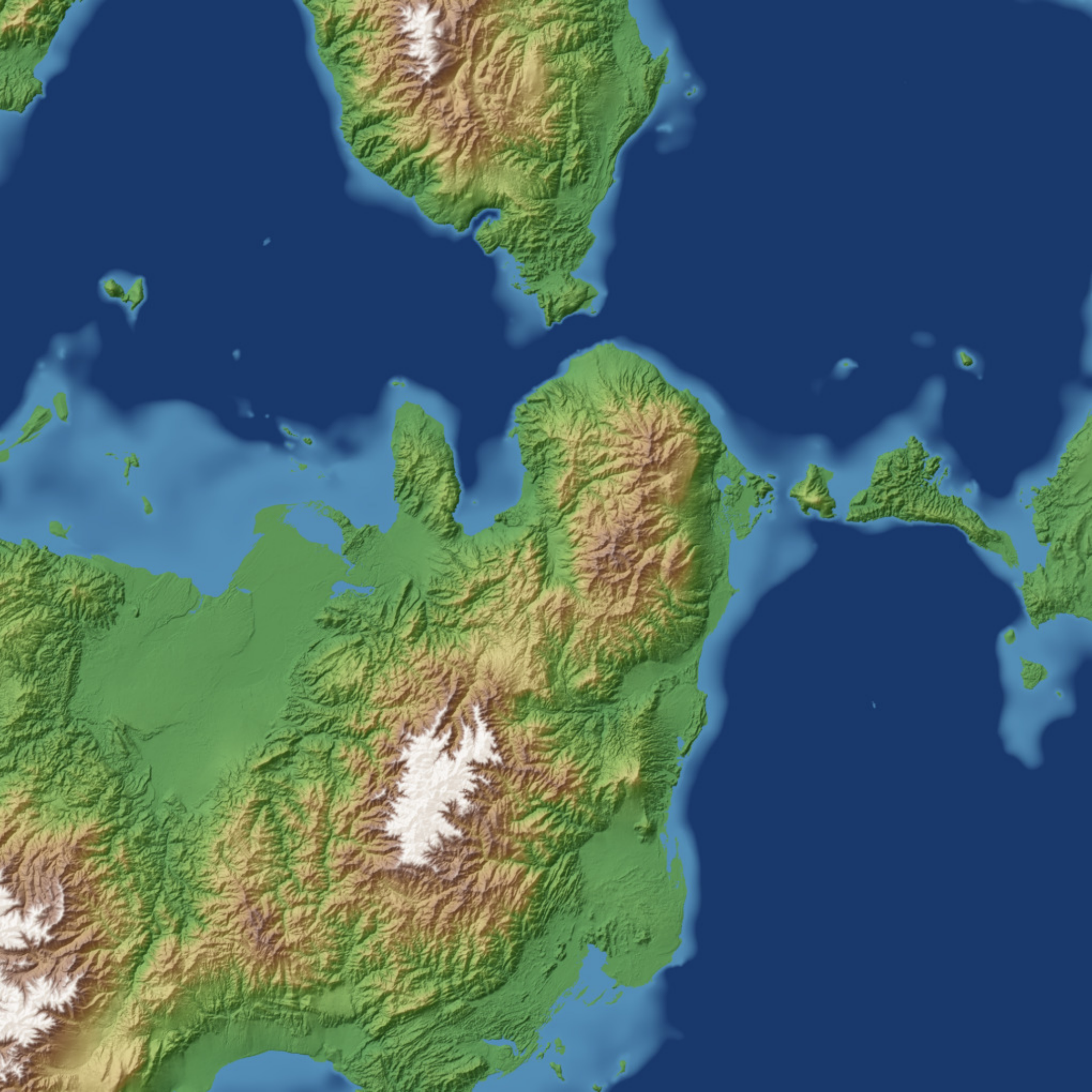} &
    \includegraphics[width=0.161\linewidth]{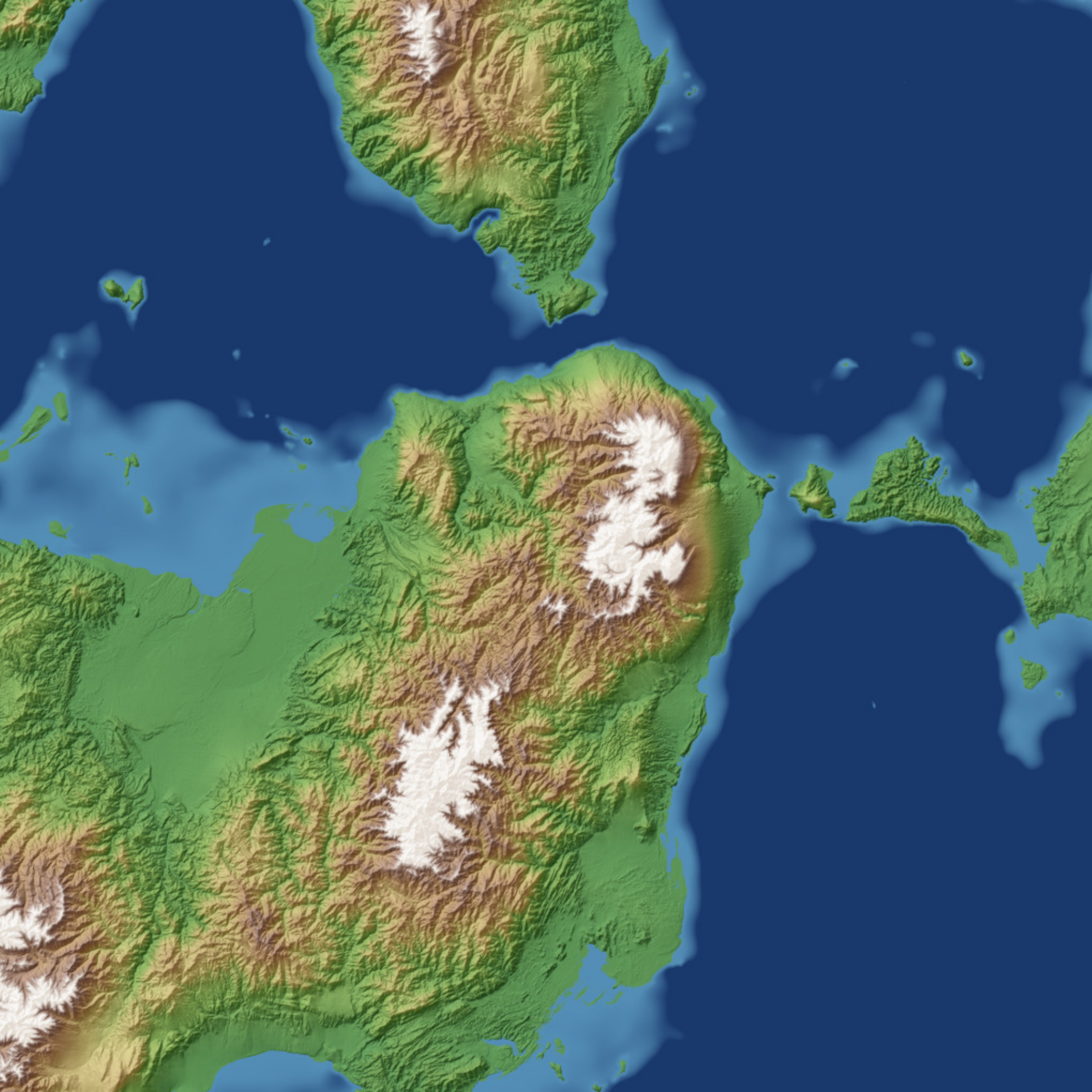} &
    \includegraphics[width=0.161\linewidth]{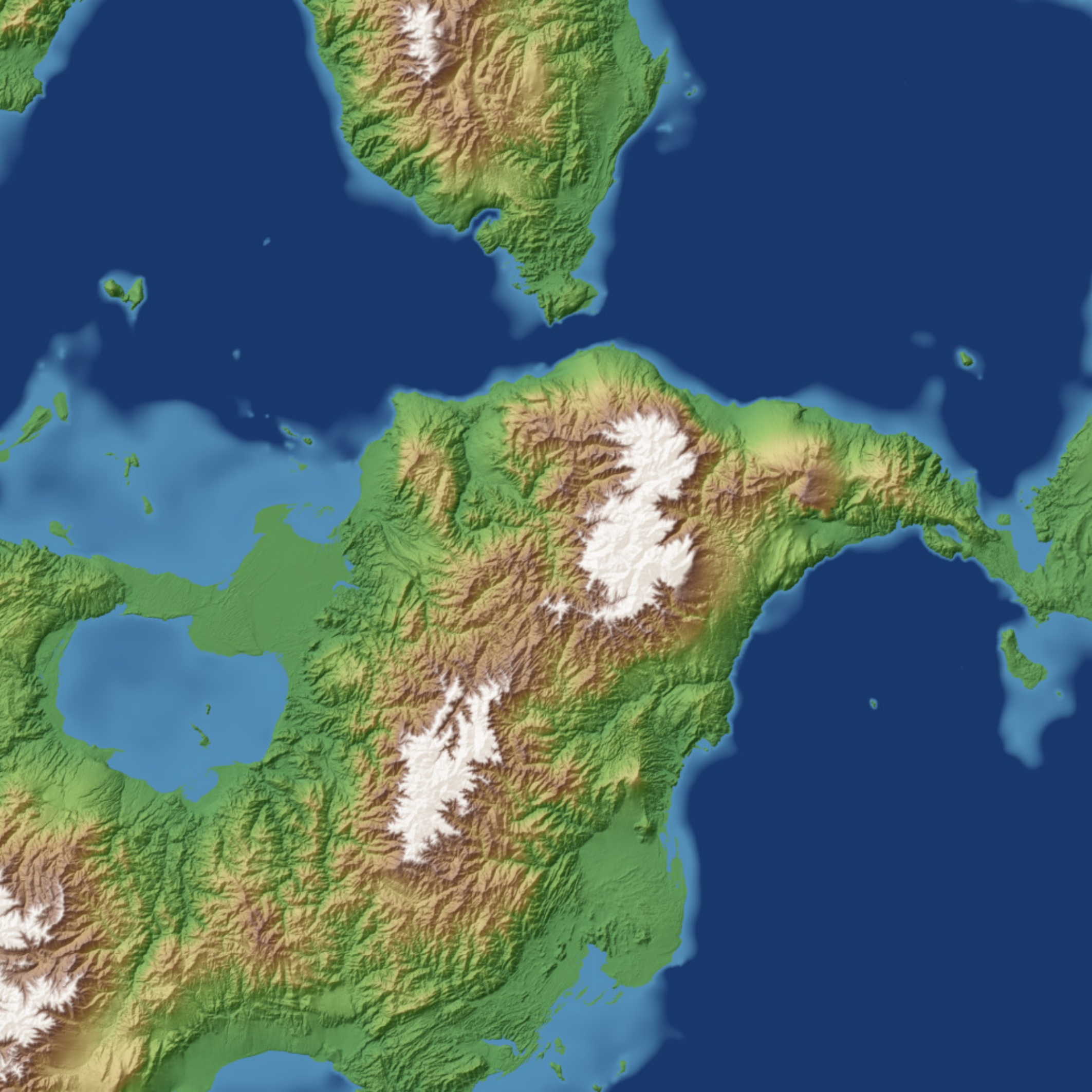} &
    \includegraphics[width=0.161\linewidth]{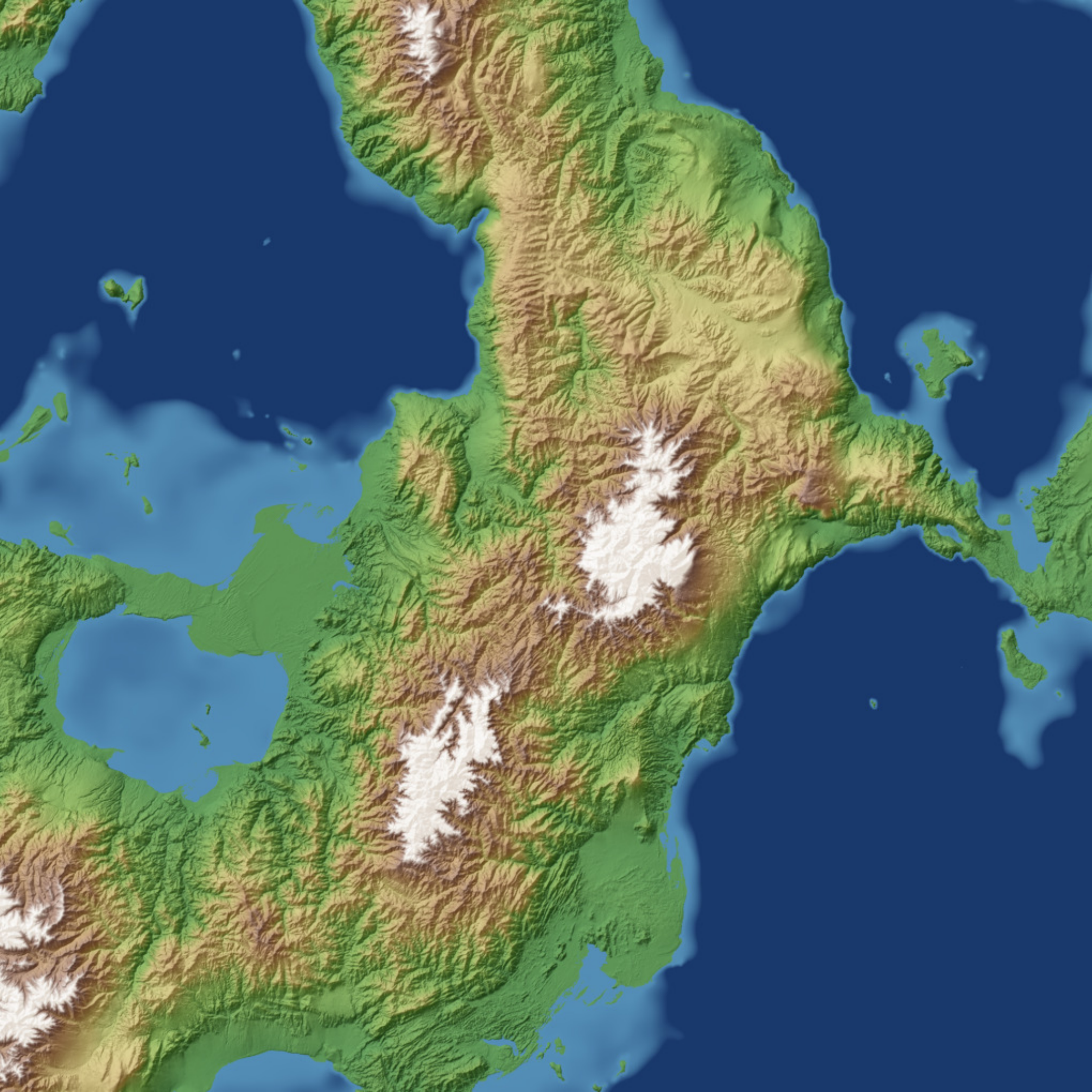} &
    \includegraphics[width=0.161\linewidth]{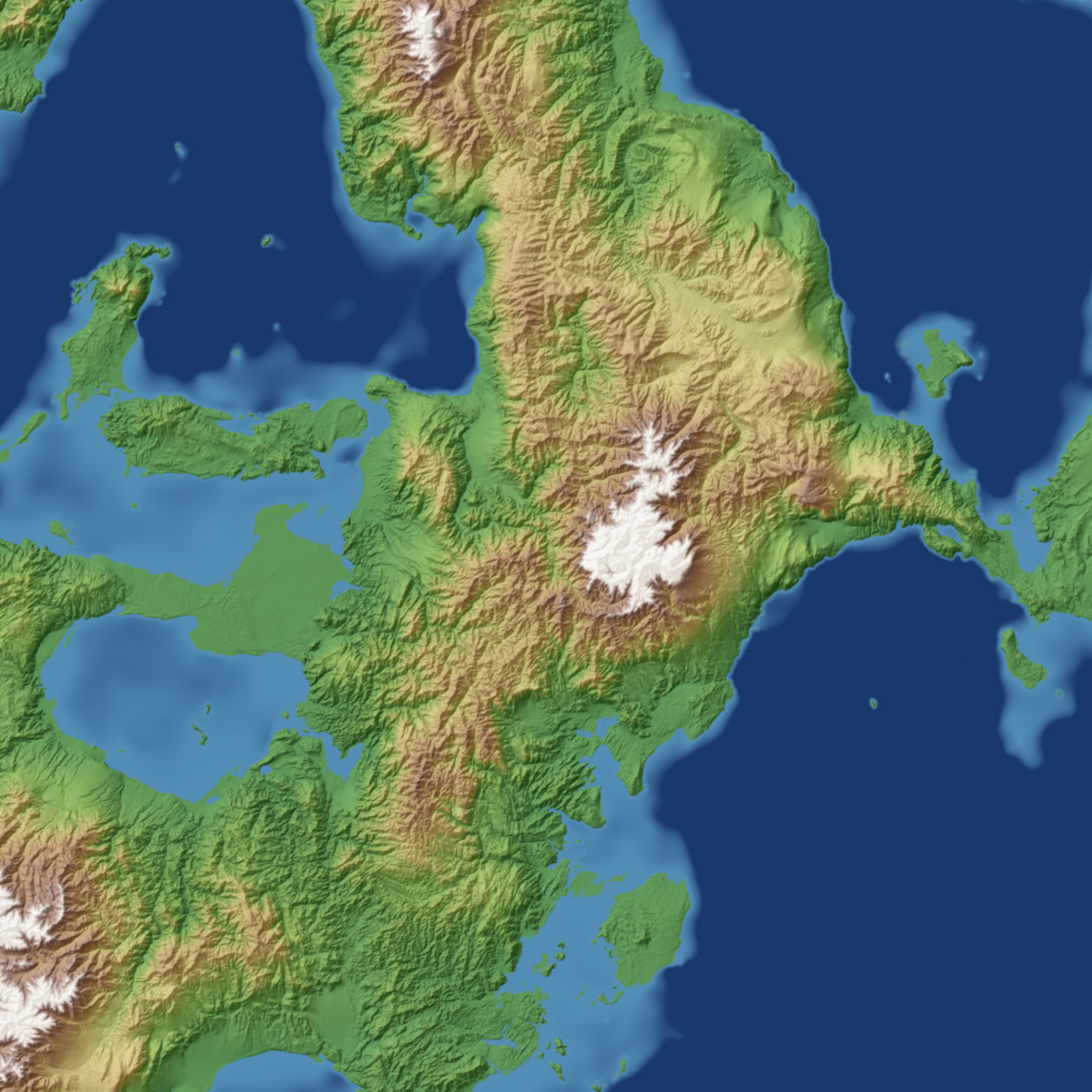} \\[2pt]
    \rotatebox{90}{\makebox[0.161\linewidth][c]{\small Raise a coastline}} &
    \includegraphics[width=0.161\linewidth]{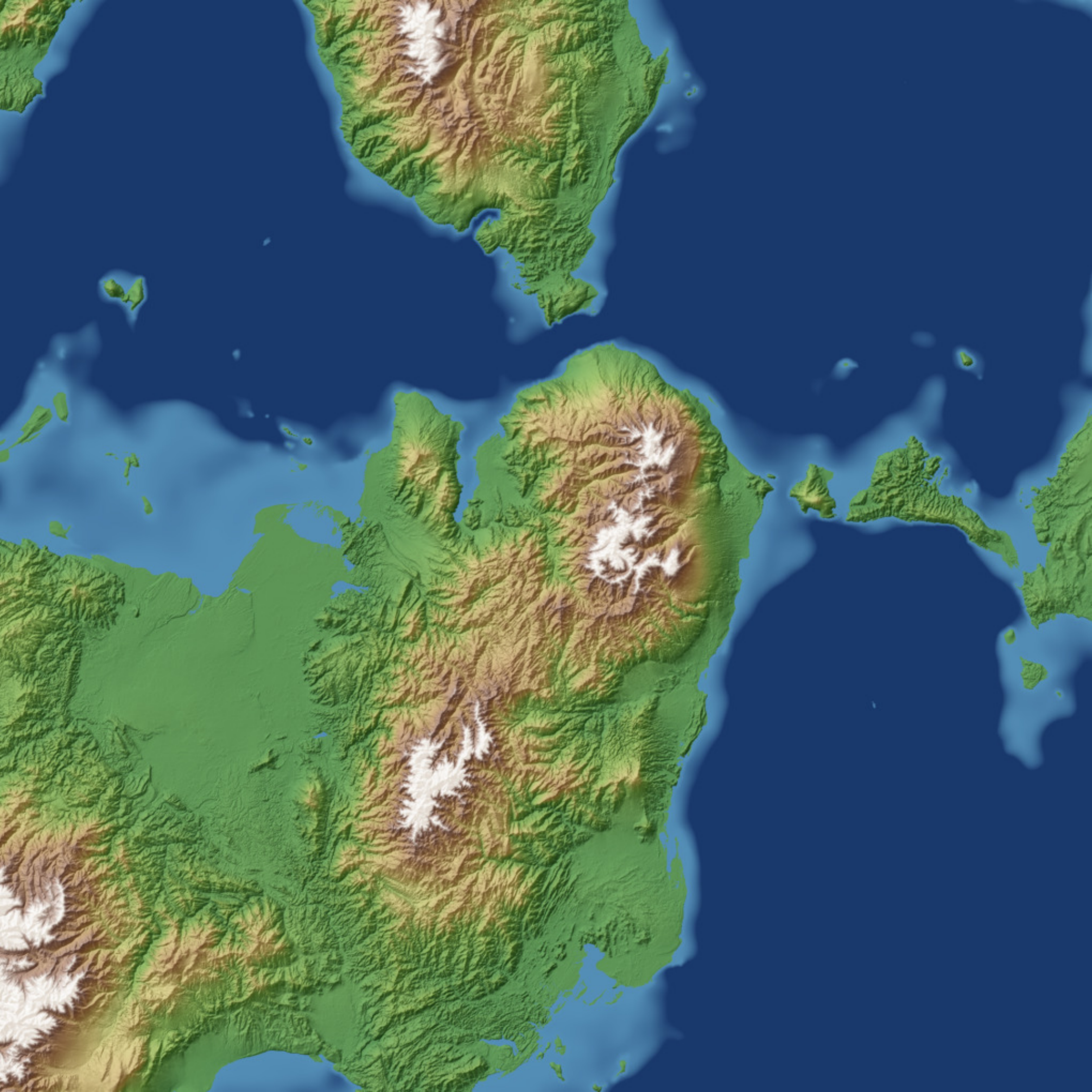} &
    \includegraphics[width=0.161\linewidth]{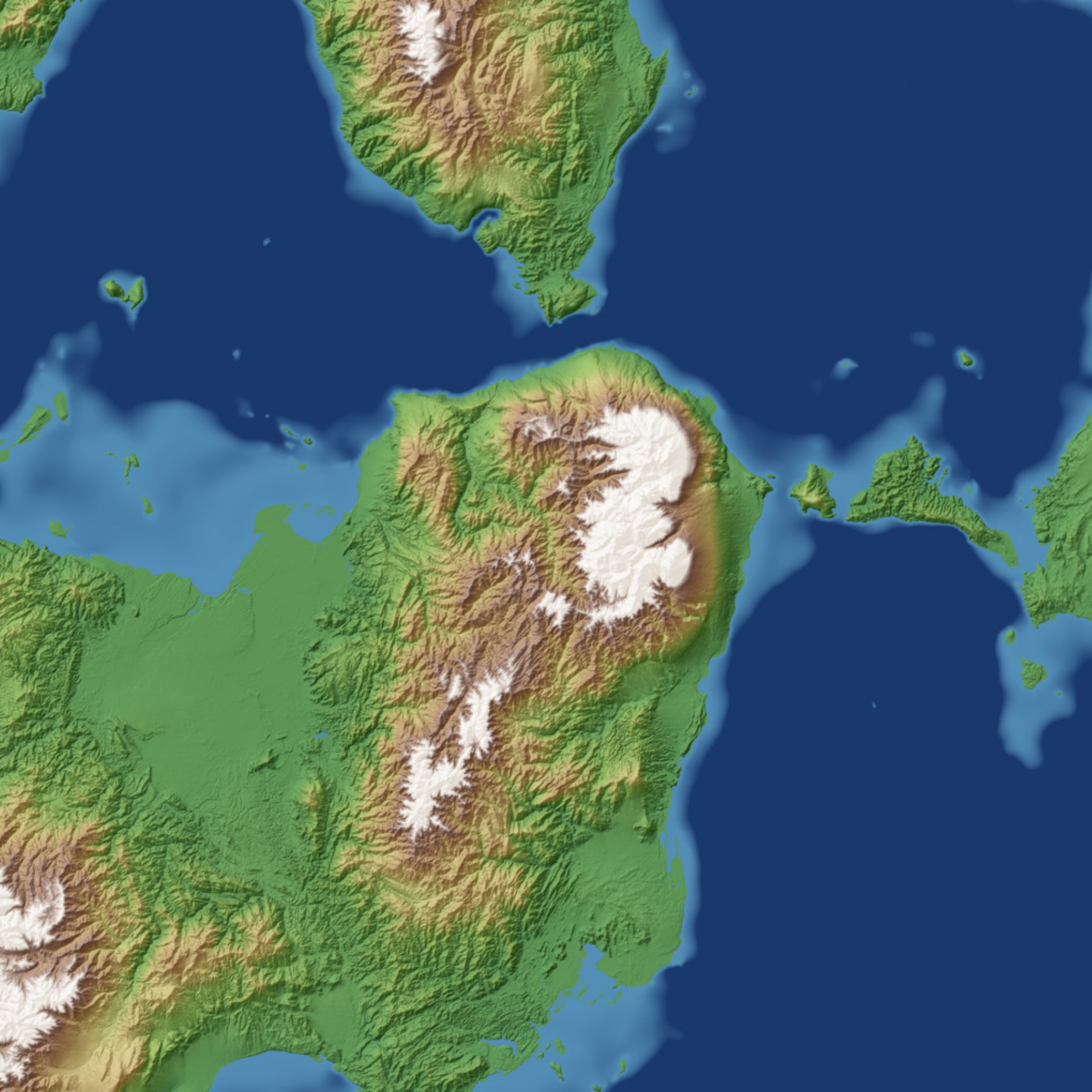} &
    \includegraphics[width=0.161\linewidth]{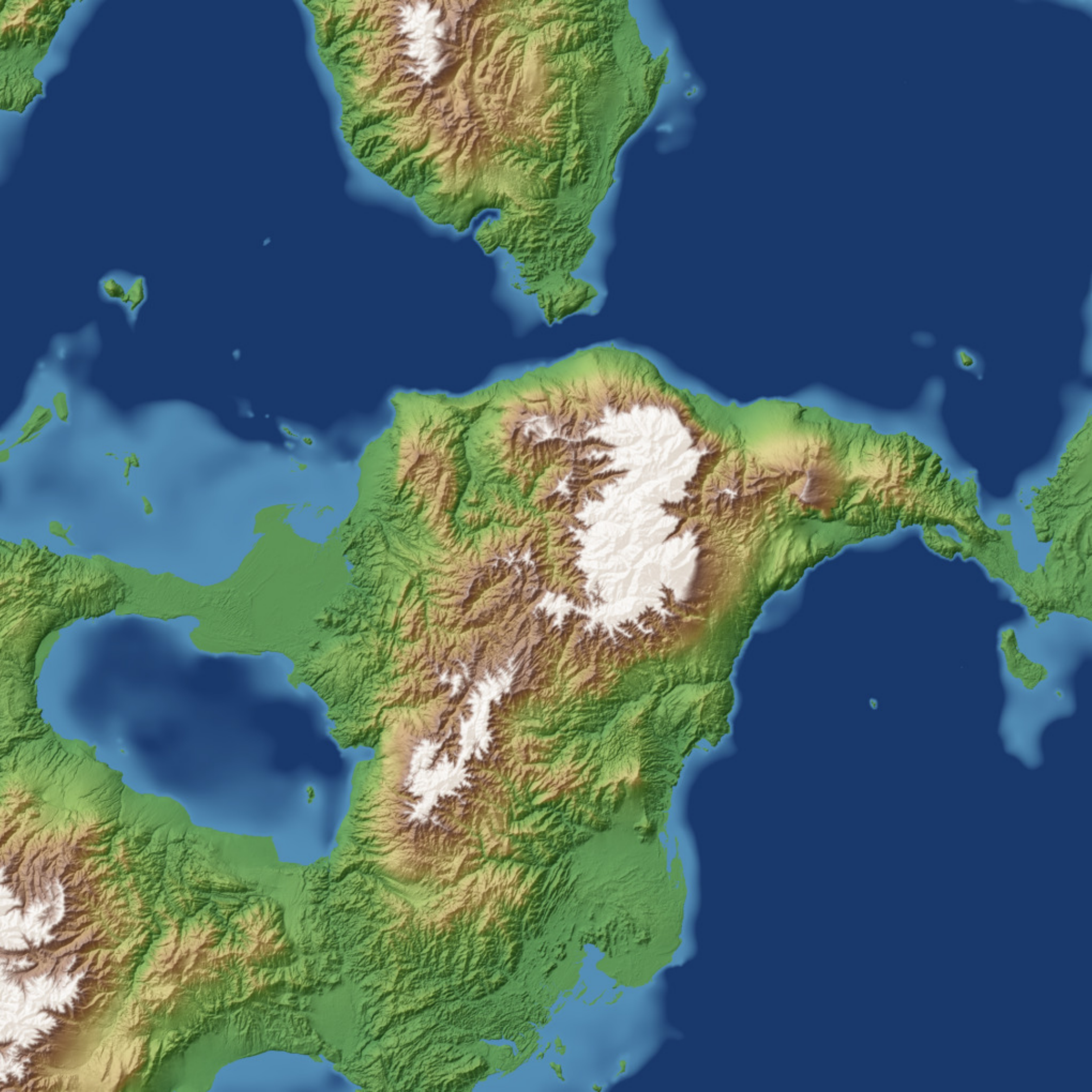} &
    \includegraphics[width=0.161\linewidth]{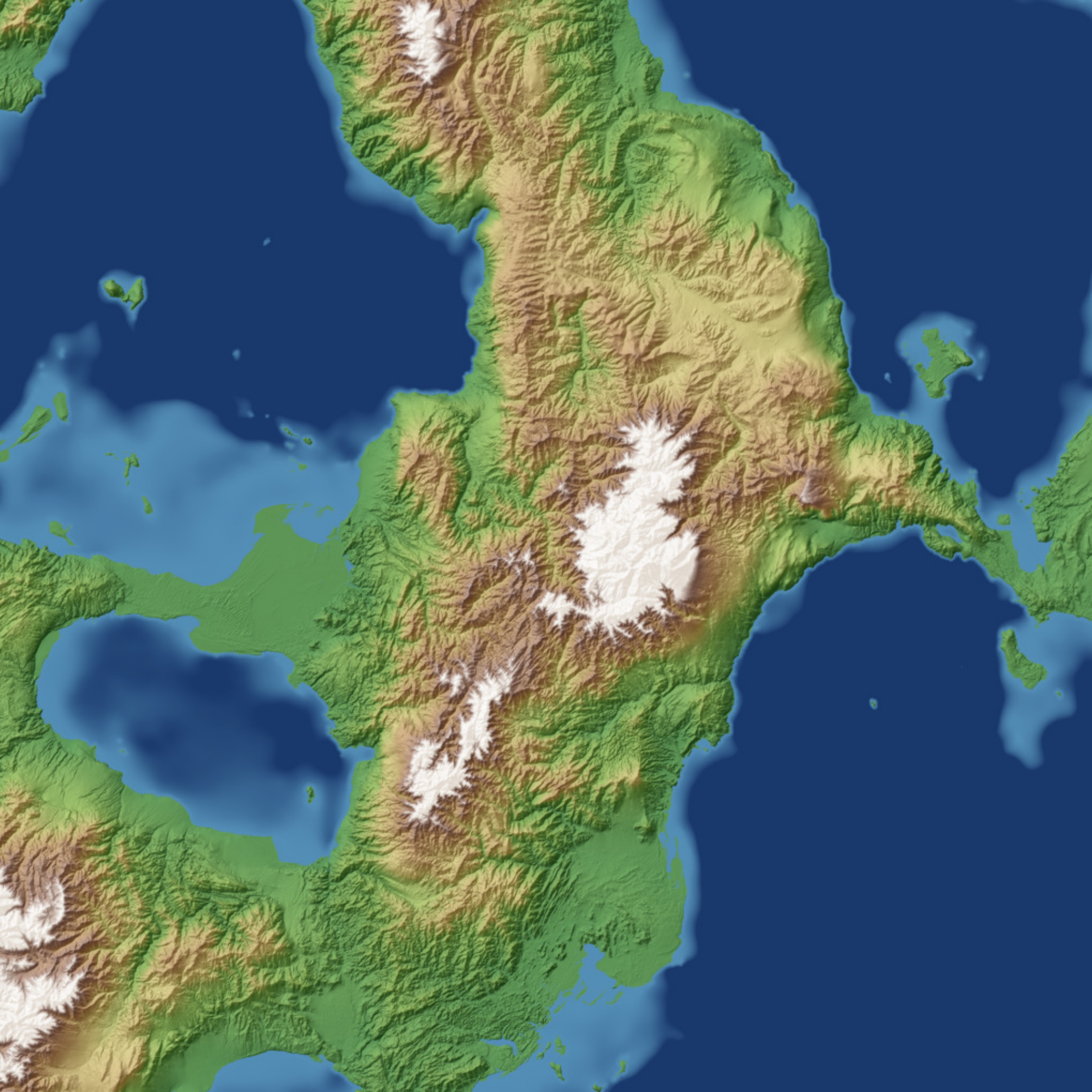} &
    \includegraphics[width=0.161\linewidth]{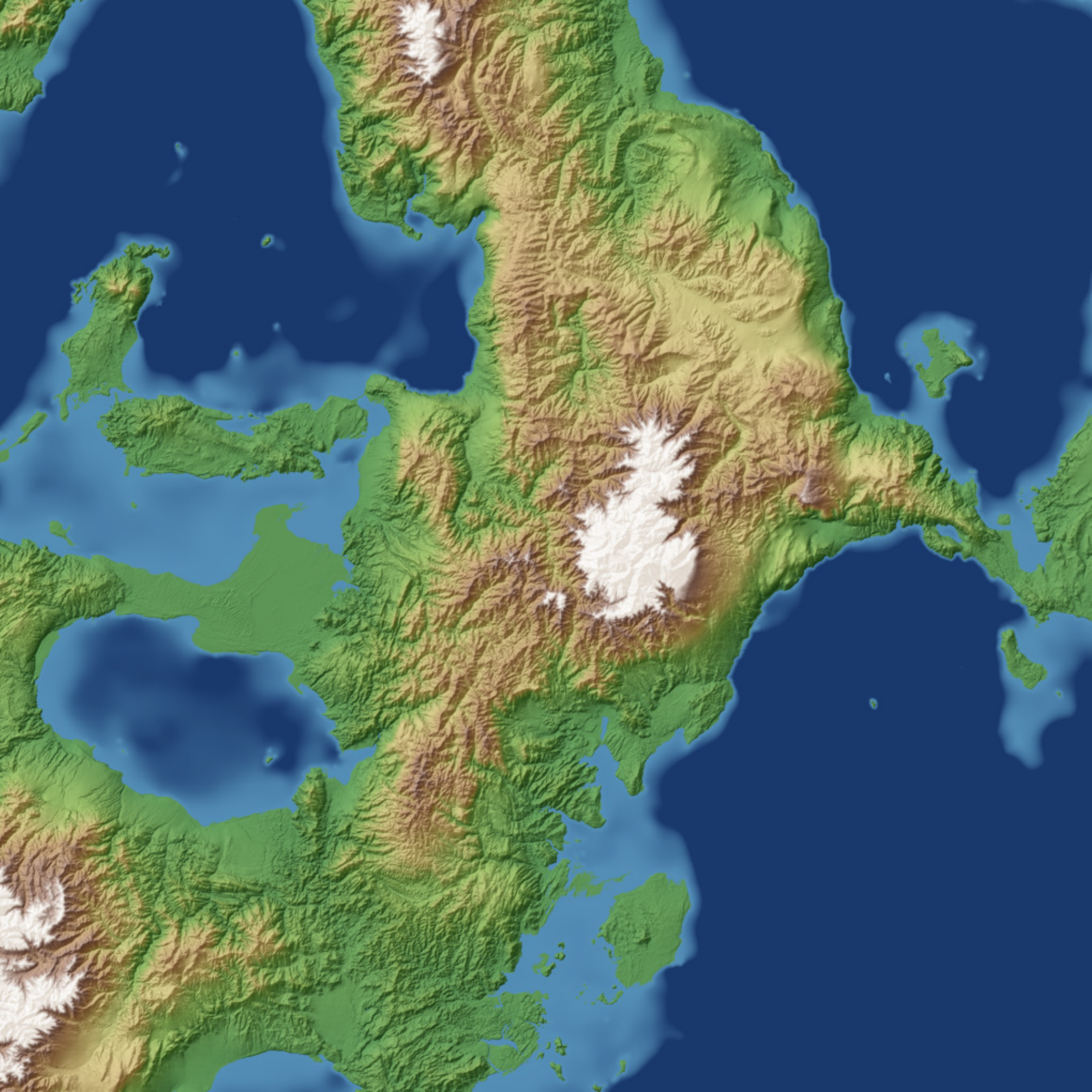} \\
  \end{tabular}
  \par\vspace{6pt}
  {\small\textbf{(b) Cumulative signed change from $W_0$}}\par\vspace{2pt}
  \begin{tabular}{@{}cccccc@{}}
    & \small Base edit & \small Turn 1 & \small Turn 3 & \small Turn 5 & \small Turn 8 \\[3pt]
    \rotatebox{90}{\makebox[0.161\linewidth][c]{\small Carve a valley}} &
    \includegraphics[width=0.161\linewidth]{figures_pdfs_new/carve/cartographic/k0_map_only.pdf} &
    \includegraphics[width=0.161\linewidth]{figures_pdfs_new/carve/cartographic/k1_map_only.pdf} &
    \includegraphics[width=0.161\linewidth]{figures_pdfs_new/carve/cartographic/k3_map_only.pdf} &
    \includegraphics[width=0.161\linewidth]{figures_pdfs_new/carve/cartographic/k5_map_only.pdf} &
    \includegraphics[width=0.161\linewidth]{figures_pdfs_new/carve/cartographic/k8_map_only.pdf} \\[2pt]
    \rotatebox{90}{\makebox[0.161\linewidth][c]{\small Raise mountains}} &
    \includegraphics[width=0.161\linewidth]{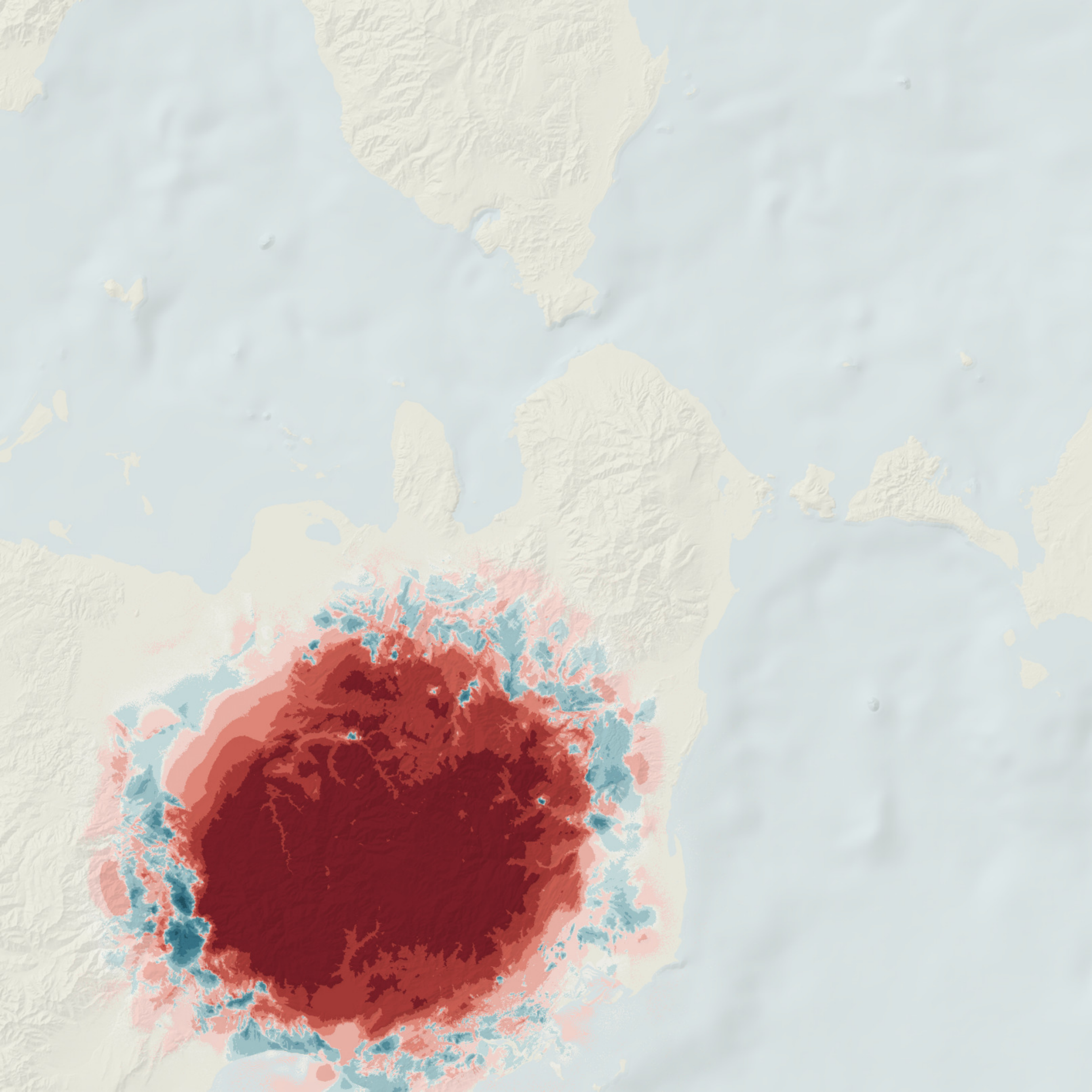} &
    \includegraphics[width=0.161\linewidth]{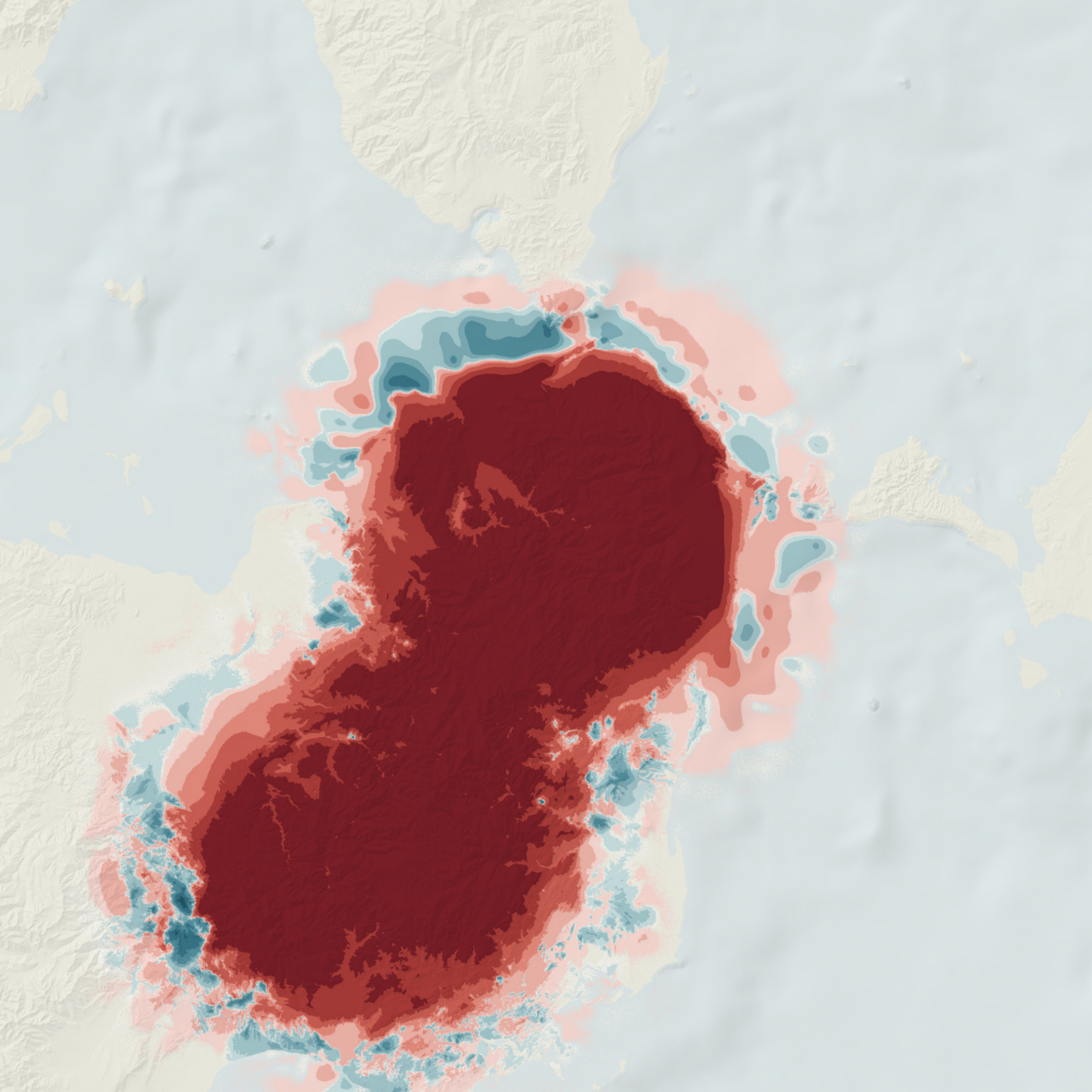} &
    \includegraphics[width=0.161\linewidth]{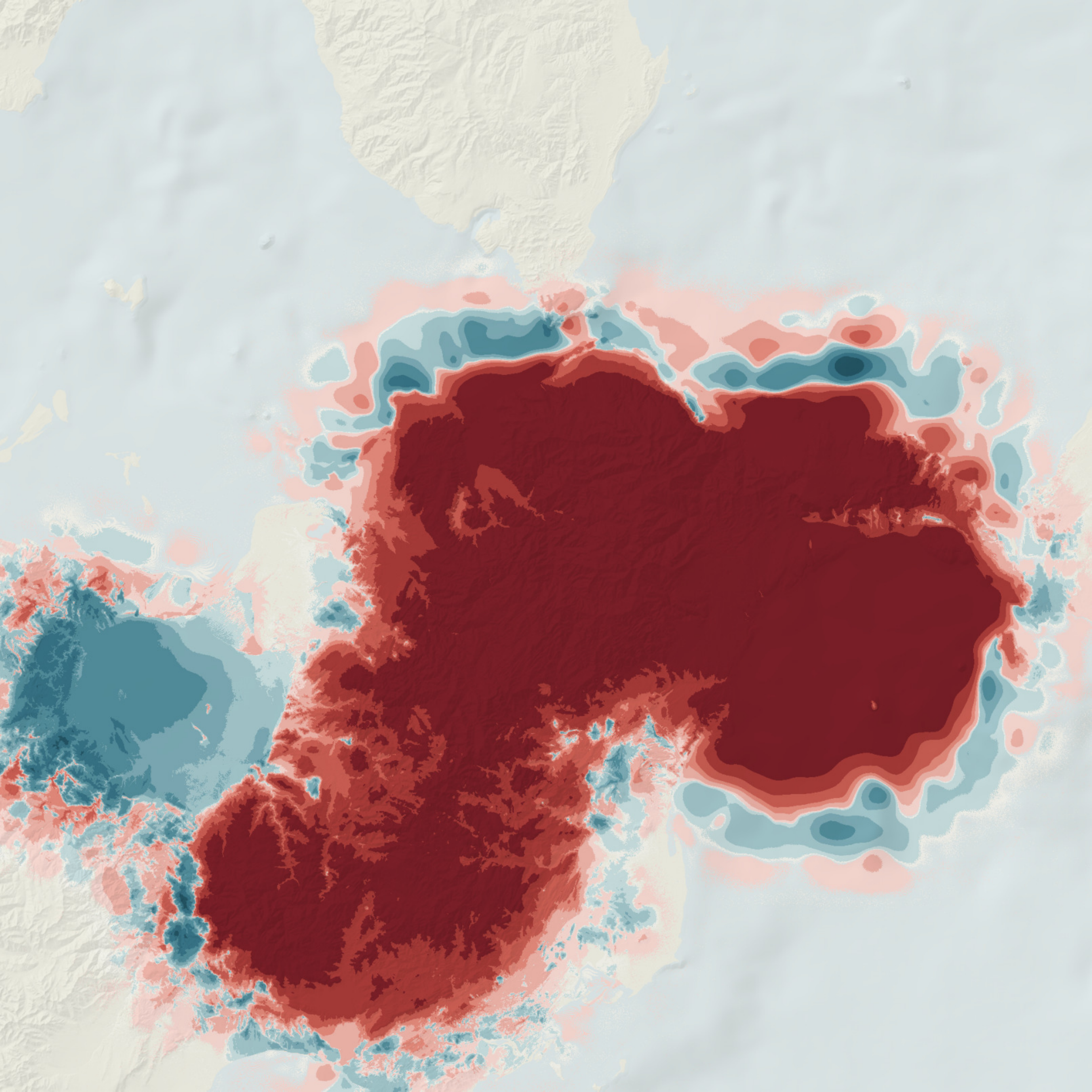} &
    \includegraphics[width=0.161\linewidth]{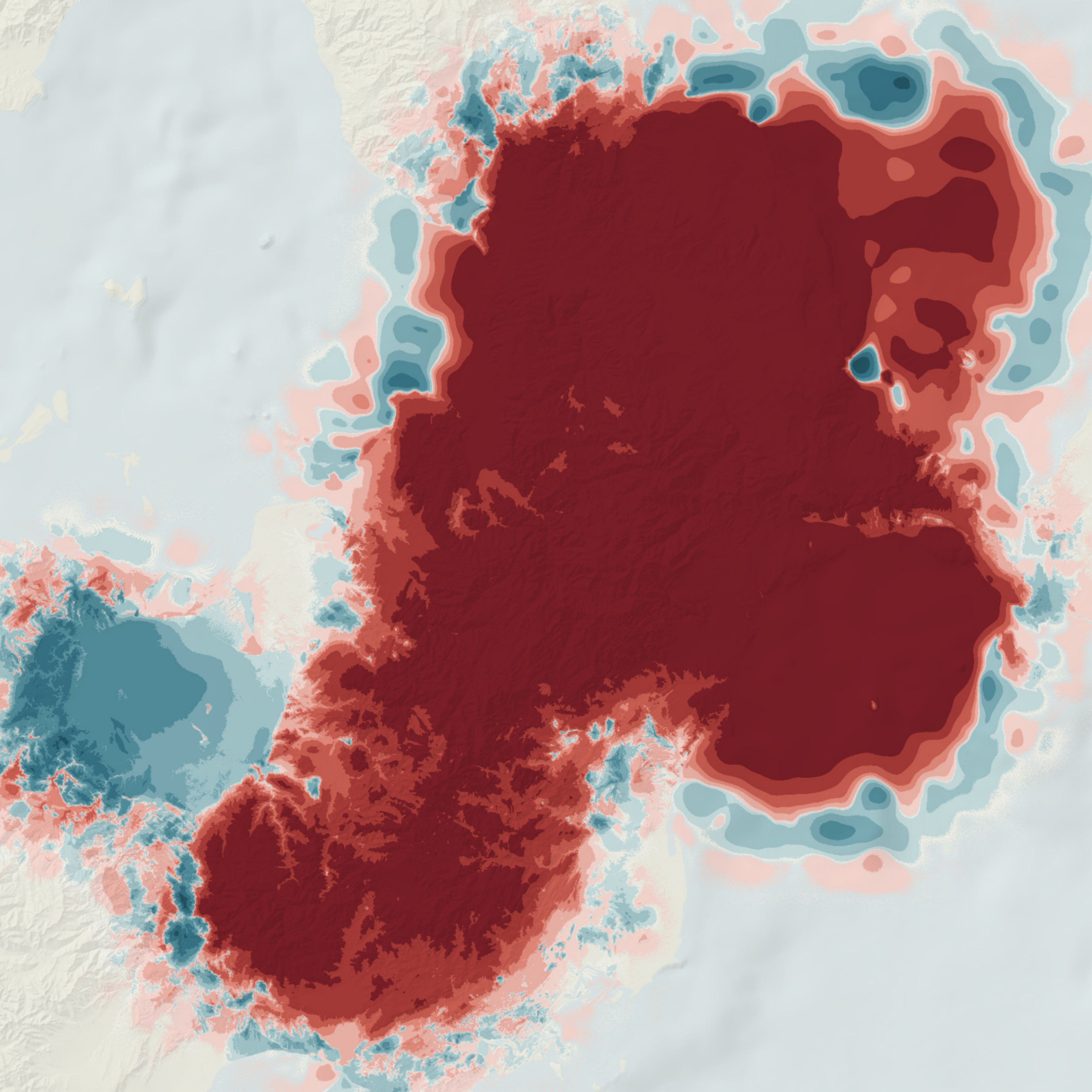} &
    \includegraphics[width=0.161\linewidth]{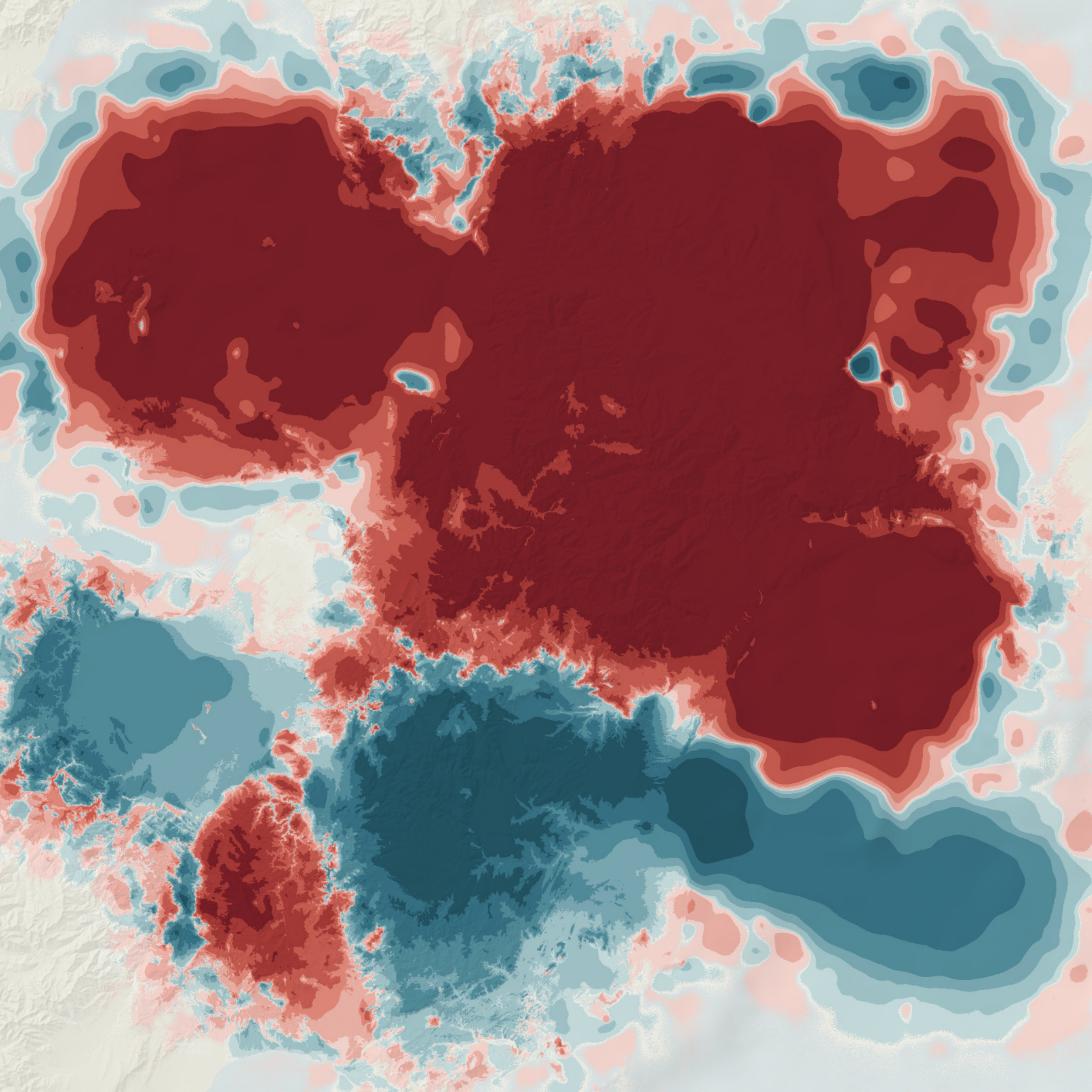} \\[2pt]
    \rotatebox{90}{\makebox[0.161\linewidth][c]{\small Raise a coastline}} &
    \includegraphics[width=0.161\linewidth]{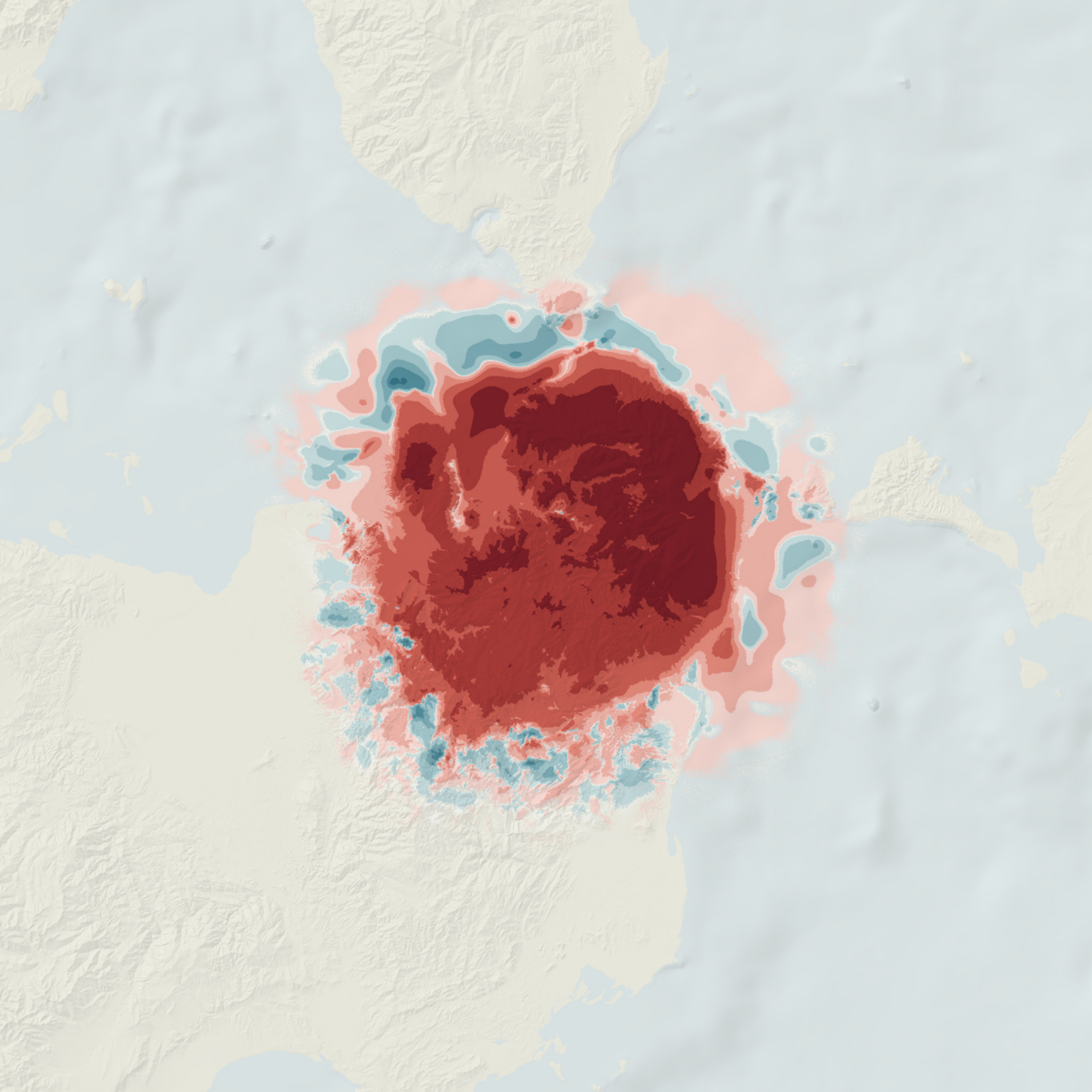} &
    \includegraphics[width=0.161\linewidth]{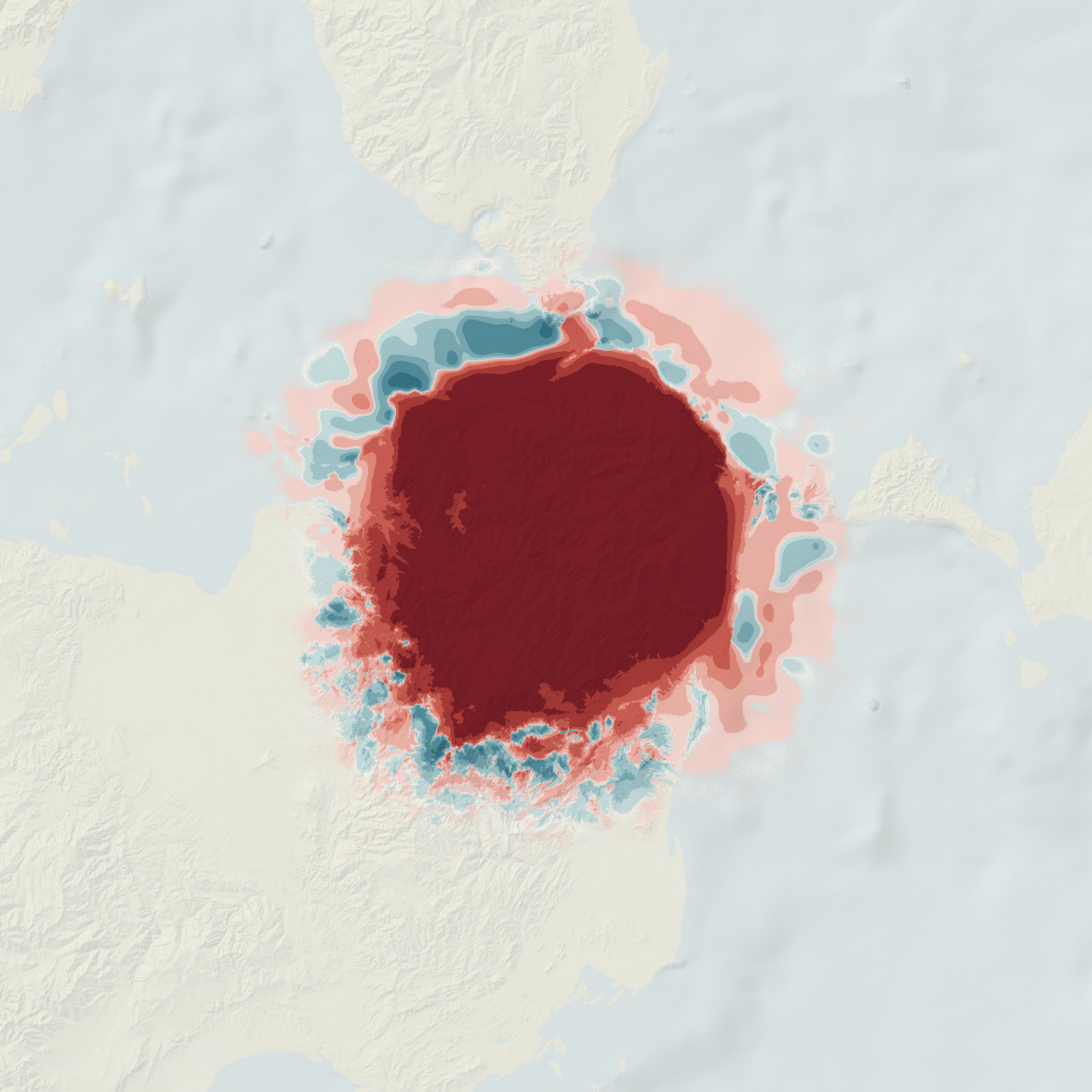} &
    \includegraphics[width=0.161\linewidth]{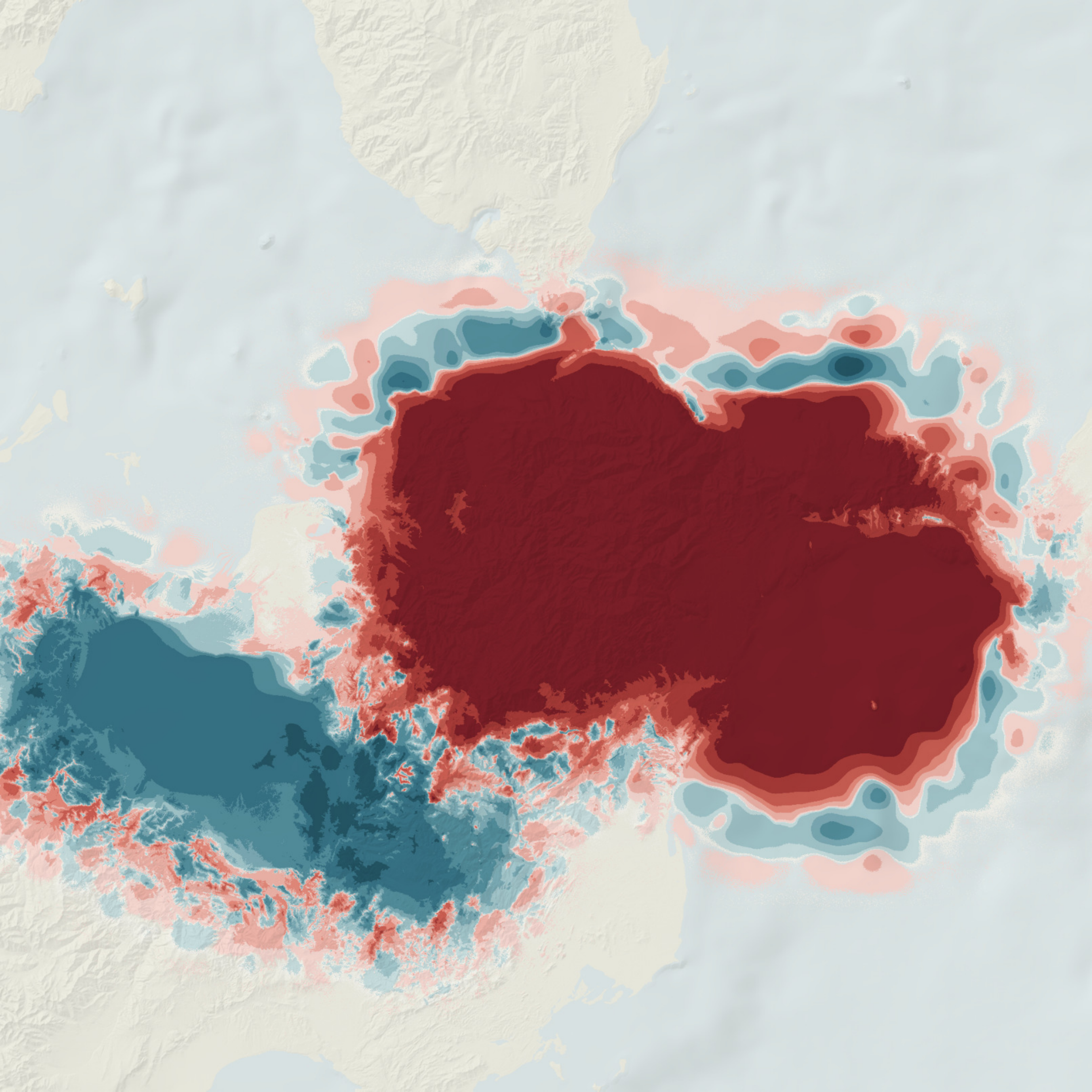} &
    \includegraphics[width=0.161\linewidth]{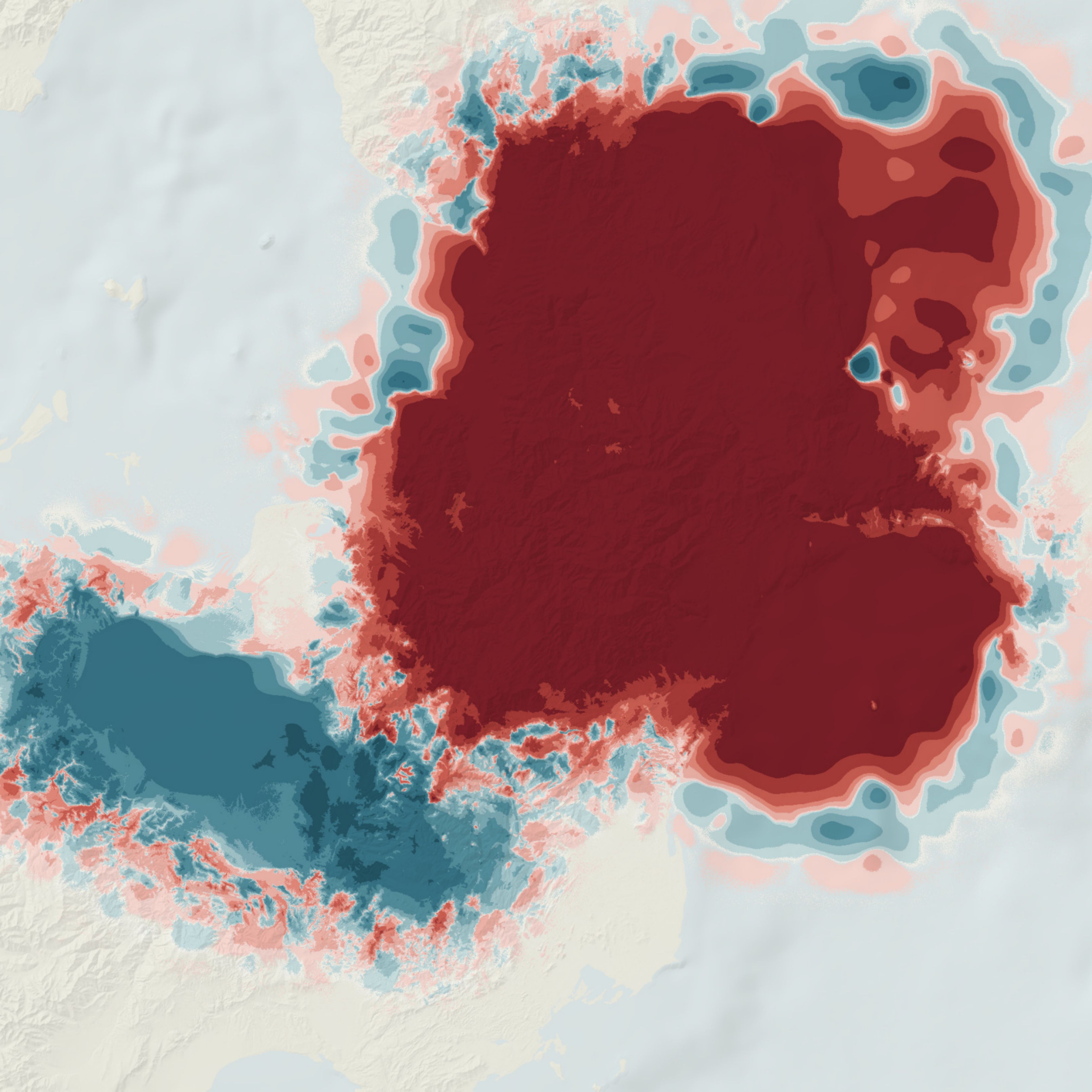} &
    \includegraphics[width=0.161\linewidth]{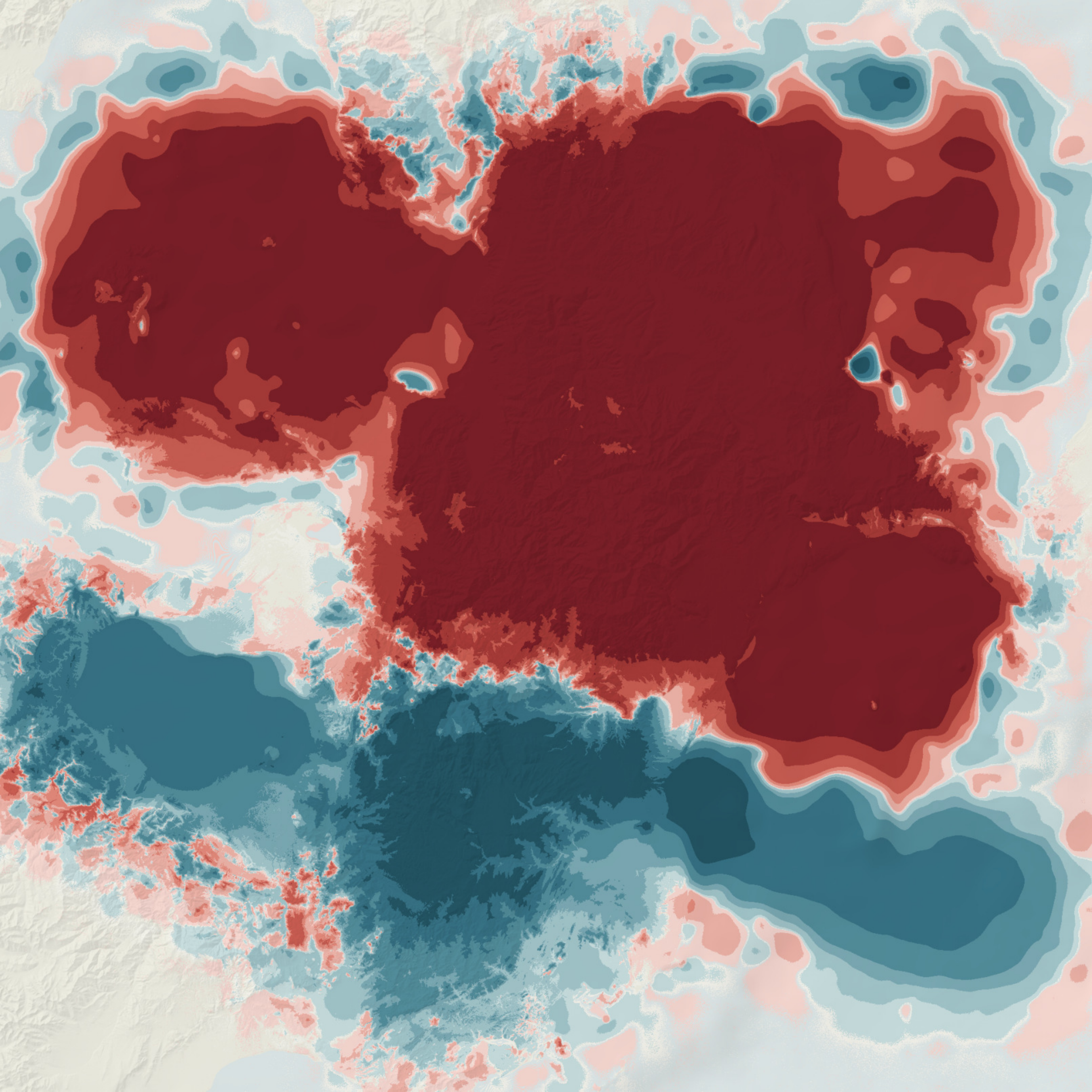} \\
  \end{tabular}
\par\vspace{5pt}
  \begingroup
  \definecolor{ewdeltaA}{HTML}{245665}
  \definecolor{ewdeltaB}{HTML}{377386}
  \definecolor{ewdeltaC}{HTML}{538E9C}
  \definecolor{ewdeltaD}{HTML}{7CABB5}
  \definecolor{ewdeltaE}{HTML}{A3C7CC}
  \definecolor{ewdeltaF}{HTML}{C9DFE0}
  \definecolor{ewdeltaG}{HTML}{F4F3EC}
  \definecolor{ewdeltaH}{HTML}{F8D9D2}
  \definecolor{ewdeltaI}{HTML}{EFB4A9}
  \definecolor{ewdeltaJ}{HTML}{E58B7C}
  \definecolor{ewdeltaK}{HTML}{CB5E53}
  \definecolor{ewdeltaL}{HTML}{A83B38}
  \definecolor{ewdeltaM}{HTML}{7B1F28}
  \begin{tikzpicture}[x=0.064\linewidth,y=1pt,font=\sffamily\scriptsize]
    \foreach \i/\c in {0/A,1/B,2/C,3/D,4/E,5/F,6/G,7/H,8/I,9/J,10/K,11/L,12/M}
      \fill[ewdelta\c] (\i,0) rectangle ++(1,7);
    \draw[black!75,line width=0.25pt] (0,0) rectangle (13,7);
    \foreach \i/\v in {0/-1250,1/-500,2/-250,3/-100,4/-50,5/-10,6/-1,7/1,8/10,9/50,10/100,11/250,12/500,13/1250} {
      \draw[black!75,line width=0.25pt] (\i,7) -- (\i,-2);
      \node[anchor=north,inner sep=1pt] at (\i,-2) {$\v$};
    }
    \node[anchor=north,inner sep=0pt] at (6.5,-14)
      {Lowered terrain $\leftarrow$\quad signed elevation change (m)\quad$\rightarrow$ Raised terrain};
  \end{tikzpicture}
  \endgroup
  \caption{Three multi-turn editing sessions on one world: (a) terrain views and (b) cumulative signed change from $W_0$. Rows start with a $-1000$\,m carve, a $+1500$\,m raise, or a $+700$\,m coast edit, followed by the same eight edits. Columns show the base edit and turns 1, 3, 5, and 8. A distant control region is bit-identical before and after the eight edits, and replay from scratch reproduces the final state exactly.}
  \label{fig:terrain-sequence}
  \label{fig:terrain-maps}
  \label{fig:change-maps}
\end{figure*}

Figure~\ref{fig:terrain-sequence} shows three editing sessions on one world, generated by the live edit server. Each session starts from a different base edit at the centre of a 232\,km window: a $-1000$\,m carve, a $+1500$\,m raise, or a $+700$\,m coastline edit. The same eight edits then follow in order: two raises, a carve, a flatten, a coastline edit, a raise, a flatten, and a carve, placed 56--88\,km from the centre so that each edit occupies its own part of the window. Raising terrain adds 1{,}500\,m, carving lowers the terrain by 1{,}000\,m, flattening sets a target elevation of 400\,m, and coastline edits add 700\,m. Disks have a radius of 35\,km throughout, carve strokes are about 75\,km long and 24.5\,km wide, and every edit has a $f=$12\,km . After the eighth edit, about 67\% of the window differs from the base state by more than 25\,m in all three sessions. A $12\times12$\,km control region 300\,km away is bit-identical before and after the eight edits, and replaying the full edit history on a cleared server reproduces the final state exactly.

Each edit changes only its own part of the window: the change maps add one separate region per turn, and earlier regions remain visible as later edits are applied. The fraction of the window that differs from the base state by more than 25\,m rises from 12--14\% after the first turn to about 67\% after the eighth. Inside each edit, the generator produces new ridges and valleys rather than a uniform offset of the original terrain.

\subsection{Update work and query latency}
\label{sec:appendix-scaling}
Table~\ref{tab:update-cost} reports the windows regenerated per edit size, over 100 episodes per edit size. A separate scaling study measures how the cost of one edit depends on how much of the world has already been generated and cached (explored). Each run starts from an empty cache and queries one, four, nine, or sixteen tiles around a site. The windows computed for these queries stay in the cache, and their number, the resident windows measures the explored area. We then apply one edit $e_t$, which discards the cached windows inside its footprint $F_t$. The runs cross eight radii with the four explored areas, three sites, and two repeats, 192 runs in total. Table~\ref{tab:appendix-scaling} shows that invalidated windows grow with the explored area only until it contains the footprint. A 10\,km edit invalidates 133 windows at one tile and 198 at both nine and sixteen tiles, while the number of resident windows grows from 184 to 1{,}086.

\begin{table}[t]
\centering\EWtablesize
\begin{tabular}{@{}l*{4}{>{\raggedleft\arraybackslash}p{1.0cm}}@{}}
\toprule
& \multicolumn{4}{c}{Cached windows before the edit}\\
\cmidrule(l){2-5}
Edit radius & 184 & 419 & 754 & 1{,}086\\
\midrule
10 and 20\,km & 133 & 161 & 198 & 198\\
40\,km & 165 & 217 & 287 & 287\\
60\,km & 184 & 273 & 394 & 394\\
100\,km & 184 & 365 & 618 & 650\\
150\,km & 184 & 419 & 754 & 882\\
300 and 600\,km & 184 & 419 & 754 & 1{,}086\\
\bottomrule
\end{tabular}
\caption{Windows invalidated by one edit as more of the world is cached. Columns give the number of cached windows before the edit, and each row gives the windows one edit of that radius invalidates.}
\label{tab:appendix-scaling}
\end{table}

\subsection{Fidelity and feature trade-offs}
\label{sec:appendix-frontier}
One setting changes how closely the generated terrain follows an edit $e_t$. This is the noise level $\rho$ of the edited elevation conditioning that the coarse stage reads, where a smaller $\rho$ gives a cleaner signal (default $\rho = 0.1$, used for Tables~\ref{tab:elevation-space} and~\ref{tab:ew-fidelity-uncertainty}). We vary this setting on ten held-out sites and measure fidelity error and the matched interior feature distance (Section~\ref{sec:appendix-fidelity}). Lowering $\rho$ from 1.0 to 0.1 reduces raising error from 0.83 to 0.24 with a small increase in feature distance (2.63 to 3.01).

\subsection{Image-canvas consistency}
\label{sec:appendix-canvas}
The image canvas applies our editing procedure to Stable Diffusion~1.5, using 50 DDIM steps and a guidance scale of 7.5. The canvas is generated in overlapping $64\times64$ latent windows ($512\times512$ pixels) with a stride of 32, and the noise is determined by the seed and the canvas position. Overlapping windows are blended at four intermediate steps ($t = 900, 750, 600, 400$) and once more at the end. Outside the edit mask $m_t$, the edited canvas keeps the latents of the unedited canvas. The consistency study uses sixteen conditions: four prompt categories (photographic, stylized, low-contrast, and discrete-object content), two prompts per category, and two seeds. When eight windows are processed per batch, overlapping queries disagree by up to about 0.41 in latent value, for both unedited and edited canvases, because which windows share a batch depends on the query. Processing one window at a time removes this disagreement, as it does for terrain (Section~\ref{sec:appendix-generator}).

\subsection{Panorama and sequential examples}
\label{sec:appendix-canvas-examples}
\begin{figure*}[p]
  \centering
  \setlength{\tabcolsep}{1pt}
  \renewcommand{\arraystretch}{0.5}
  \begin{tabular}{@{}cccc@{}}
    \small Initial canvas & \small $+$ lake & \small $+$ village & \small $+$ flowers \\[3pt]
    \includegraphics[width=0.2455\linewidth]{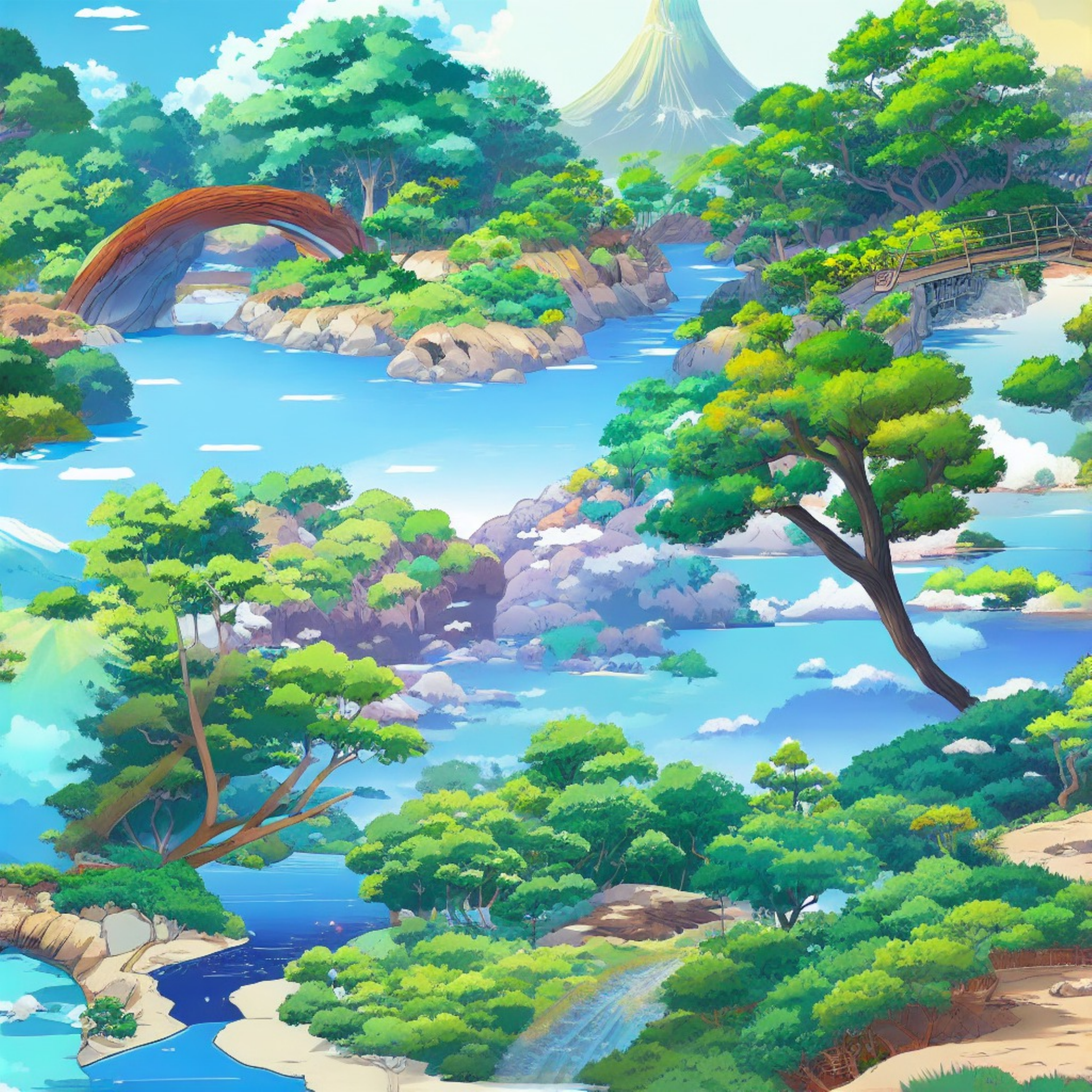} &
    \includegraphics[width=0.2455\linewidth]{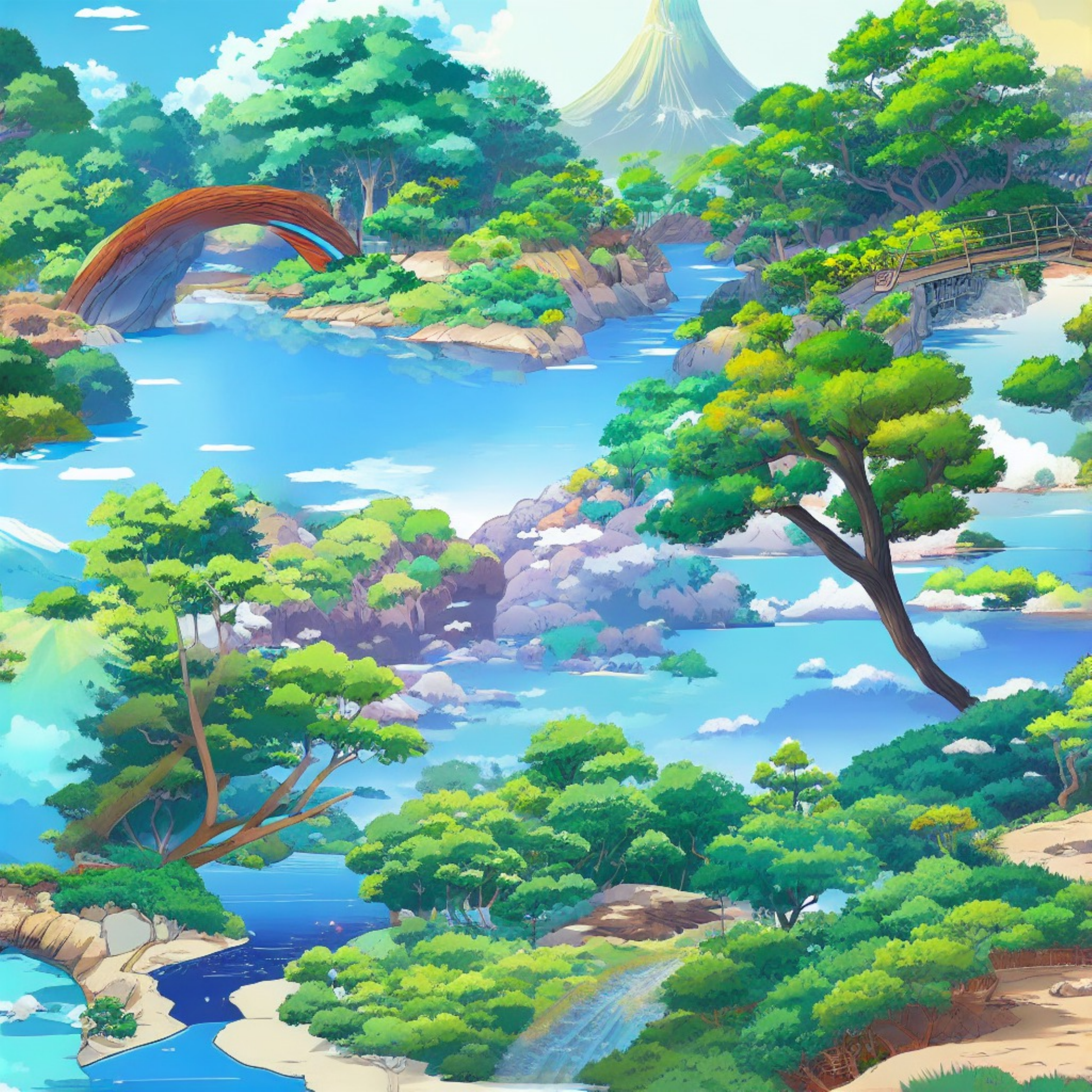} &
    \includegraphics[width=0.2455\linewidth]{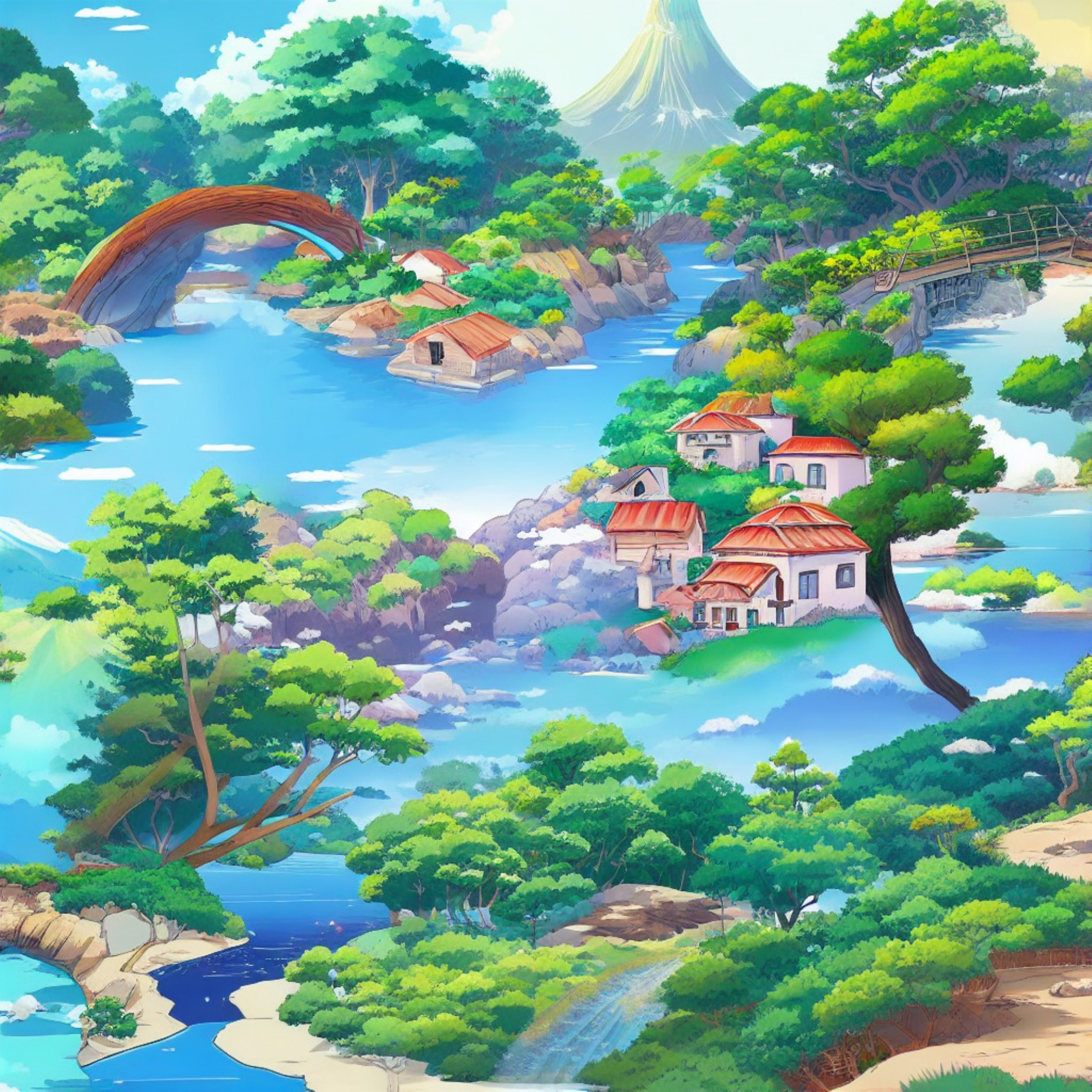} &
    \includegraphics[width=0.2455\linewidth]{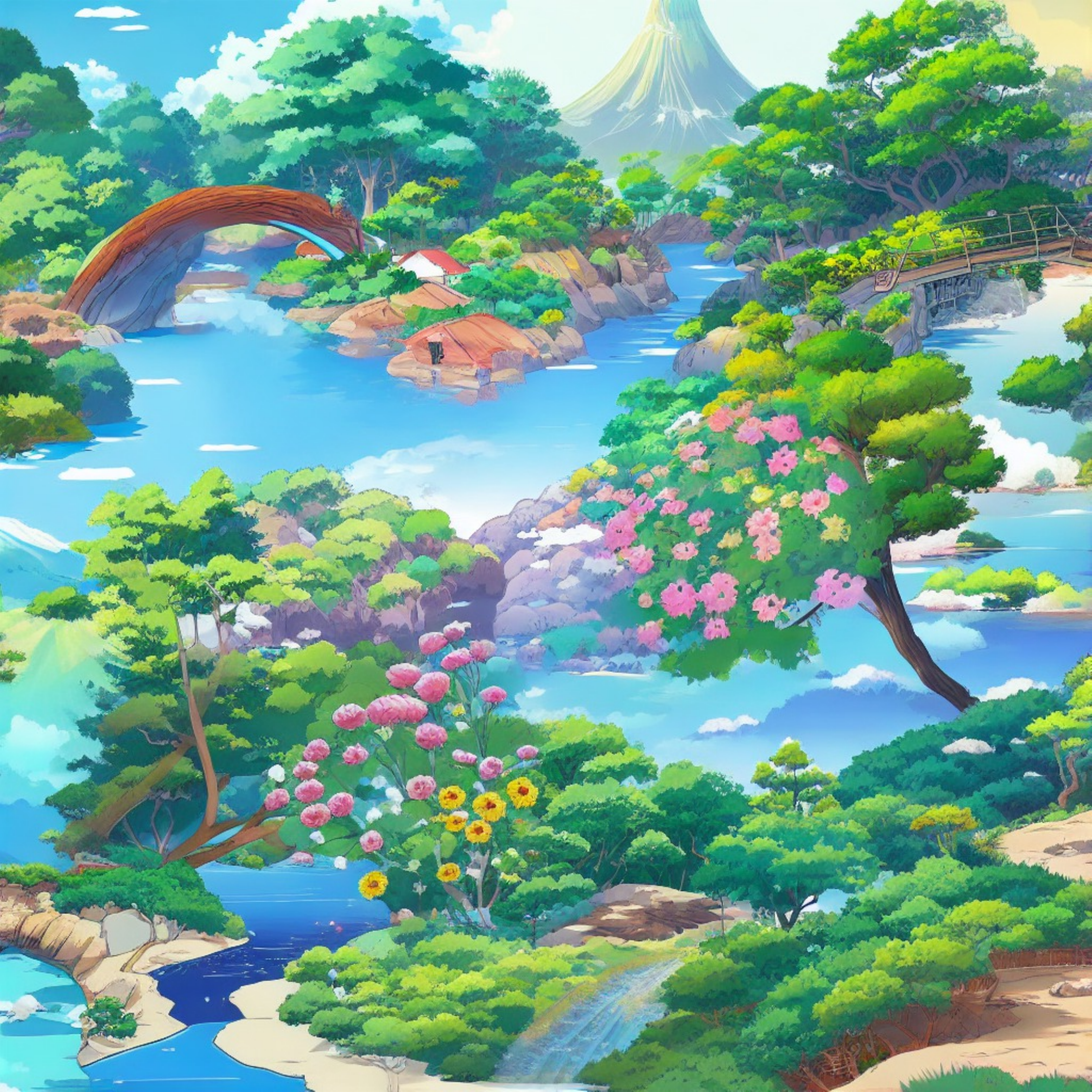} \\[2pt]
    \includegraphics[width=0.2455\linewidth]{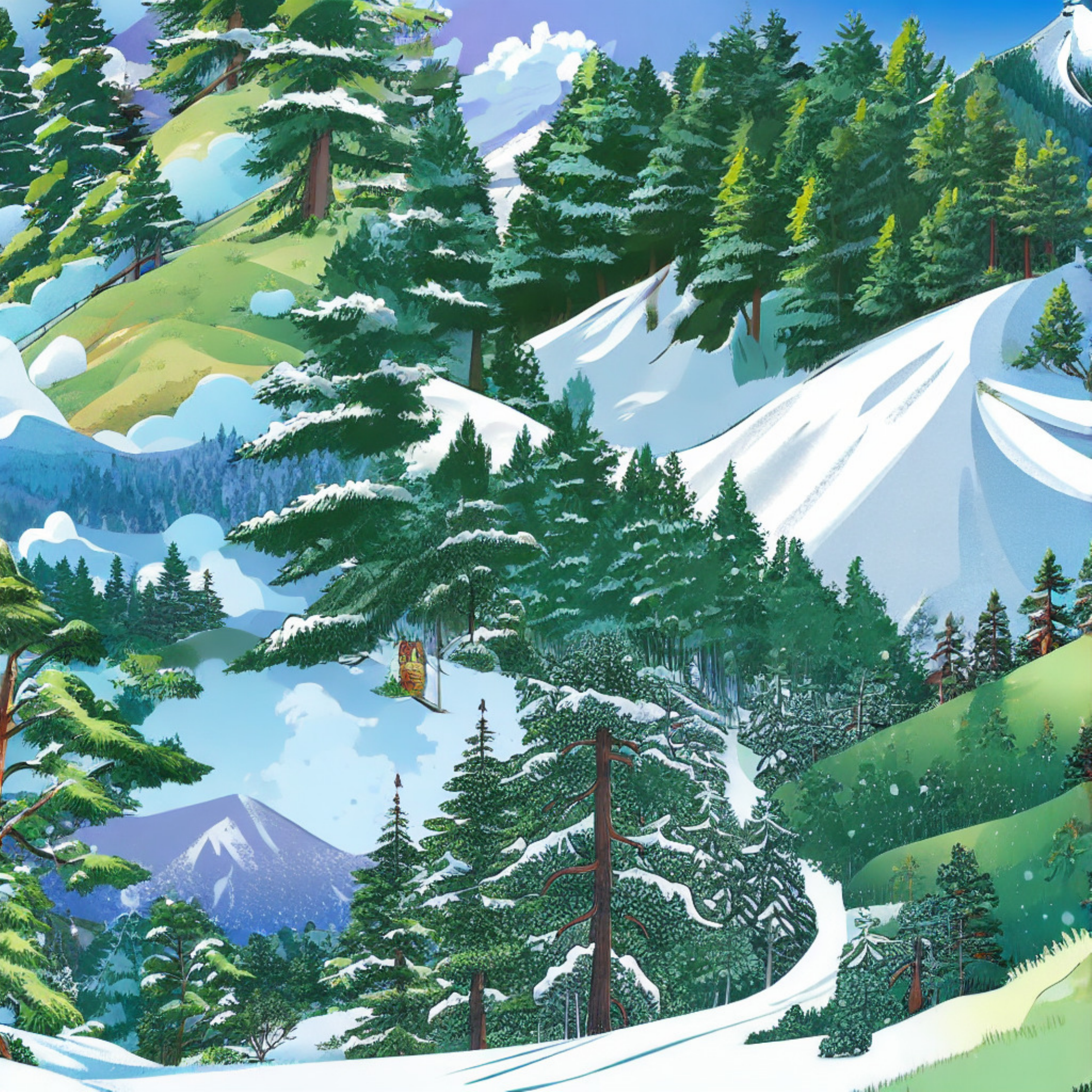} &
    \includegraphics[width=0.2455\linewidth]{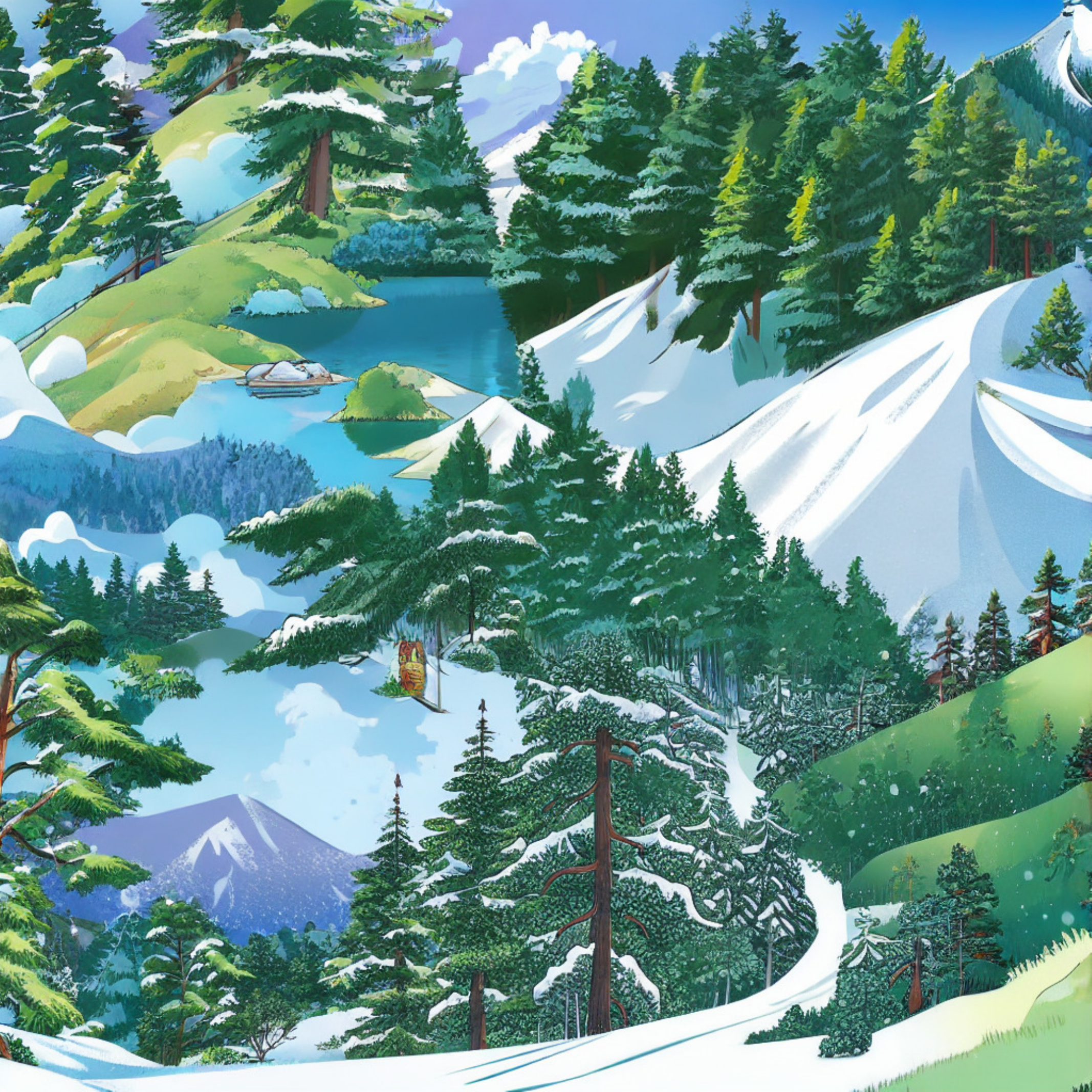} &
    \includegraphics[width=0.2455\linewidth]{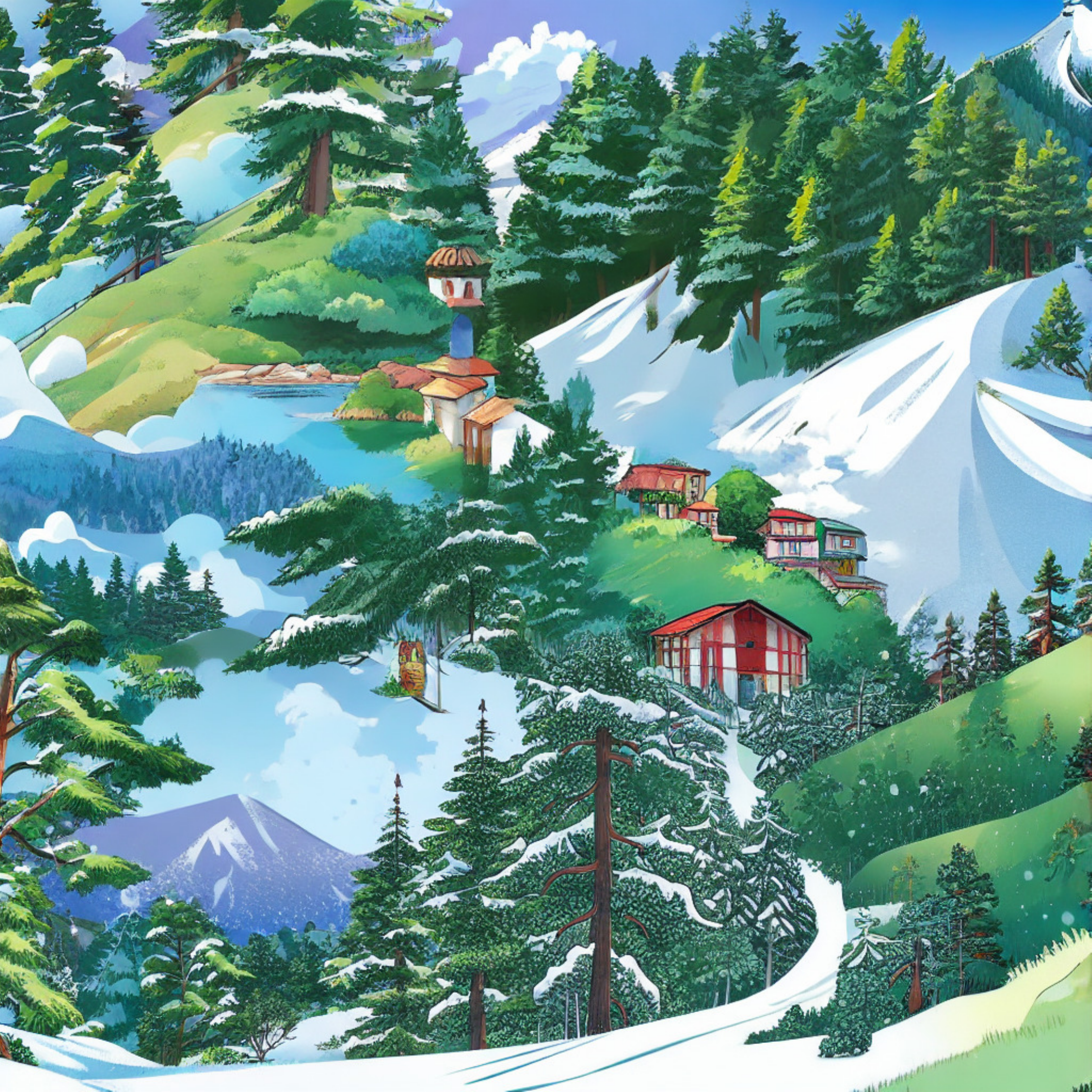} &
    \includegraphics[width=0.2455\linewidth]{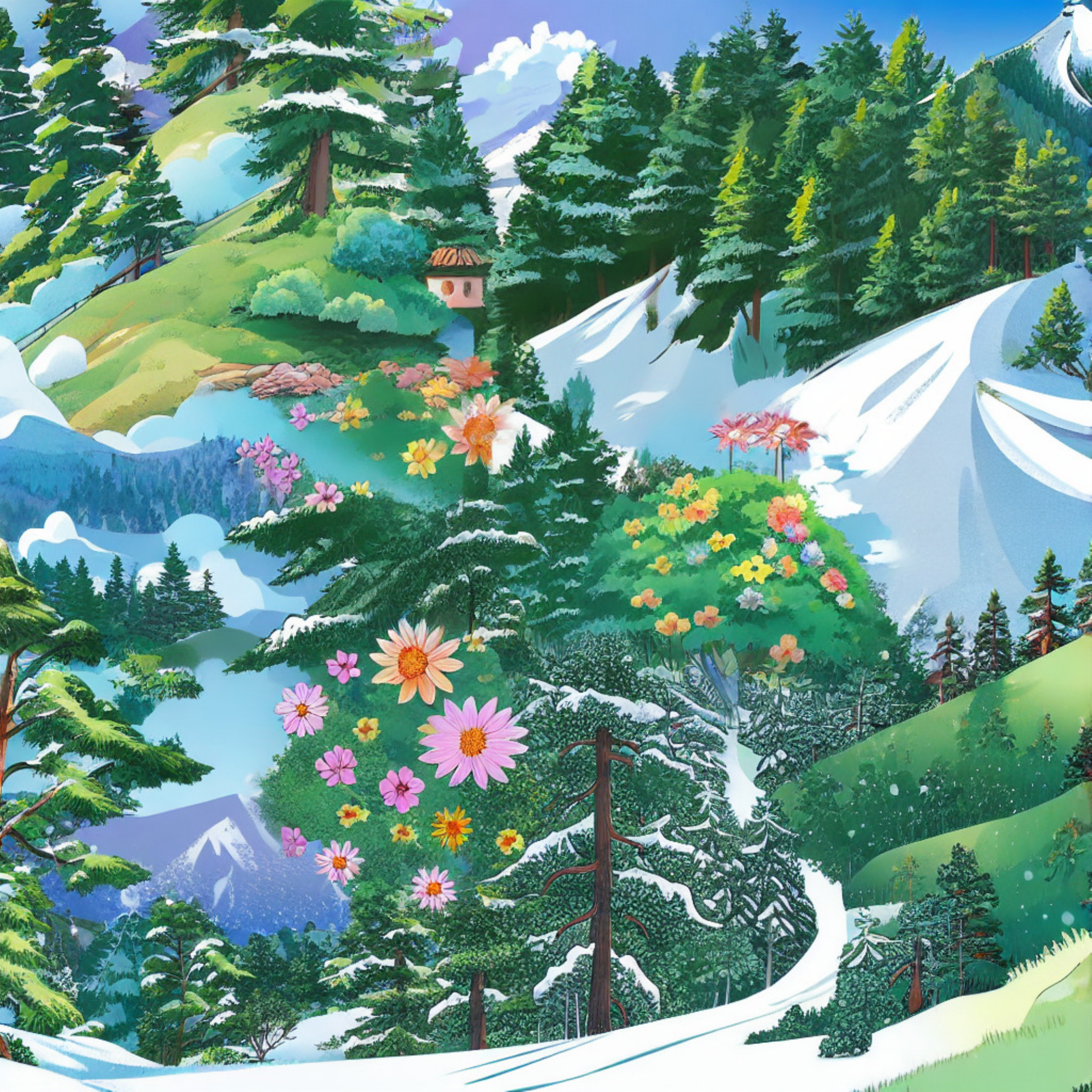} \\[2pt]
    \includegraphics[width=0.2455\linewidth]{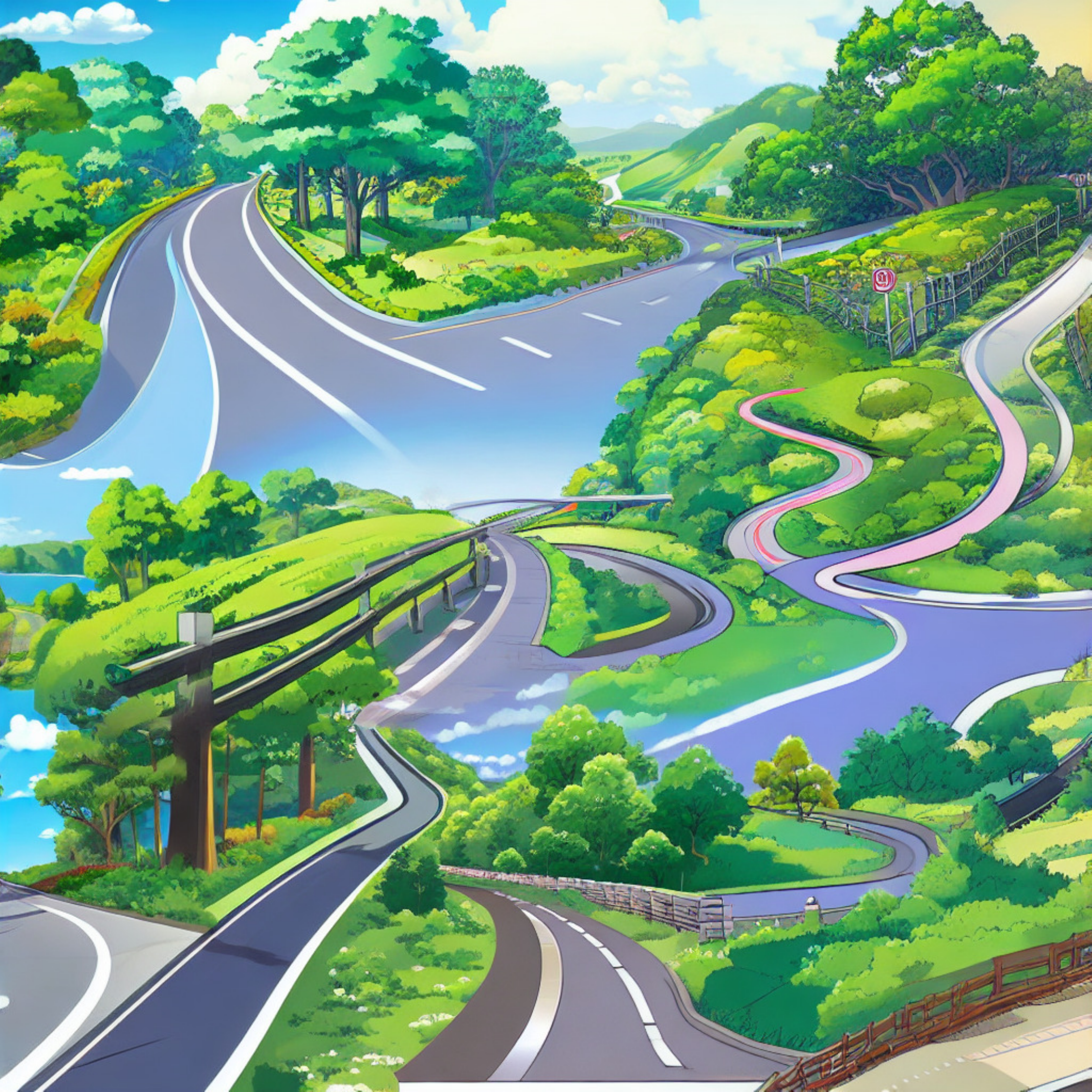} &
    \includegraphics[width=0.2455\linewidth]{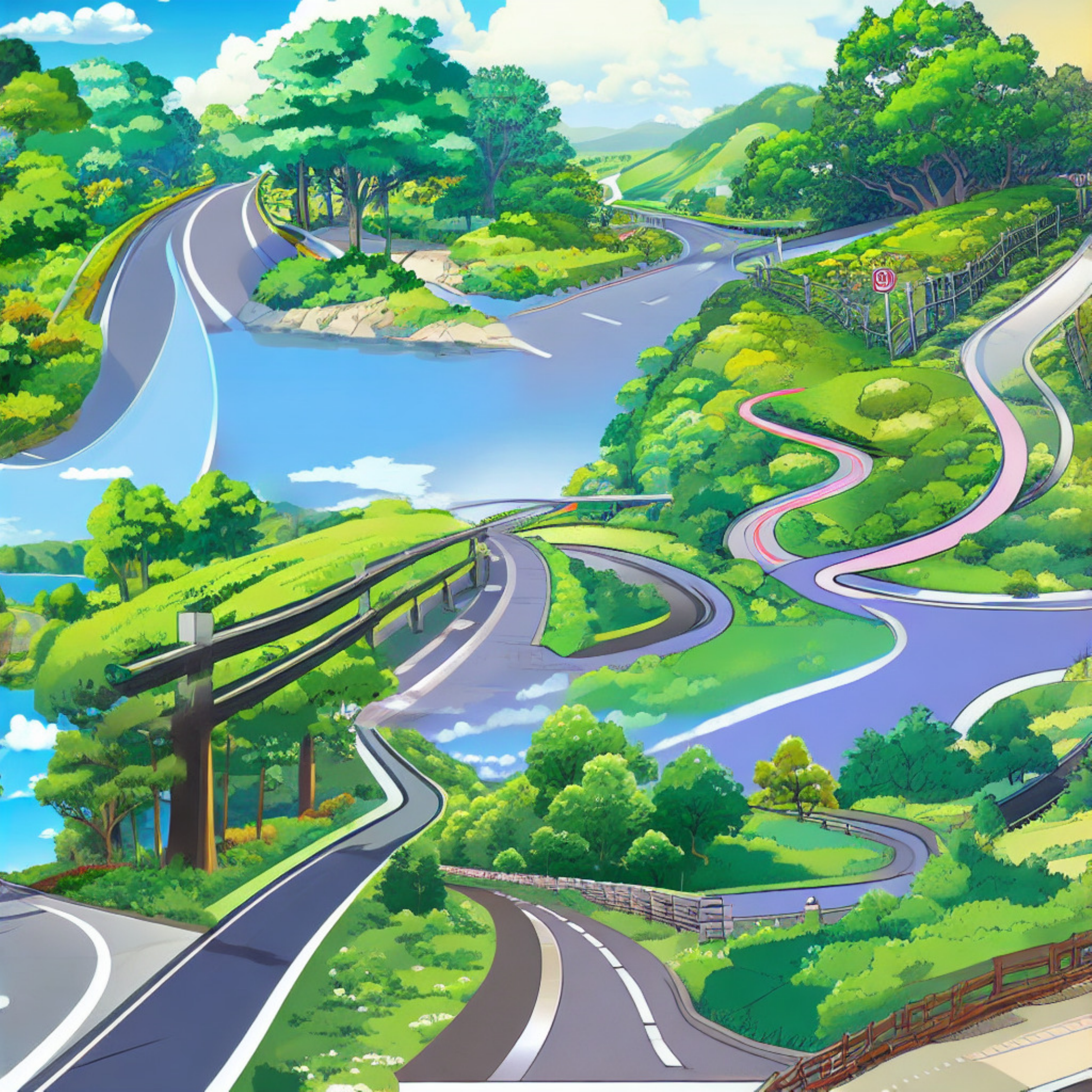} &
    \includegraphics[width=0.2455\linewidth]{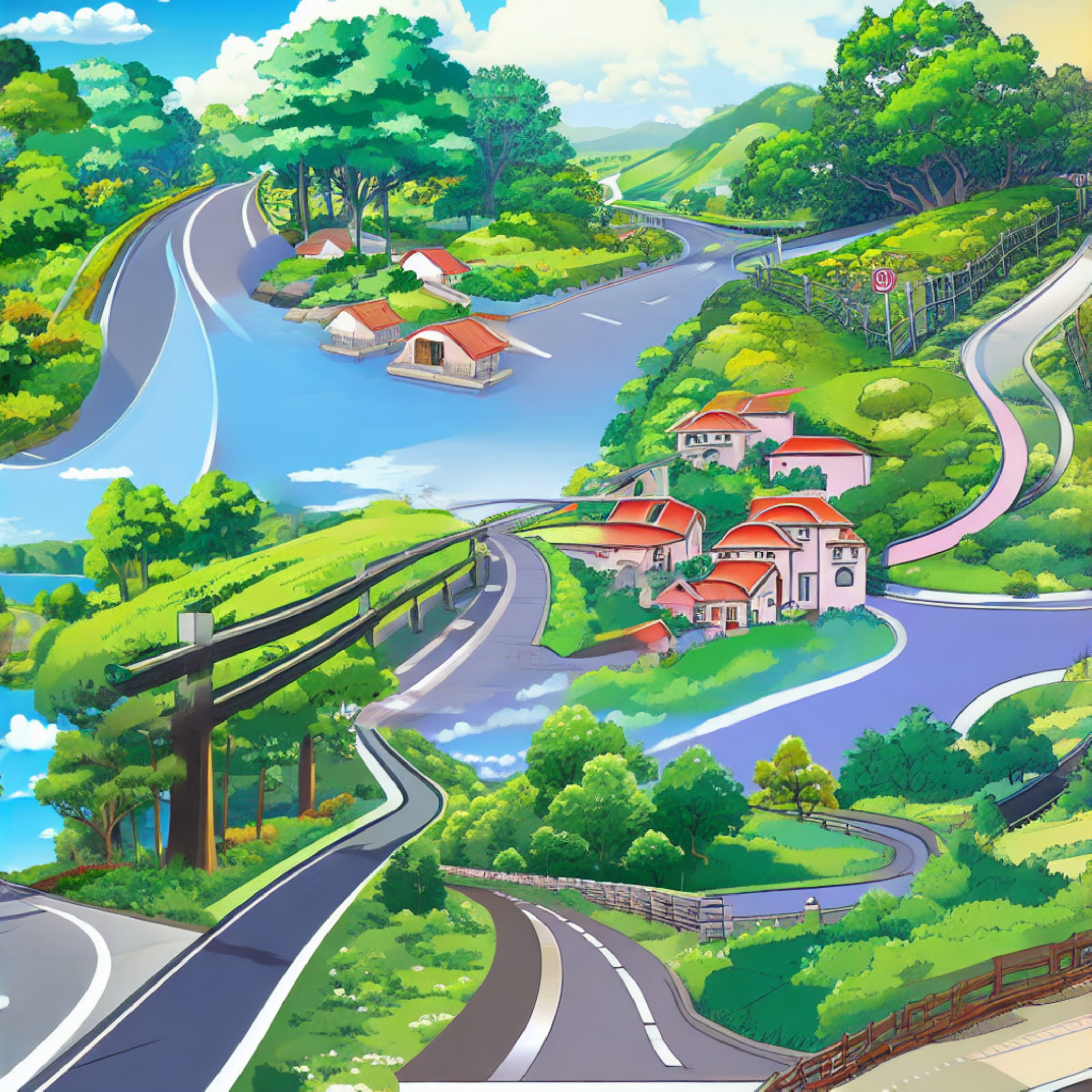} &
    \includegraphics[width=0.2455\linewidth]{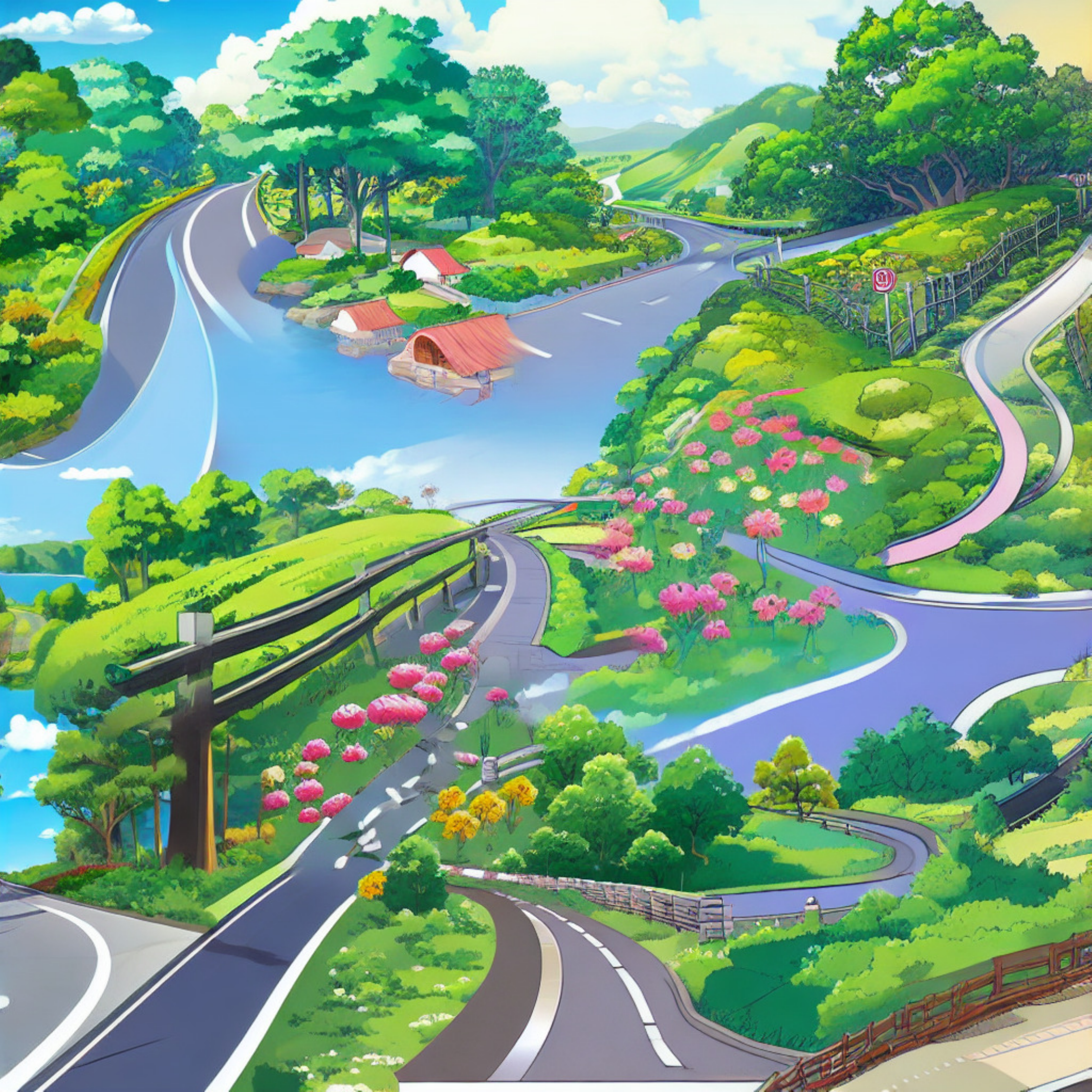} \\
  \end{tabular}
  \caption{A three-edit history (lake, village, flowers) on three stylized canvases. Latents outside the edited masks stay unchanged after every edit, and replaying the full history from an empty cache reproduces the final canvas exactly.}
  \label{fig:canvas-story}
\end{figure*}

Figures~\ref{fig:panorama-compare} and~\ref{fig:panorama-compare-2} edit five $512\times2048$ panoramas with a disk of radius 140 pixels and a 40-pixel feather at the centre, using the prompt pairs shown and starting the edit at $t=900$. In MultiDiffusion, the windows that overlap the edit use the edit prompt, and because overlapping windows are blended at every step, the change spreads across the panorama: 76--99\% of the pixels outside the edit change by more than $2/255$. In our method, the latents outside $m_t$ equal those of the unedited panorama in every example. These figures decode each panorama in a single pass, so decoded pixels outside the mask can still change slightly. Figure~\ref{fig:canvas-story} applies the same three edits in order to three $1024\times1024$ canvases with seed 7: a lake (radius 130 pixels), a village, and a field of flowers (radius 120 pixels each), each with a 40-pixel feather and generated from pure noise inside its mask. Replaying the full edit history from an empty cache reproduces the final decoded canvas exactly.

\newcommand{\pnW}{\dimexpr(\linewidth-29pt)/2\relax}      \newcommand{\pnH}{\dimexpr(\linewidth-29pt)/8\relax}      \newcommand{\pnC}[1]{$\vcenter{\hbox{#1}}$}
\newcommand{\pnLab}[1]{\pnC{\makebox[22pt][r]{\sffamily\bfseries\scriptsize #1}}\hspace{3pt}}
\newcommand{\pnImg}[1]{\pnC{#1}}
\newcommand{\pnTxt}[2]{\pnC{\parbox[c][\pnH][c]{\pnW}{\footnotesize\raggedright\leftskip=6pt
  \textbf{Prompt:} ``#1''\\[2pt]\textbf{Edit:} ``#2''}}}
\newcommand{\pnGap}{\vspace{8pt}}

\begin{figure*}[!t]
  \centering
  \pnLab{Base}\pnImg{\includegraphics[width=\pnW]{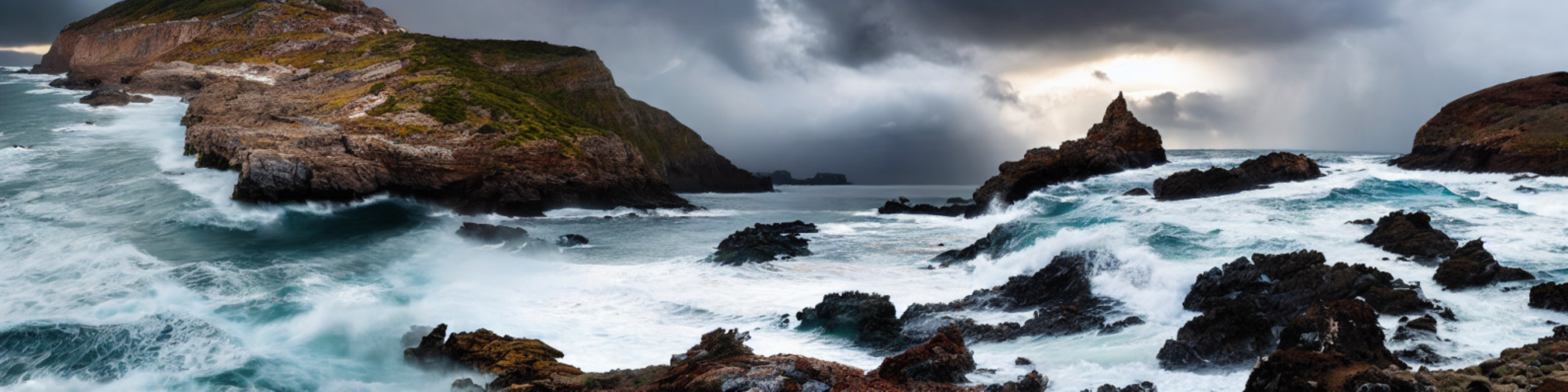}}\hspace{3pt}\pnTxt{A photo of a rugged rocky ocean coastline under a stormy sky}{with a white lighthouse standing on the cliffs}\par
  \pnLab{MD}\pnImg{\includegraphics[width=\pnW]{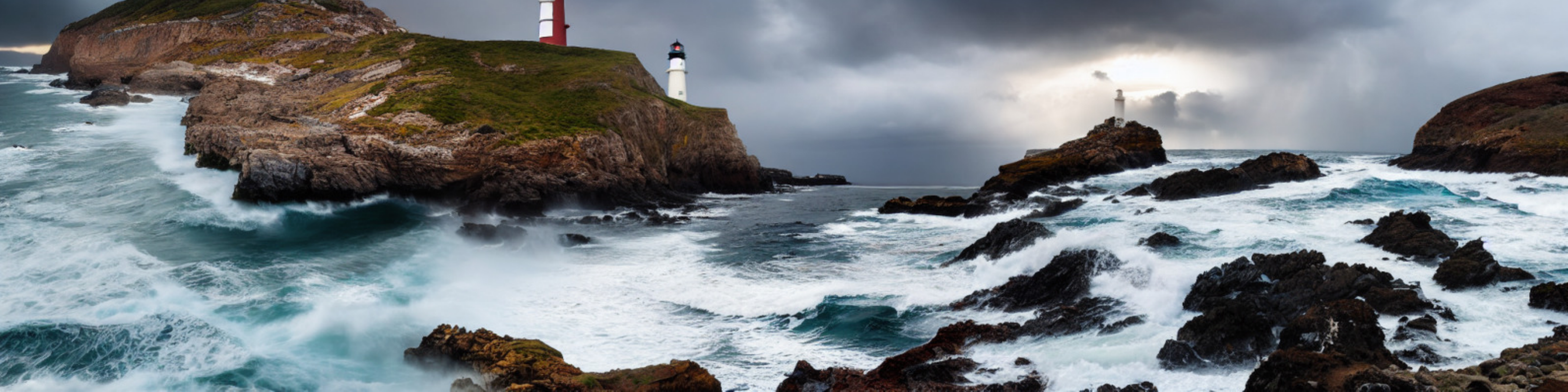}}\hspace{3pt}\pnImg{\includegraphics[width=\pnW]{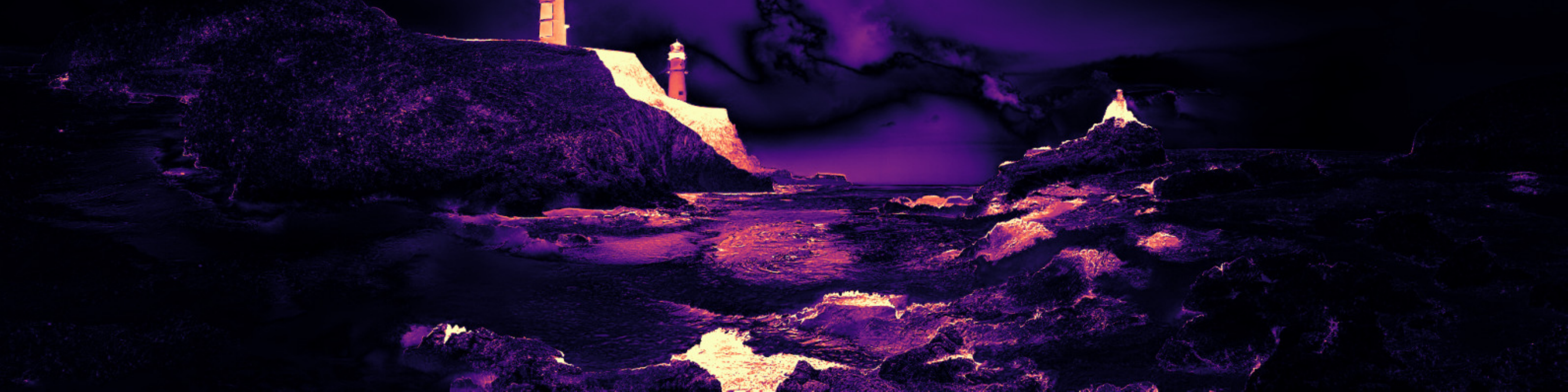}}\par
  \pnLab{Ours}\pnImg{\includegraphics[width=\pnW]{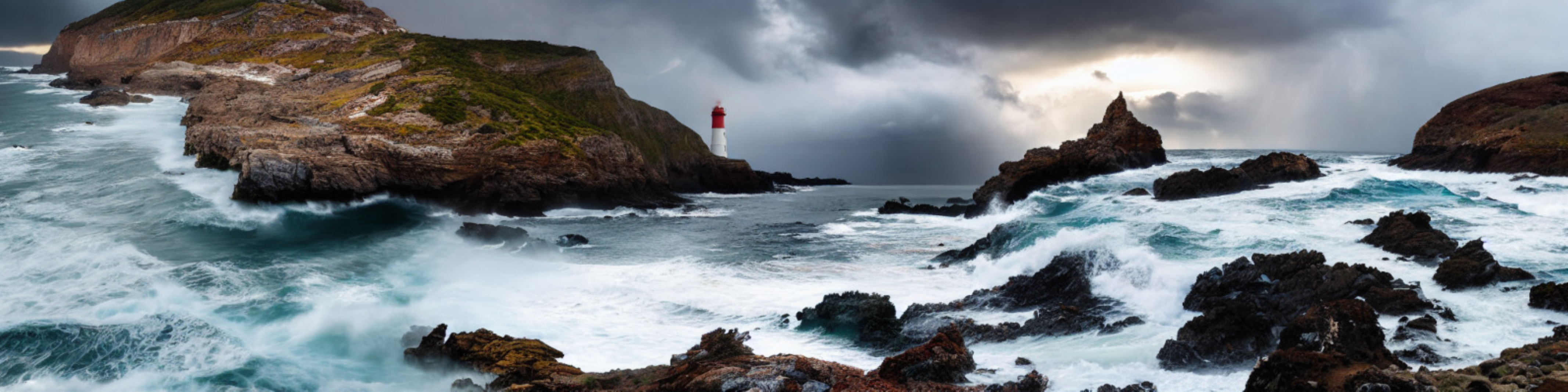}}\hspace{3pt}\pnImg{\includegraphics[width=\pnW]{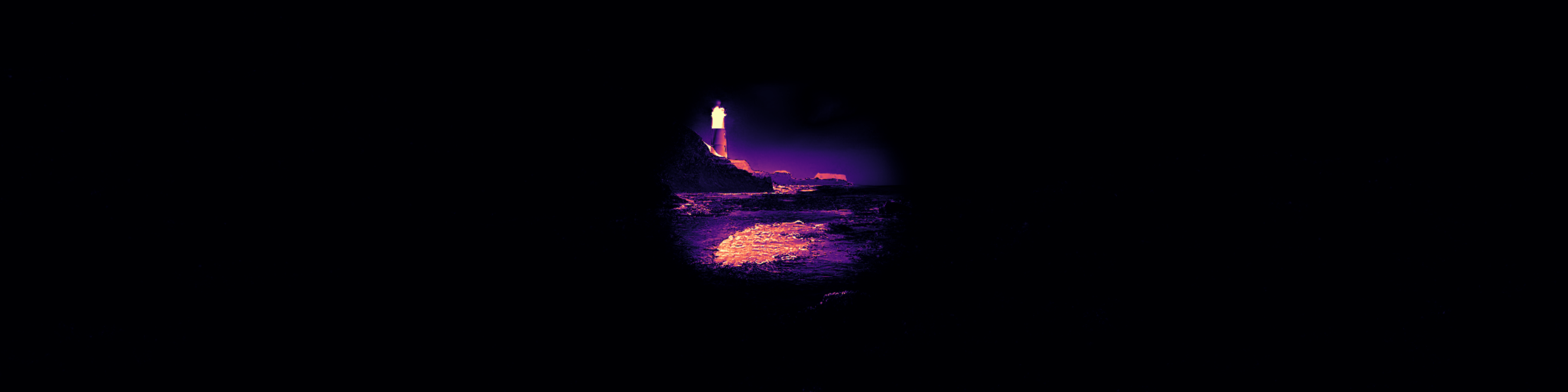}}\par \pnGap
  \pnLab{Base}\pnImg{\includegraphics[width=\pnW]{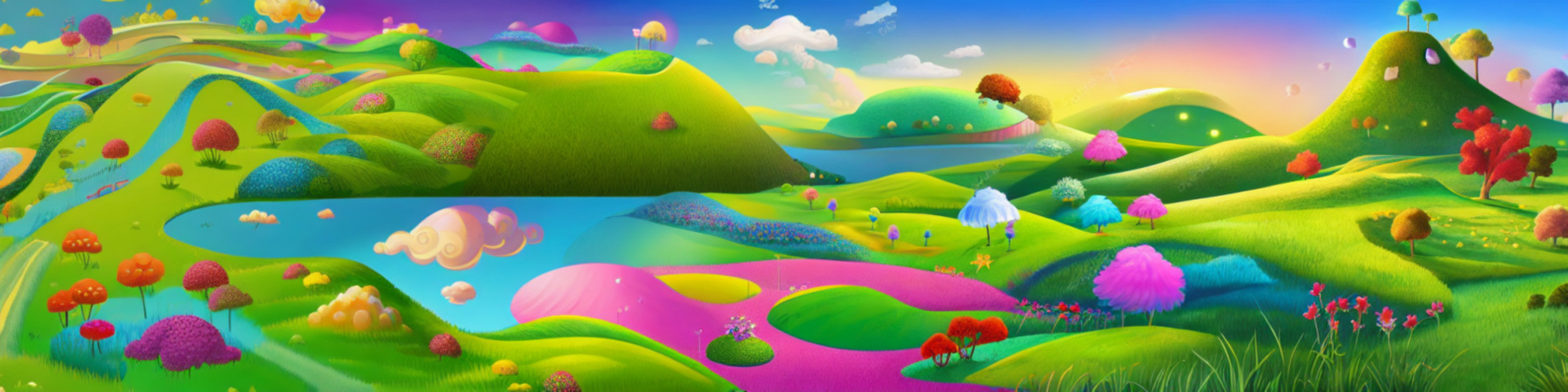}}\hspace{3pt}\pnTxt{A colorful animated fantasy illustration of a magical green meadow with rolling hills and floating islands in the sky}{A giant pink blossom tree in a colorful animated fantasy illustration of a magical green meadow with rolling hills and floating islands in the sky}\par
  \pnLab{MD}\pnImg{\includegraphics[width=\pnW]{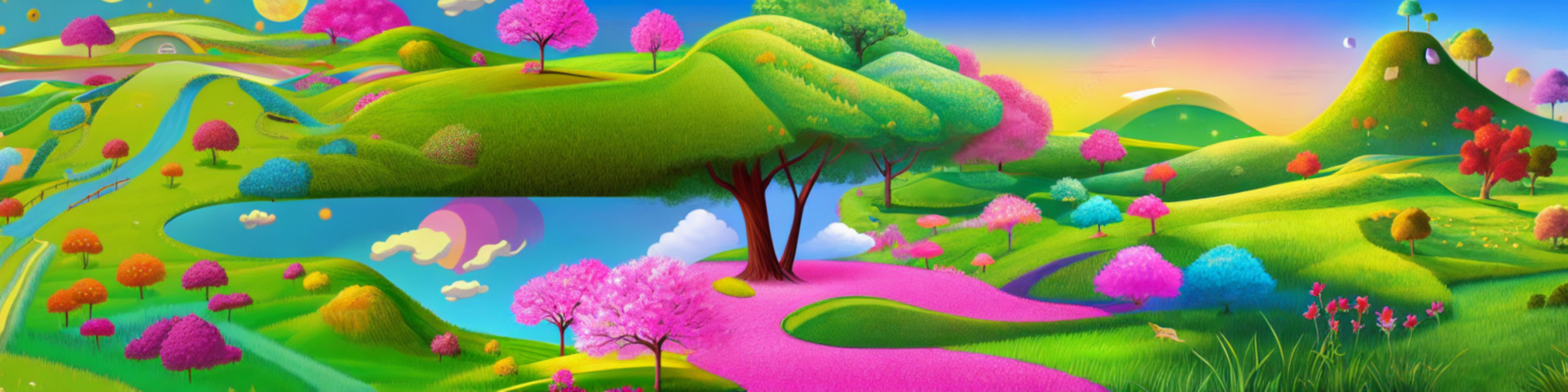}}\hspace{3pt}\pnImg{\includegraphics[width=\pnW]{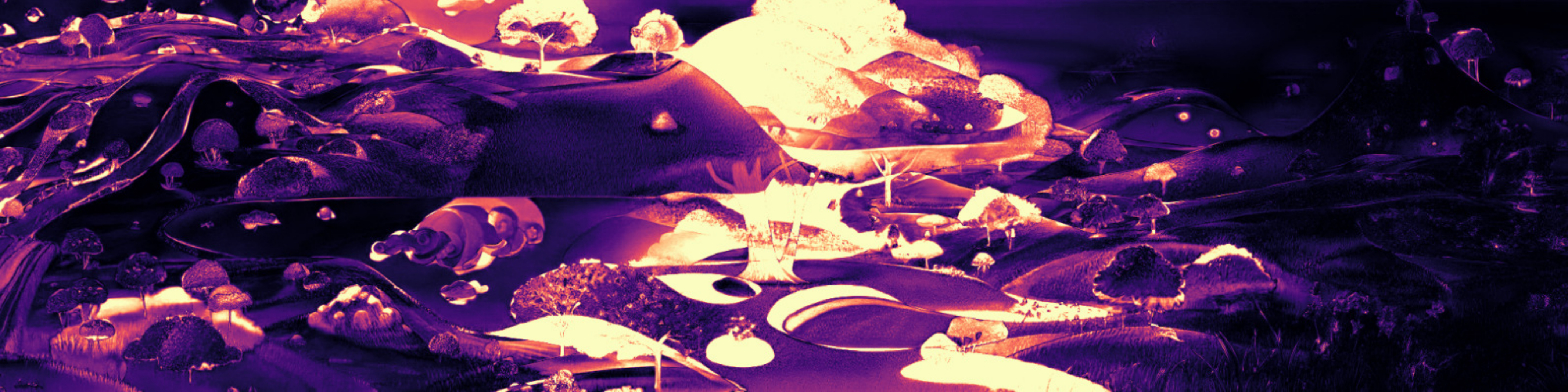}}\par
  \pnLab{Ours}\pnImg{\includegraphics[width=\pnW]{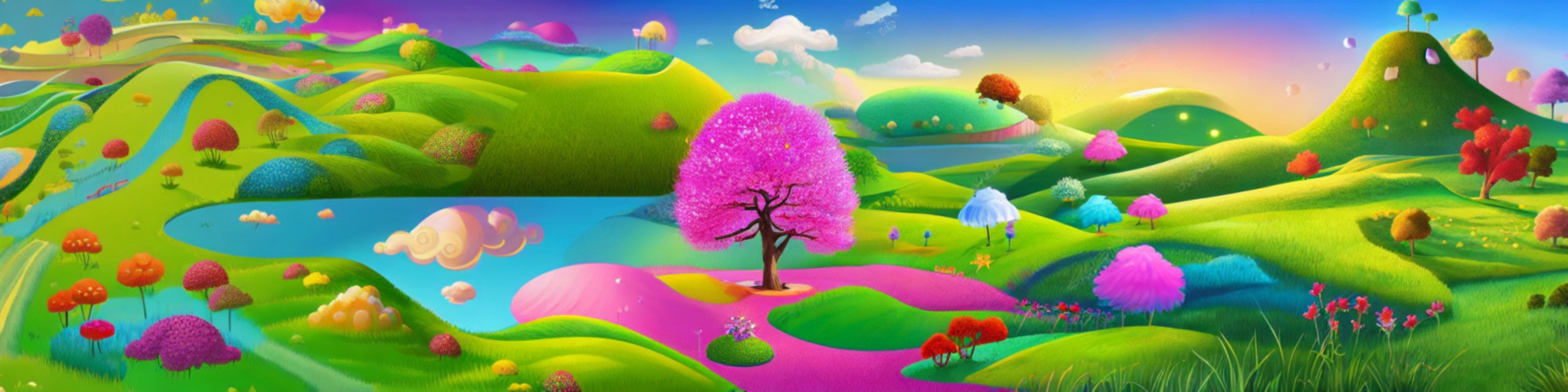}}\hspace{3pt}\pnImg{\includegraphics[width=\pnW]{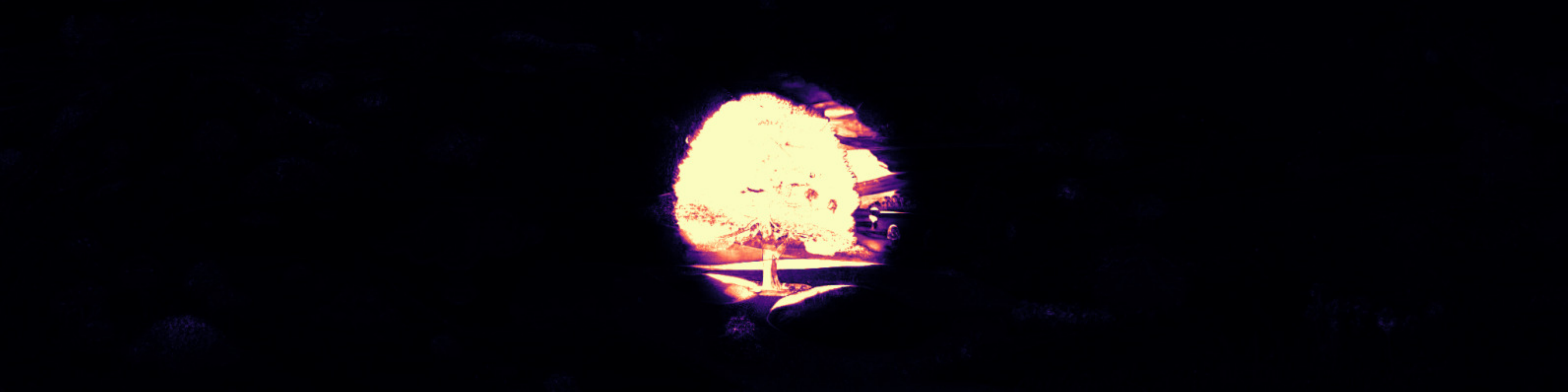}}\par \pnGap
  \pnLab{Base}\pnImg{\includegraphics[width=\pnW]{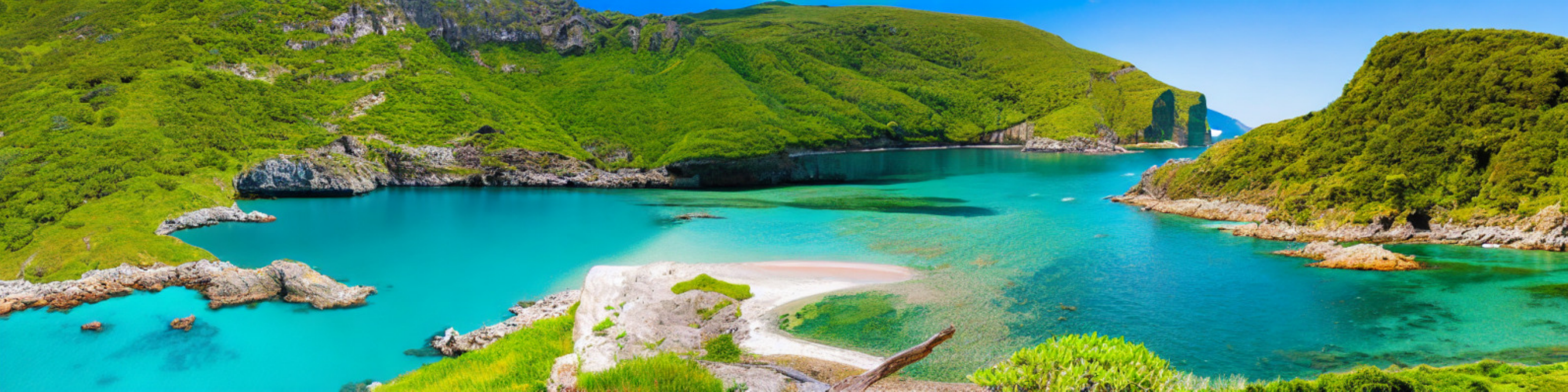}}\hspace{3pt}\pnTxt{A photo of a calm turquoise sea along a coastline of lush green grassy hills on a sunny day}{with a tall white lighthouse standing on a green headland}\par
  \pnLab{MD}\pnImg{\includegraphics[width=\pnW]{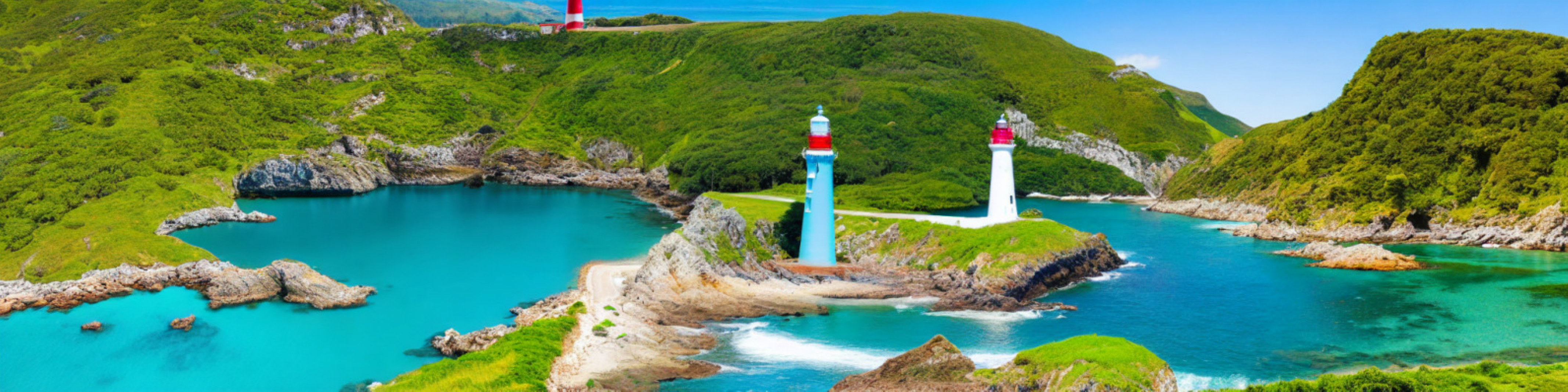}}\hspace{3pt}\pnImg{\includegraphics[width=\pnW]{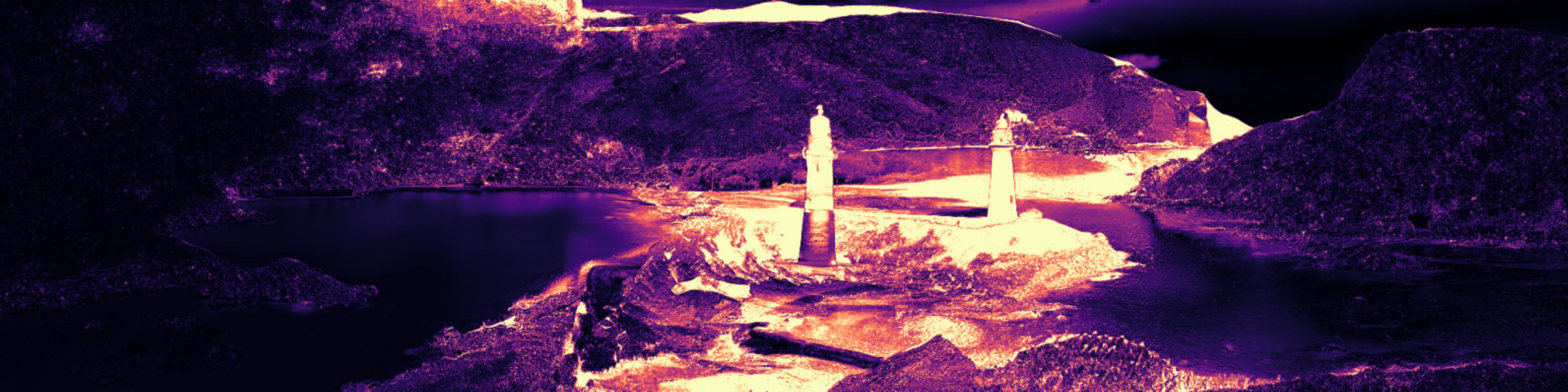}}\par
  \pnLab{Ours}\pnImg{\includegraphics[width=\pnW]{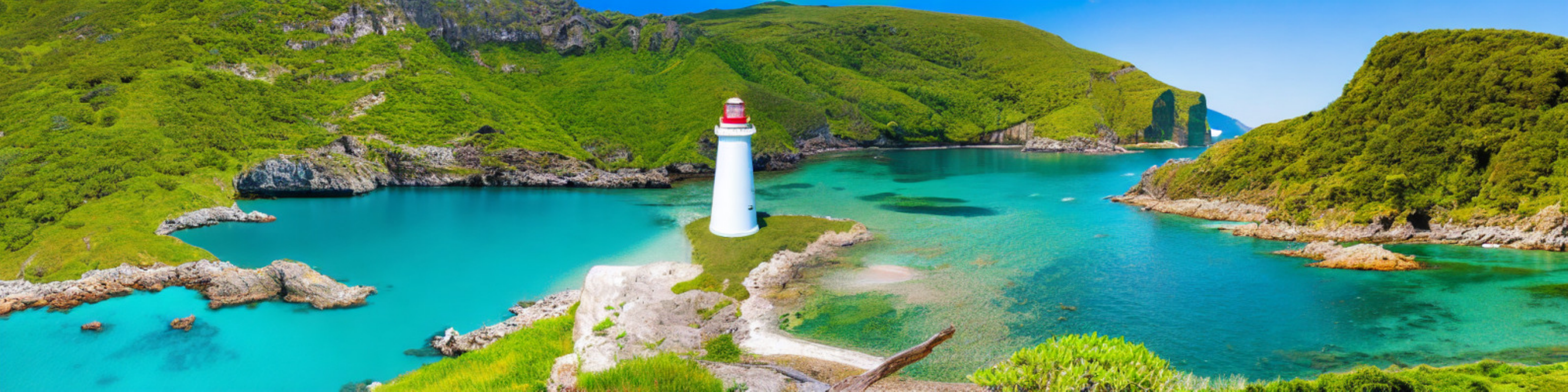}}\hspace{3pt}\pnImg{\includegraphics[width=\pnW]{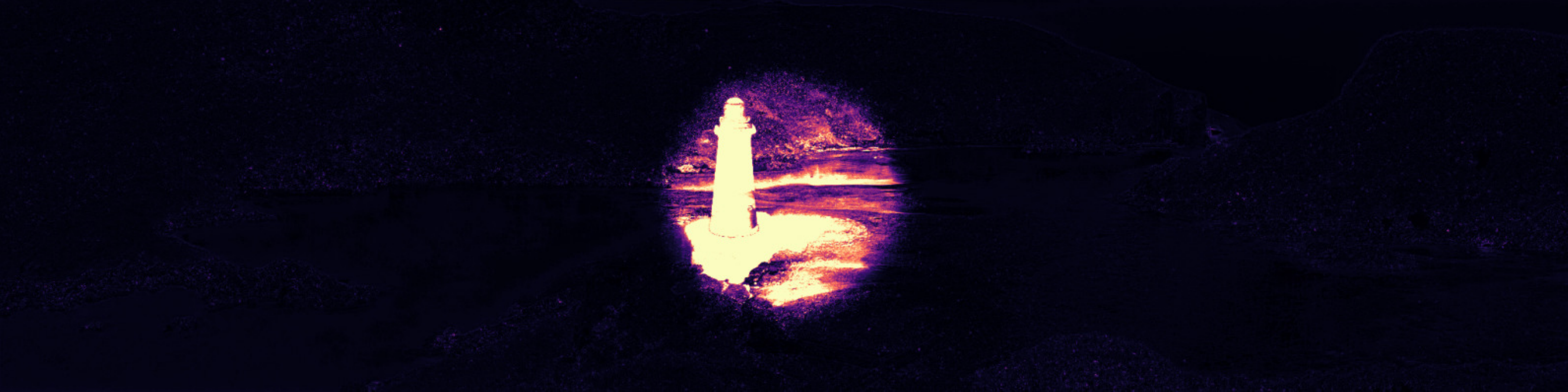}}\par 
    \caption{Panorama editing: MultiDiffusion (MD) versus \method, continued in Figure~\ref{fig:panorama-compare-2}, whose caption describes the layout.}
  \label{fig:panorama-compare}
\end{figure*}

\begin{figure*}[!tp]
  \centering
  \pnLab{Base}\pnImg{\includegraphics[width=\pnW]{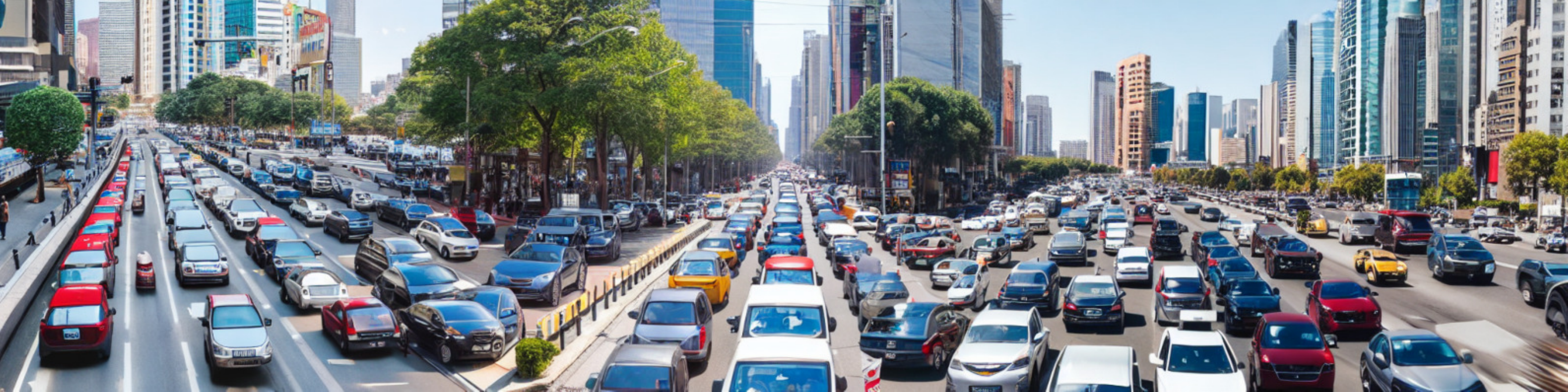}}\hspace{3pt}\pnTxt{A photo of a busy city street with cars in traffic on a sunny day}{A large red city bus driving on a busy city street with cars in traffic on a sunny day}\par
  \pnLab{MD}\pnImg{\includegraphics[width=\pnW]{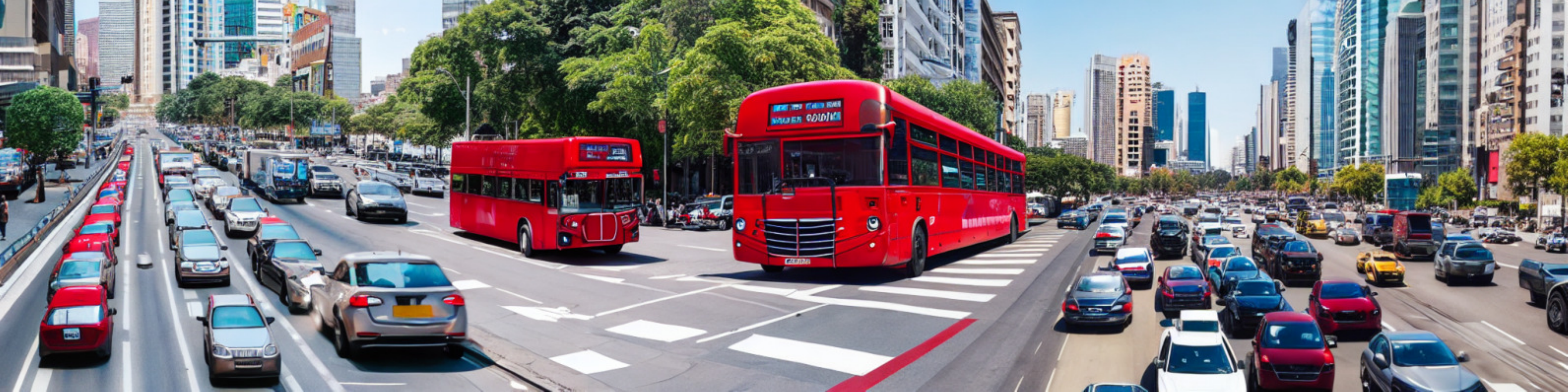}}\hspace{3pt}\pnImg{\includegraphics[width=\pnW]{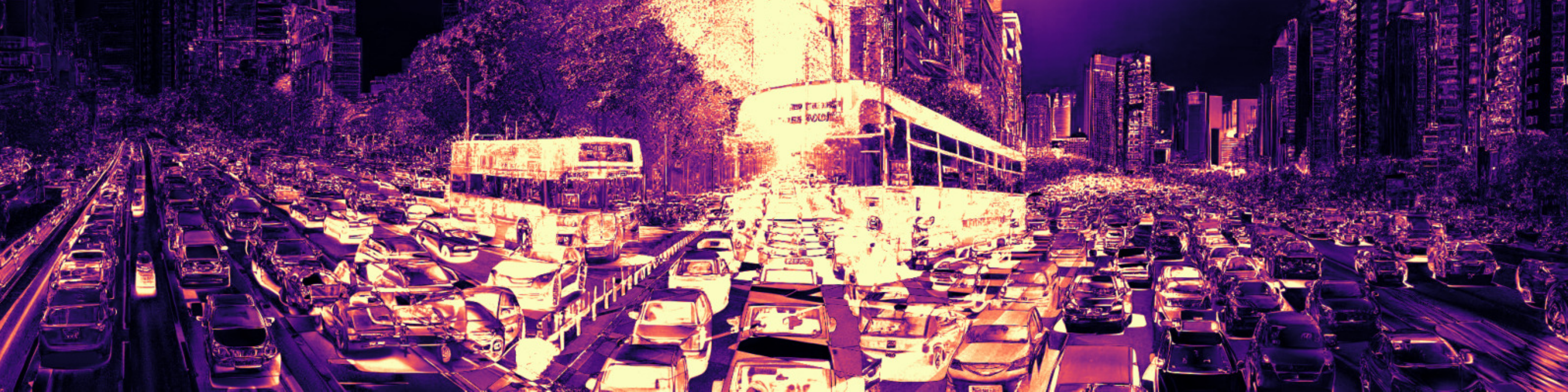}}\par
  \pnLab{Ours}\pnImg{\includegraphics[width=\pnW]{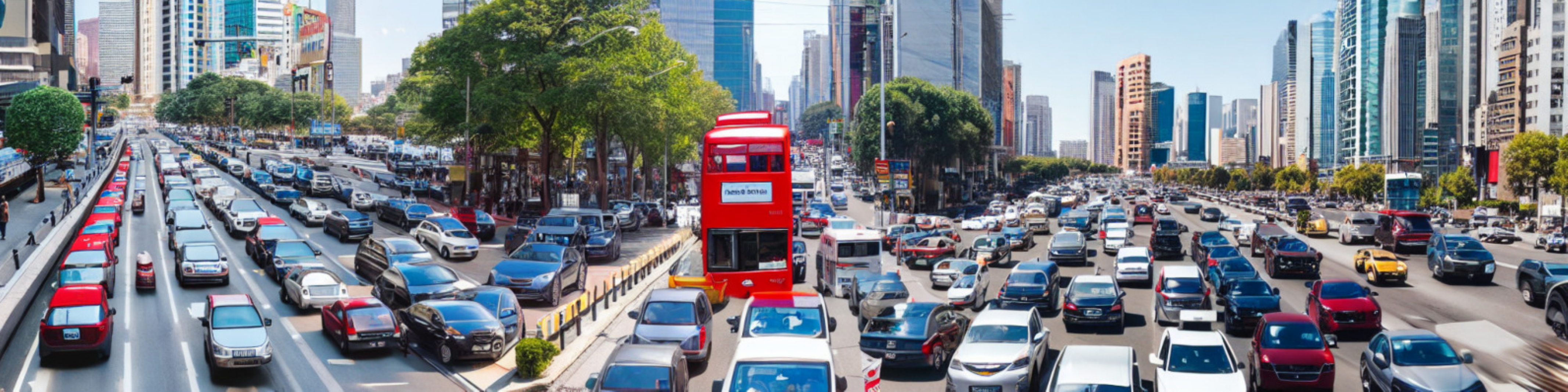}}\hspace{3pt}\pnImg{\includegraphics[width=\pnW]{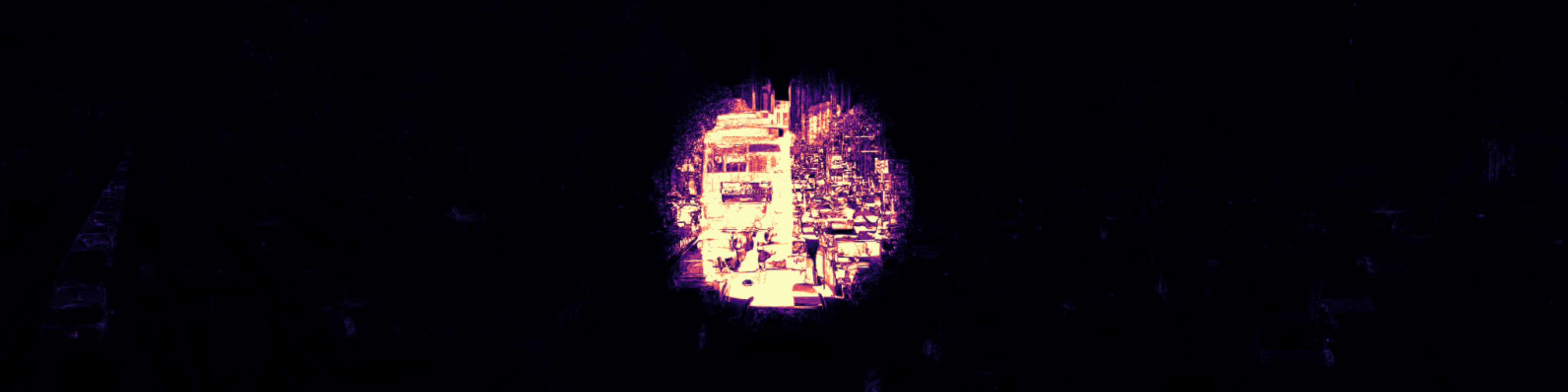}}\par \pnGap
  \pnLab{Base}\pnImg{\includegraphics[width=\pnW]{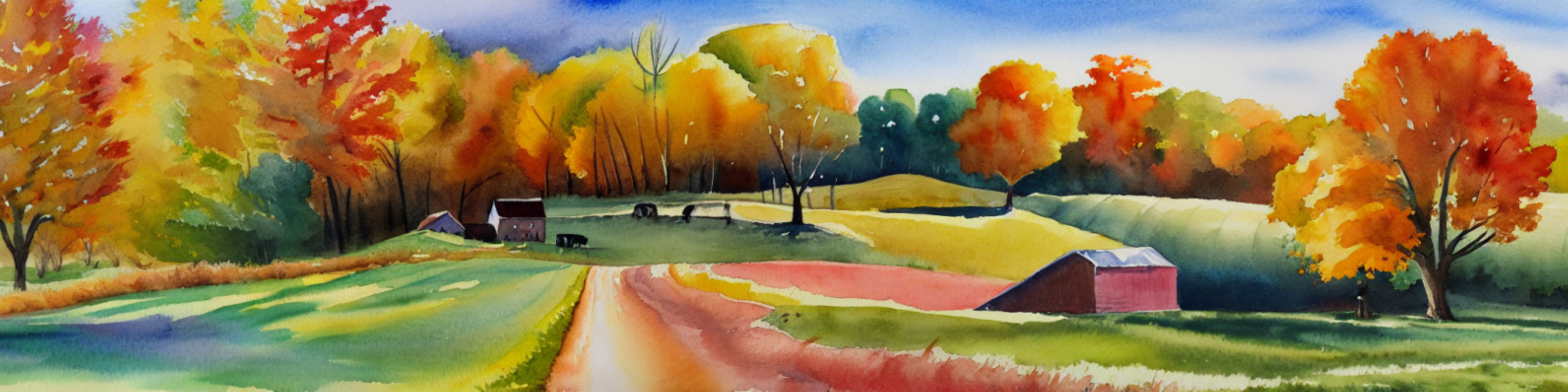}}\hspace{3pt}\pnTxt{A watercolor painting of rolling autumn farmland}{with a red wooden barn}\par
  \pnLab{MD}\pnImg{\includegraphics[width=\pnW]{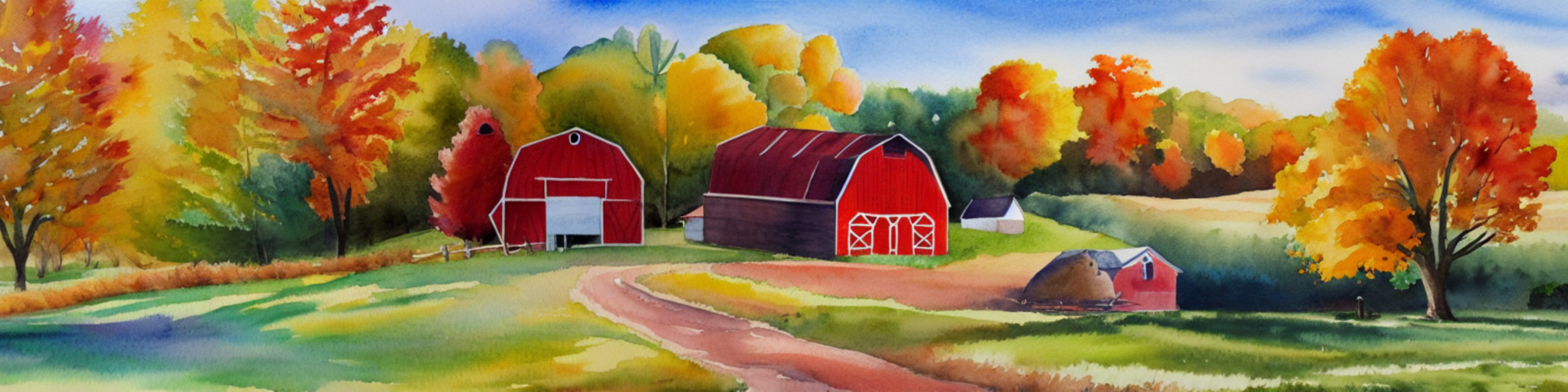}}\hspace{3pt}\pnImg{\includegraphics[width=\pnW]{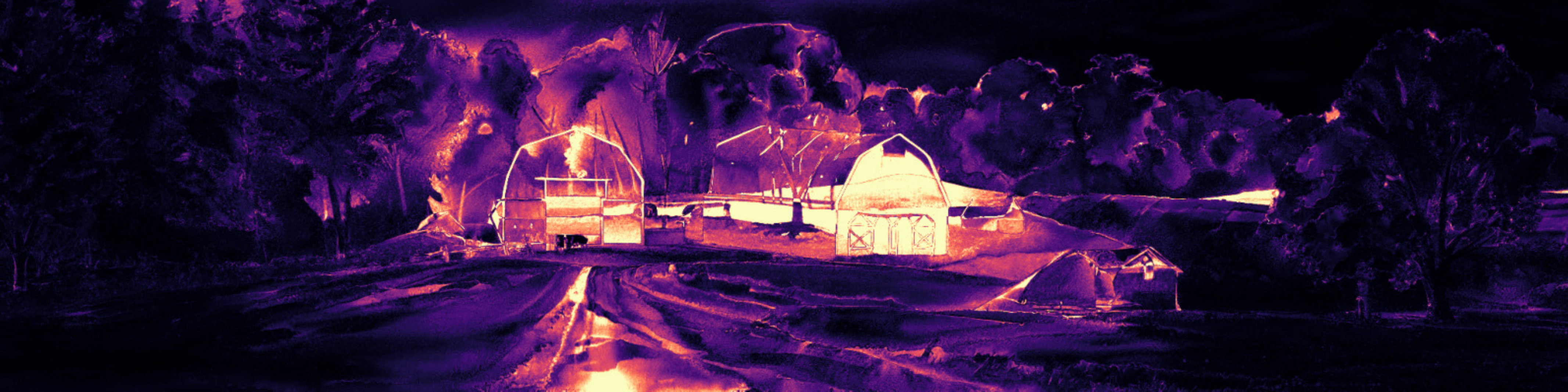}}\par
  \pnLab{Ours}\pnImg{\includegraphics[width=\pnW]{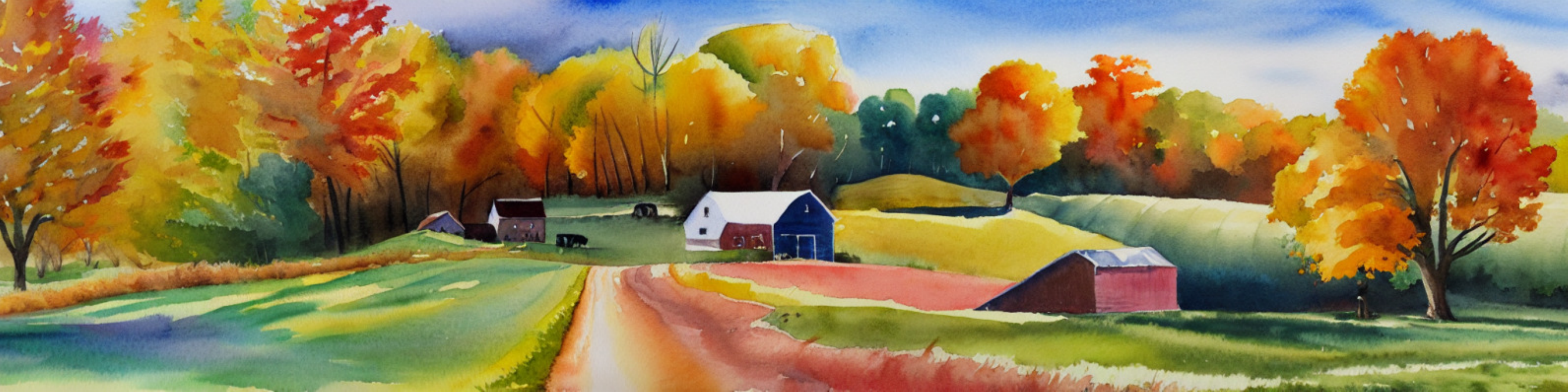}}\hspace{3pt}\pnImg{\includegraphics[width=\pnW]{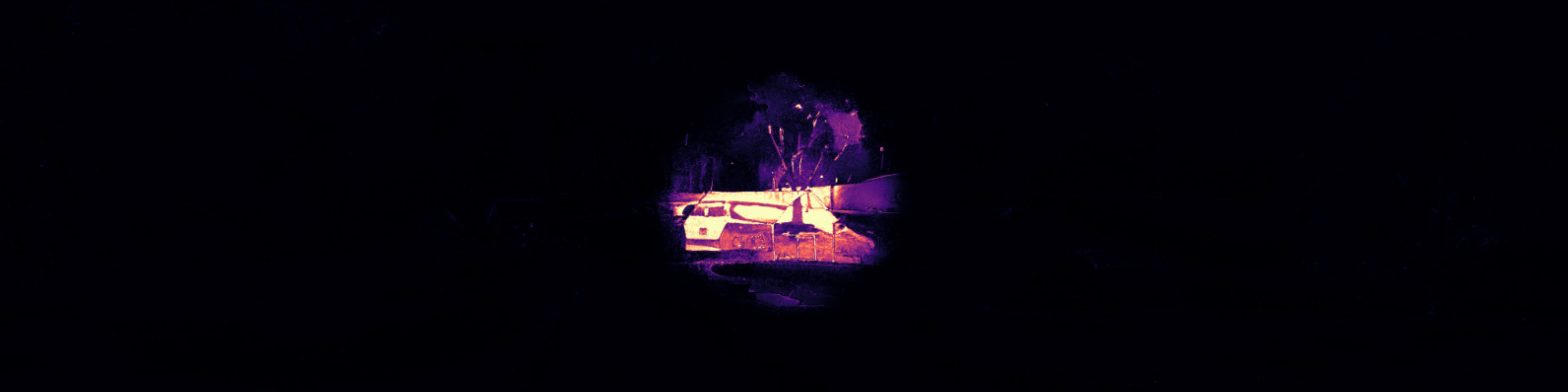}}\par 
    \caption{Panorama editing: MultiDiffusion (MD) versus \method, continued from Figure~\ref{fig:panorama-compare}. In each example in both figures, the top row shows the base panorama and its prompts, and the rows below show each method's edited panorama beside its per-pixel change from the base ($|\Delta|$, brighter is larger). MultiDiffusion changes content across the whole panorama, while \method concentrates the change around the edit.}
  \label{fig:panorama-compare-2}
\end{figure*}

\section*{Part II: Minecraft and embodied-agent experiments}
\addcontentsline{toc}{section}{Part II: Minecraft and embodied-agent experiments}

\section{Method}
\label{sec:appendix-minecraft}

\subsection{Game engine integration}
\label{sec:appendix-engine}
We connect and execute our experiments in Minecraft Java Edition 1.21.11, with our terrain server, served as a Flask app. We build on top of the Minecraft mod in \cite{goslin2025terrain}, which runs inside the Minecraft server and replaces its terrain generation, and we connect the mod to our custom Flask server in order to query the edited world or even send edit requests starting with an empty edit log. In the beginning, the server loads the pristine world as a function of seed value and at the desired resolution (30m). The server answers the requests in a serialized fashion, whereas the game concurrently requests terrain and renders the desired chunks. The server returns elevation and biome IDs, assigned by the biome classifier as 16-bit integer arrays, which is then converted into blocks. The edit request is exposed through four endpoints. \texttt{GET /edits} returns the current history $E_t$. \texttt{POST /edits} receives one edit record $e_{t+1}=(\tau_{t+1},G_{t+1},\alpha_{t+1})$, encoded as JSON with the operation, with its feather width, and the parameters. Before applying it, the server rejects the record if its parameters do not match its operation, since such a record would leave the layout conditioning unchanged. Otherwise it appends the record, $E_{t+1}=E_t\mathbin{\Vert}e_{t+1}$, which applies the conditioning change under the mask $m_{t+1}$, composites the edited and pristine layouts, and discards the cached windows that depend on the edit. The server returns the output footprint $F_{t+1}$ in blocks and chunks, and the mod clears its tile cache so that later queries return $J_{\theta,\pi}(s,E_{t+1};Q)$. A record whose geometry covers no coarse pixel centre has an empty footprint and cannot change the world, so the server reports it as an error. \texttt{POST /edits/batch} appends an ordered list of records as one step, $E_{t+k}=E_t\mathbin{\Vert}\Delta E$, and \texttt{DELETE /edits} resets the history to $E_0$.

\begin{figure*}[p]
  \centering
  \begin{subfigure}[t]{0.48\textwidth}
    \centering
    \includegraphics[width=0.9\linewidth]{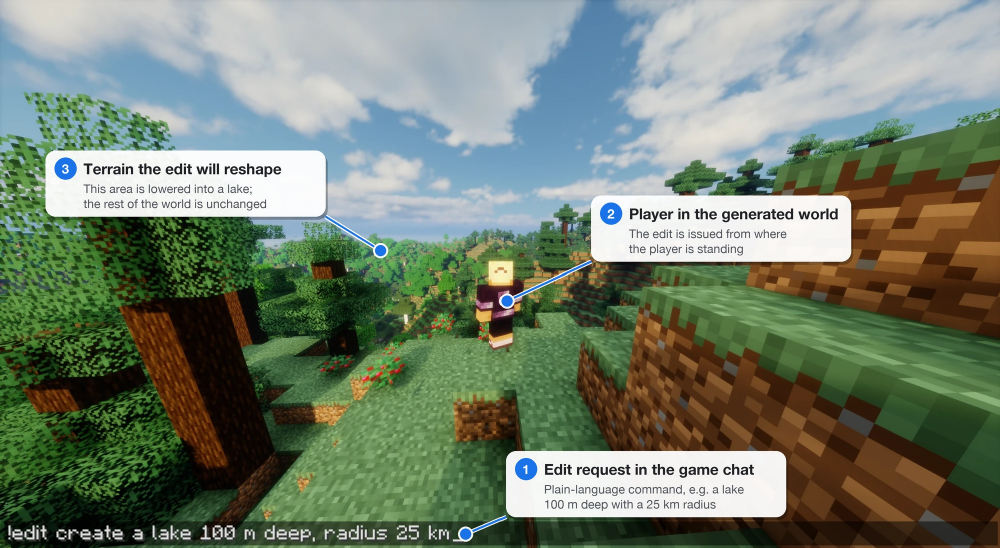}
    \caption*{(a) Before: edit request typed in chat}
  \end{subfigure}
  \hfill
  \begin{subfigure}[t]{0.48\textwidth}
    \centering
    \includegraphics[width=0.9\linewidth]{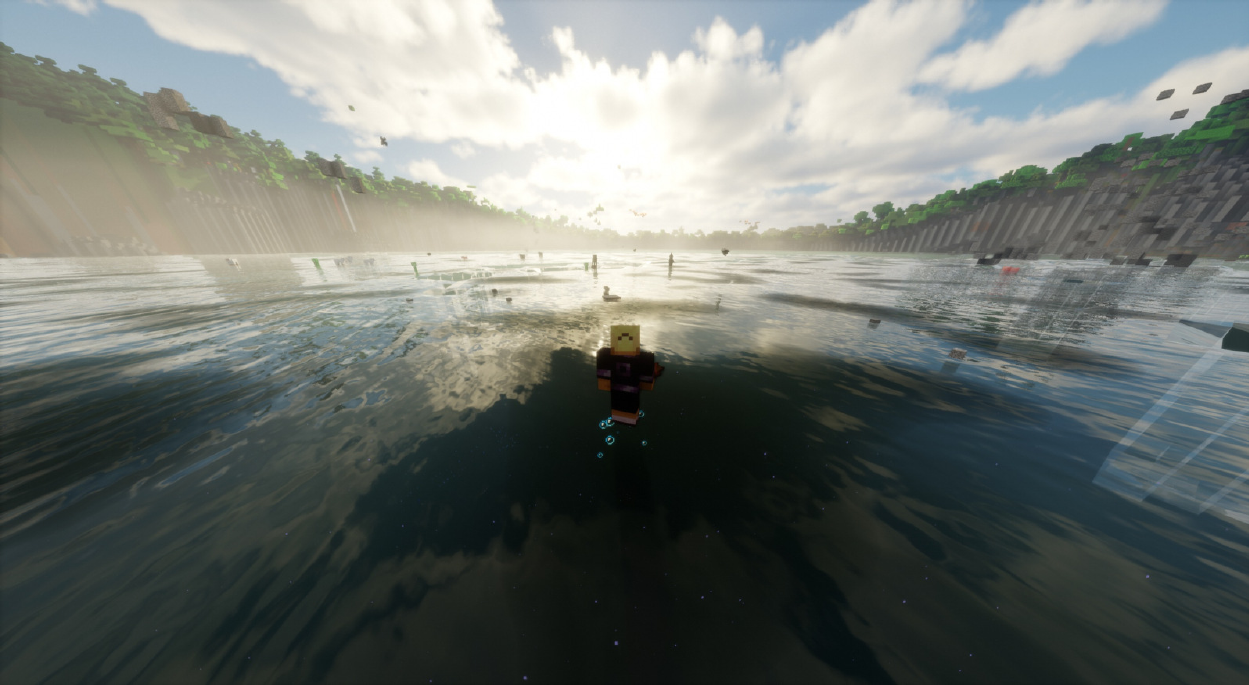}
    \caption*{(b) After: terrain lowered into a lake}
  \end{subfigure}
  \caption{Editing during play: A request typed in the game chat is resolved into an edit record and appended to the history; the mod then reshapes the already generated chunks around the player.}
  \label{fig:mc_ingame_edit}
\end{figure*}

\begin{figure*}[p]
    \centering
    \includegraphics[width=0.6\textwidth]{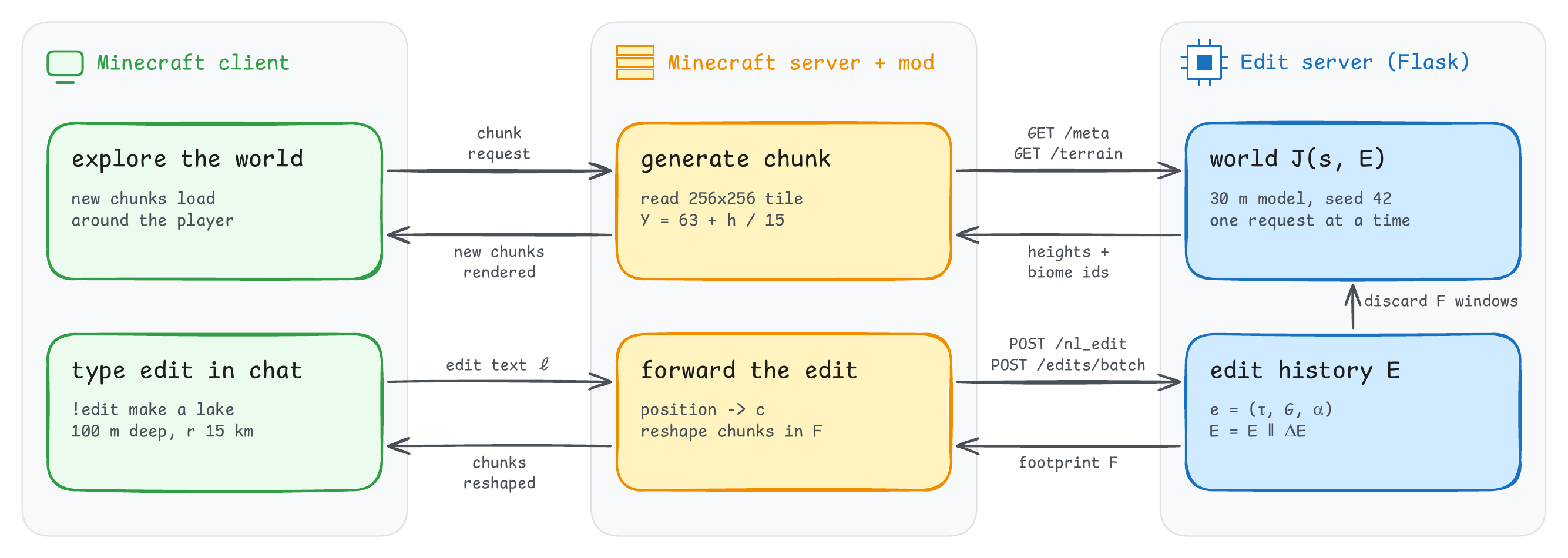}
    \caption{Connecting Minecraft to \method: The game queries our terrain server for chunks; edits typed in chat are appended to $E_t$ and reshape chunks inside the footprint $F$.}
    \label{fig:architecture_diagram}
\end{figure*}

\begin{figure*}[p]
  \centering
\begin{subfigure}[t]{0.325\linewidth}
    \centering
    \includegraphics[width=\linewidth]{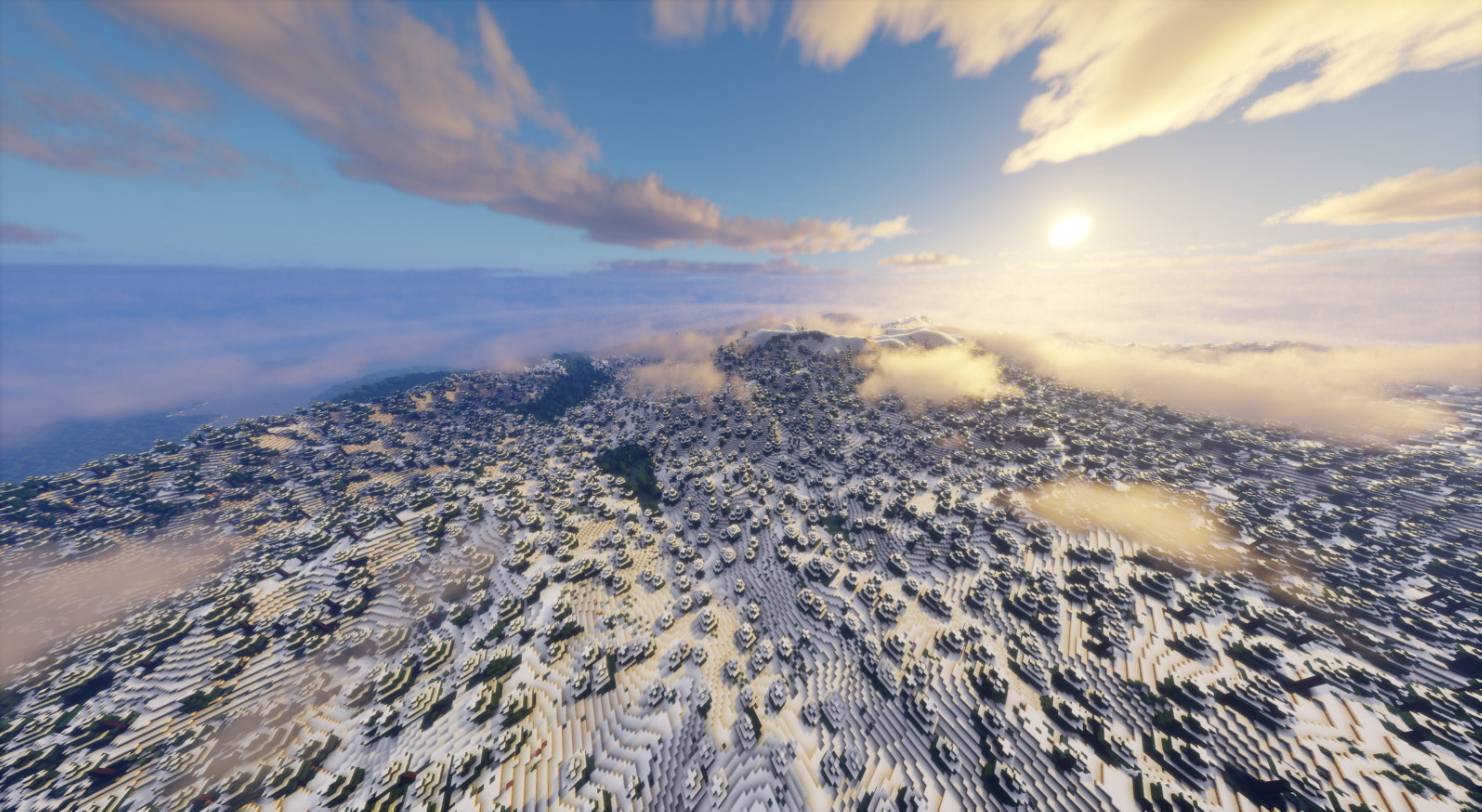}
    \caption*{(a) alpine massif at the treeline}
  \end{subfigure}\hfill
  \begin{subfigure}[t]{0.325\linewidth}
    \centering
    \includegraphics[width=\linewidth]{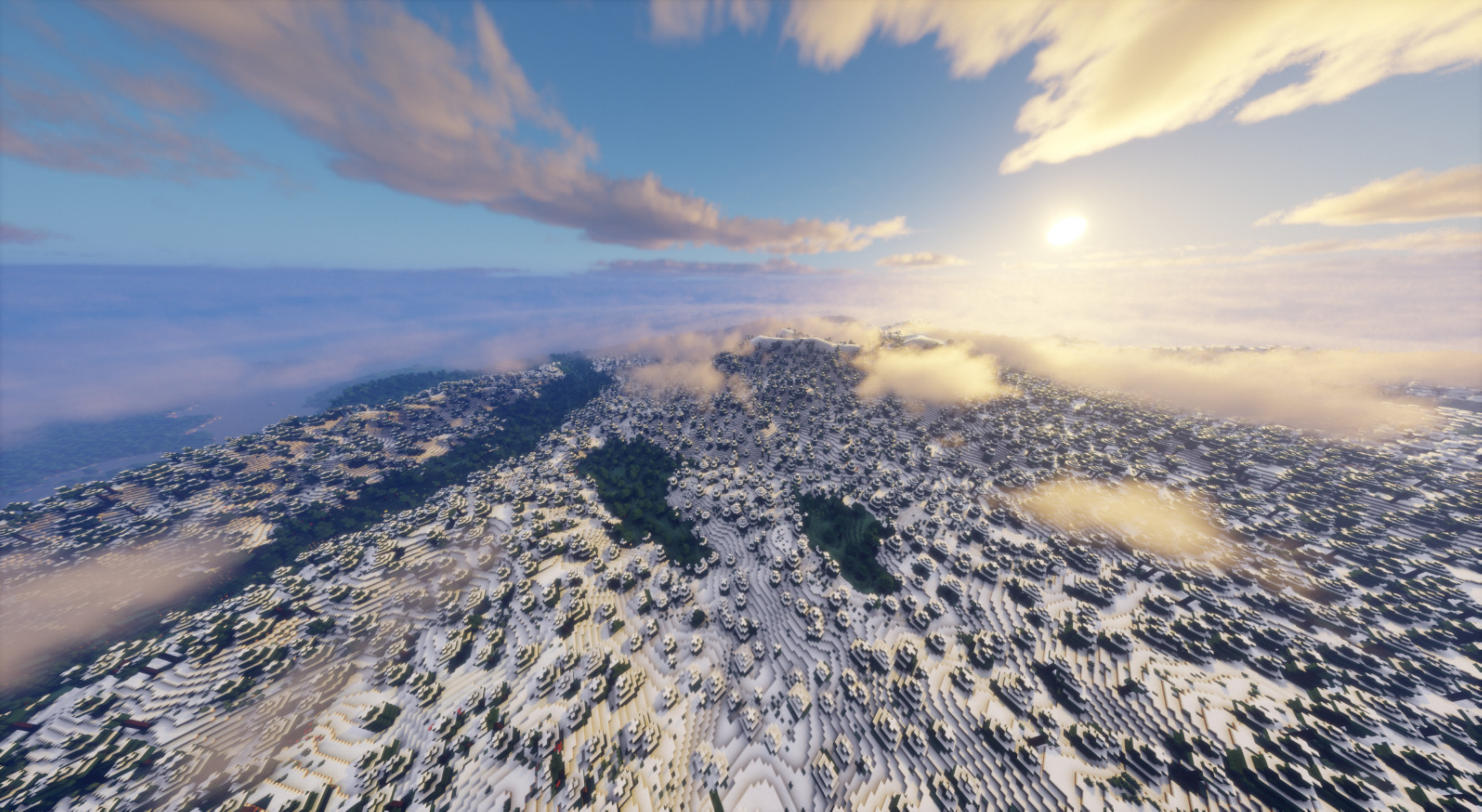}
    \caption*{(a) $+$ pass carved through the massif}
  \end{subfigure}\hfill
  \begin{subfigure}[t]{0.325\linewidth}
    \centering
    \includegraphics[width=\linewidth]{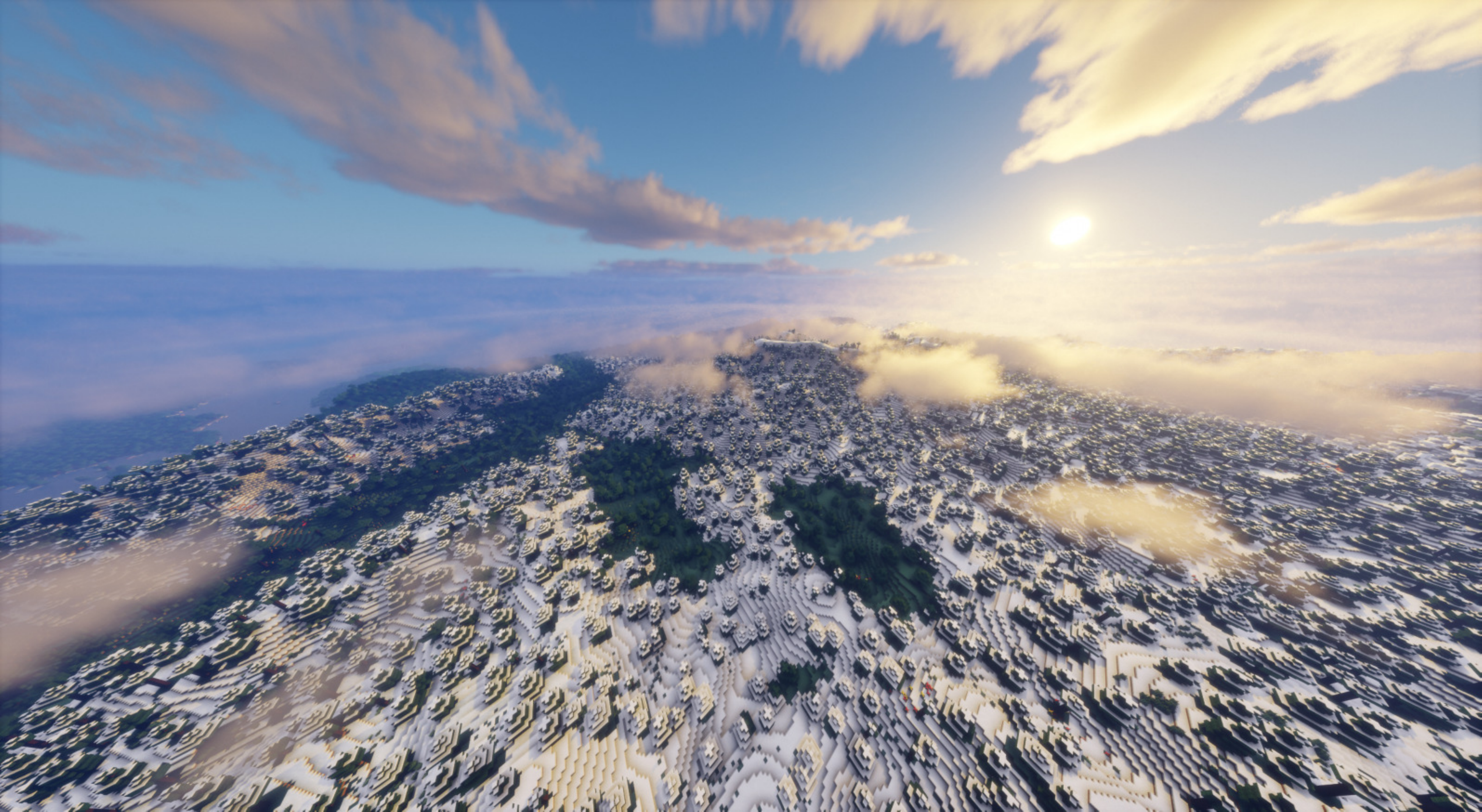}
    \caption*{(a) $+$ carve deepened}
  \end{subfigure}\\[3pt]

\begin{subfigure}[t]{0.325\linewidth}
    \centering
    \includegraphics[width=\linewidth]{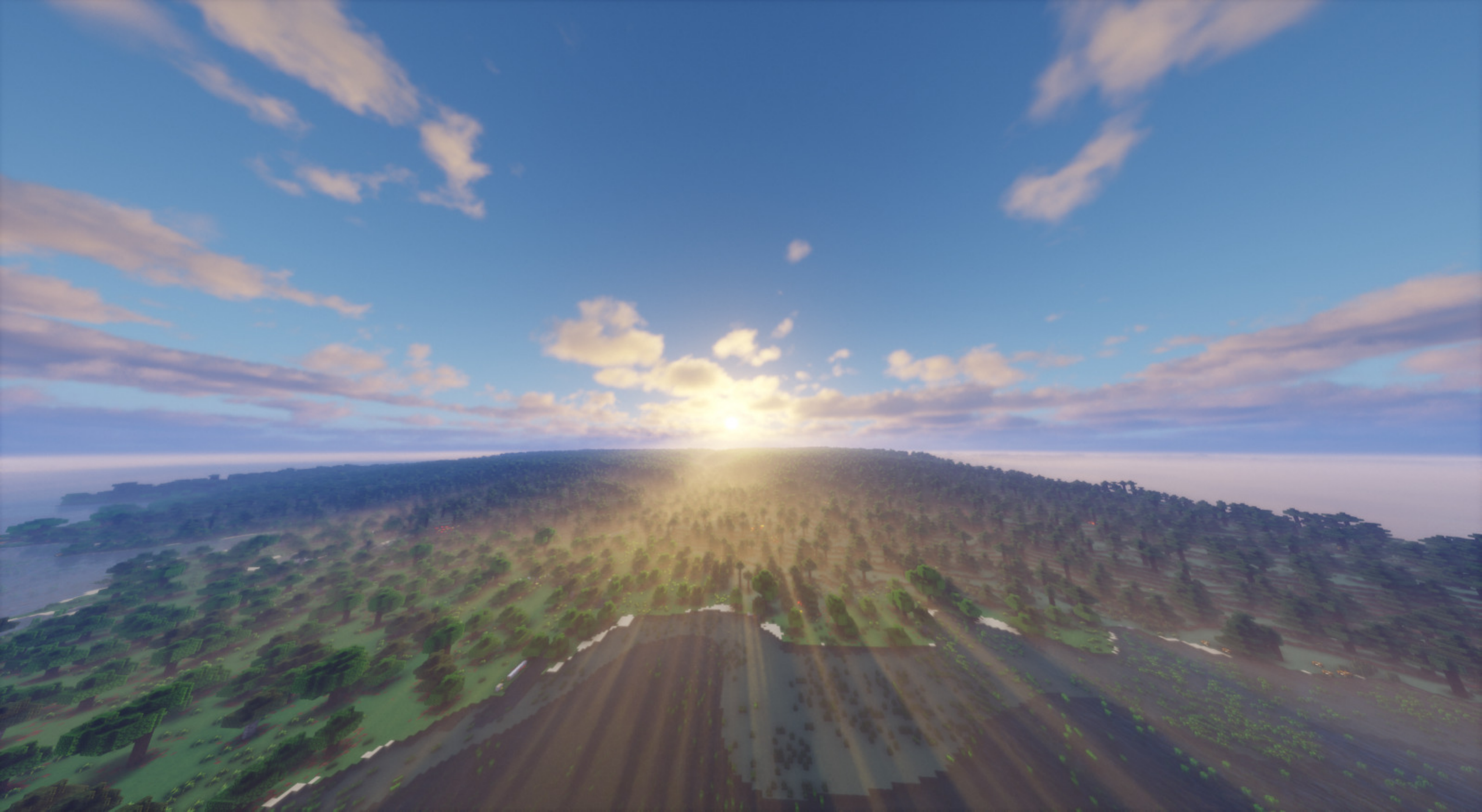}
    \caption*{(b) coastal wall from over the ocean}
  \end{subfigure}\hfill
  \begin{subfigure}[t]{0.325\linewidth}
    \centering
    \includegraphics[width=\linewidth]{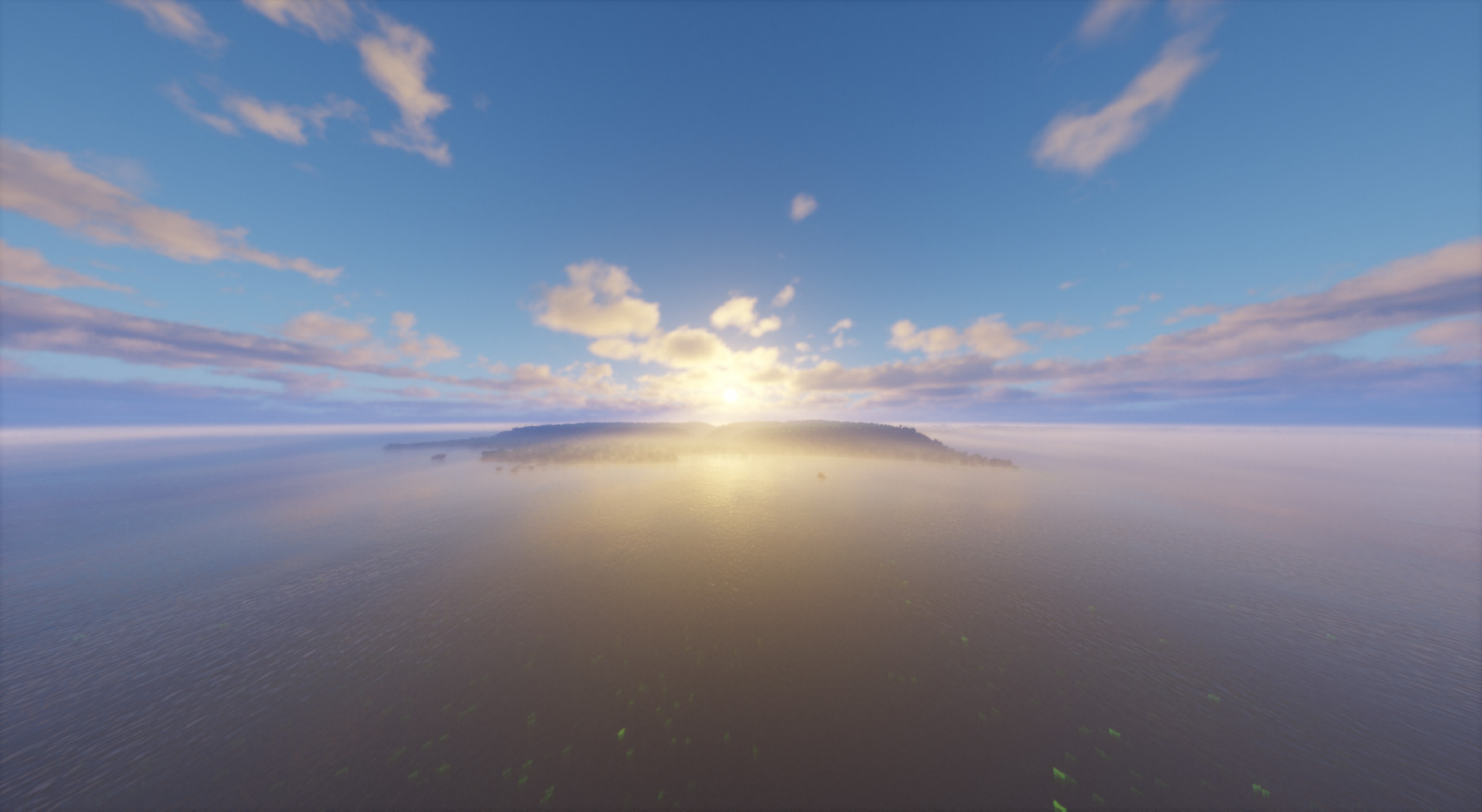}
    \caption*{(b) $+$ coastal cell lowered}
  \end{subfigure}\hfill
  \begin{subfigure}[t]{0.325\linewidth}
    \centering
    \includegraphics[width=\linewidth]{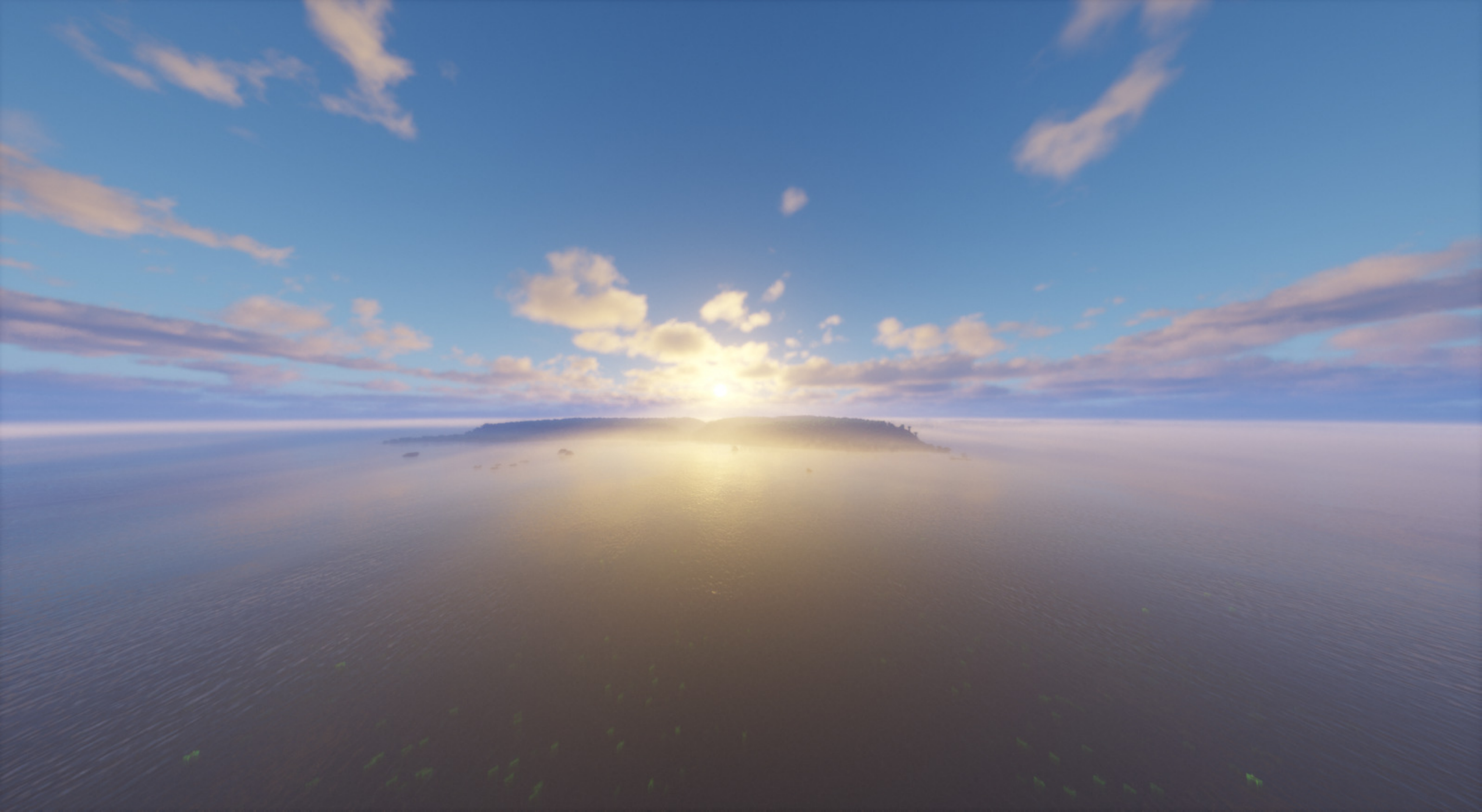}
    \caption*{(b) $+$ lowered further}
  \end{subfigure}\\[3pt]

\begin{subfigure}[t]{0.325\linewidth}
    \centering
    \includegraphics[width=\linewidth]{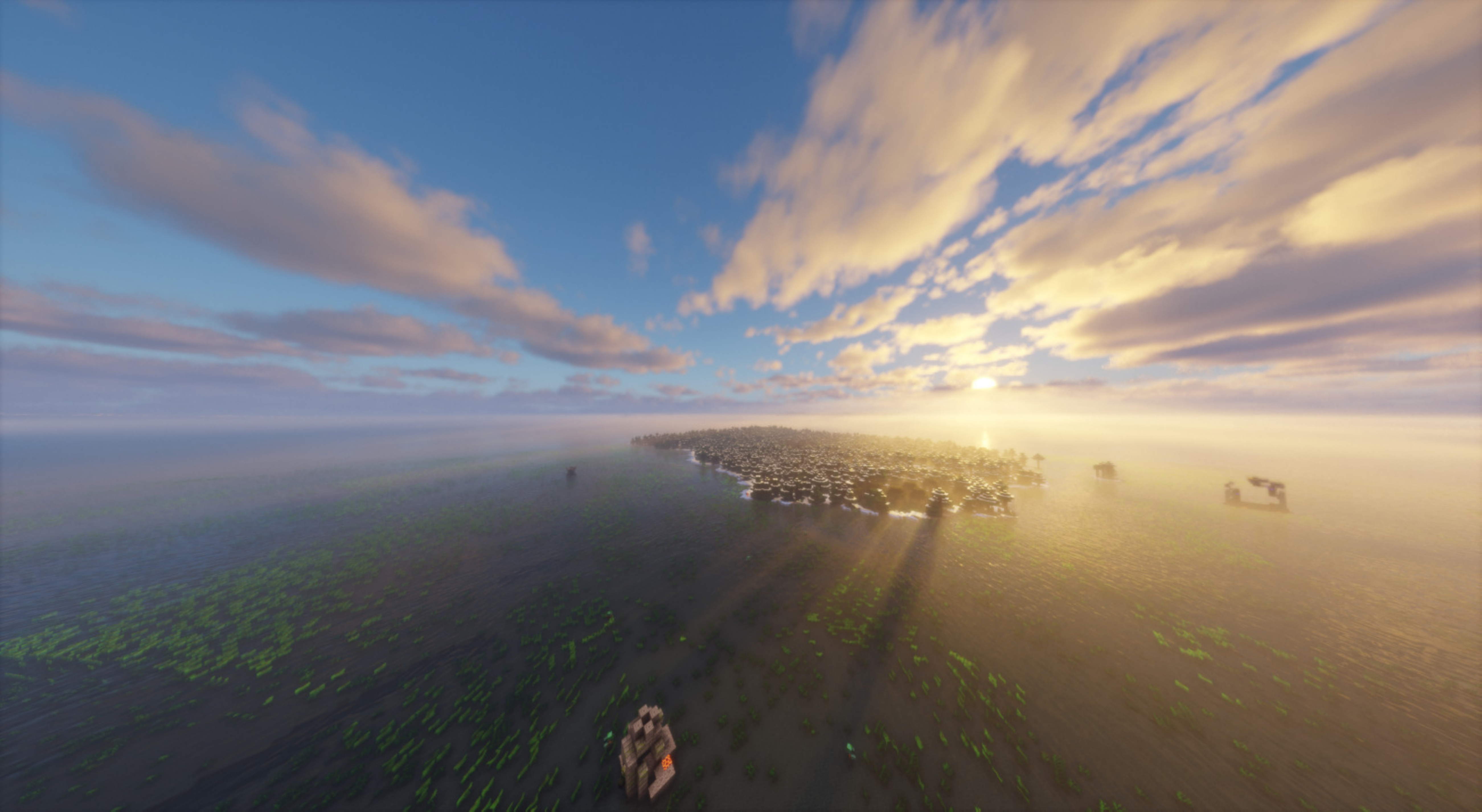}
    \caption*{(c) highland lake at dusk}
  \end{subfigure}\hfill
  \begin{subfigure}[t]{0.325\linewidth}
    \centering
    \includegraphics[width=\linewidth]{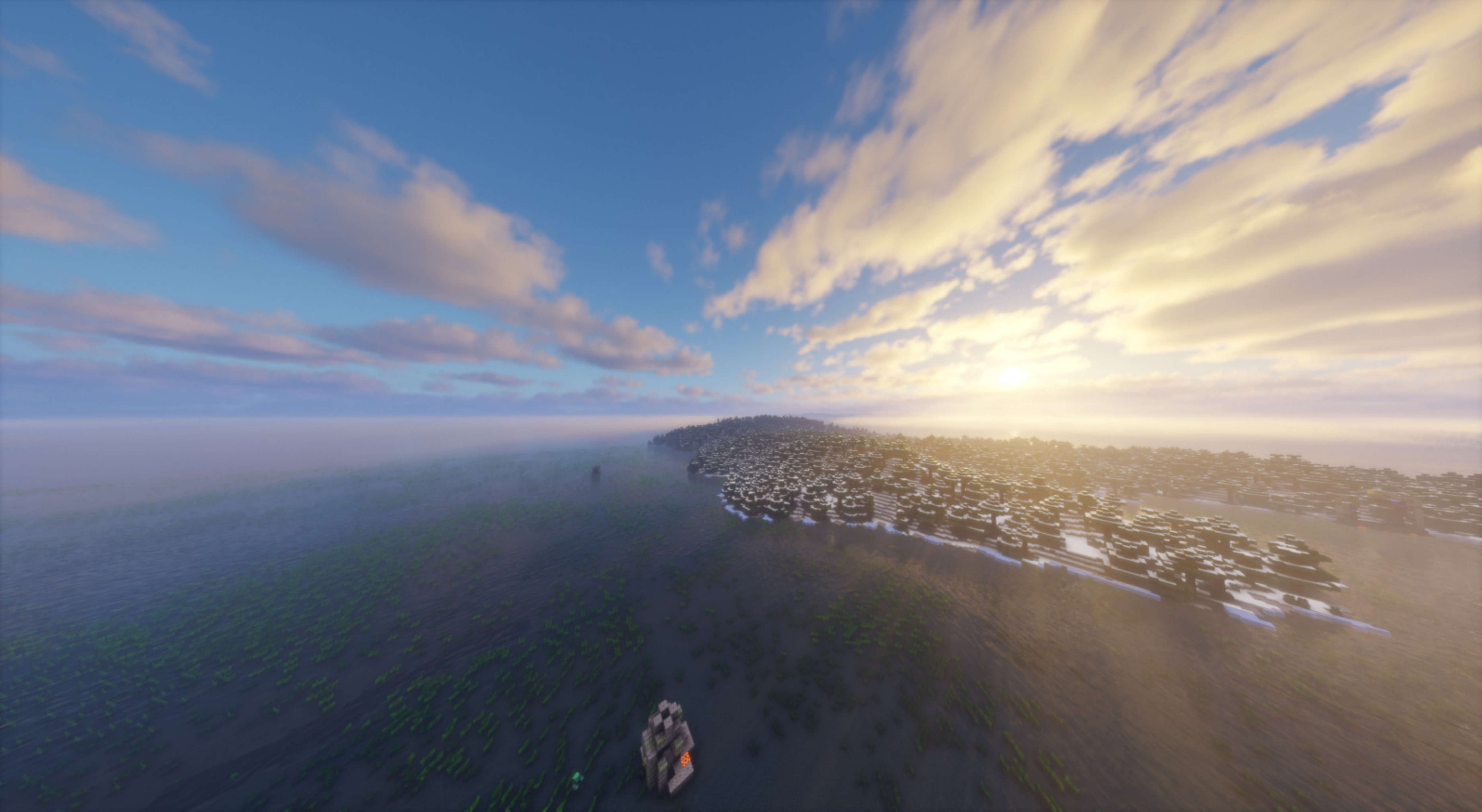}
    \caption*{(c) $+$ island raised in the lake}
  \end{subfigure}\hfill
  \begin{subfigure}[t]{0.325\linewidth}
    \centering
    \includegraphics[width=\linewidth]{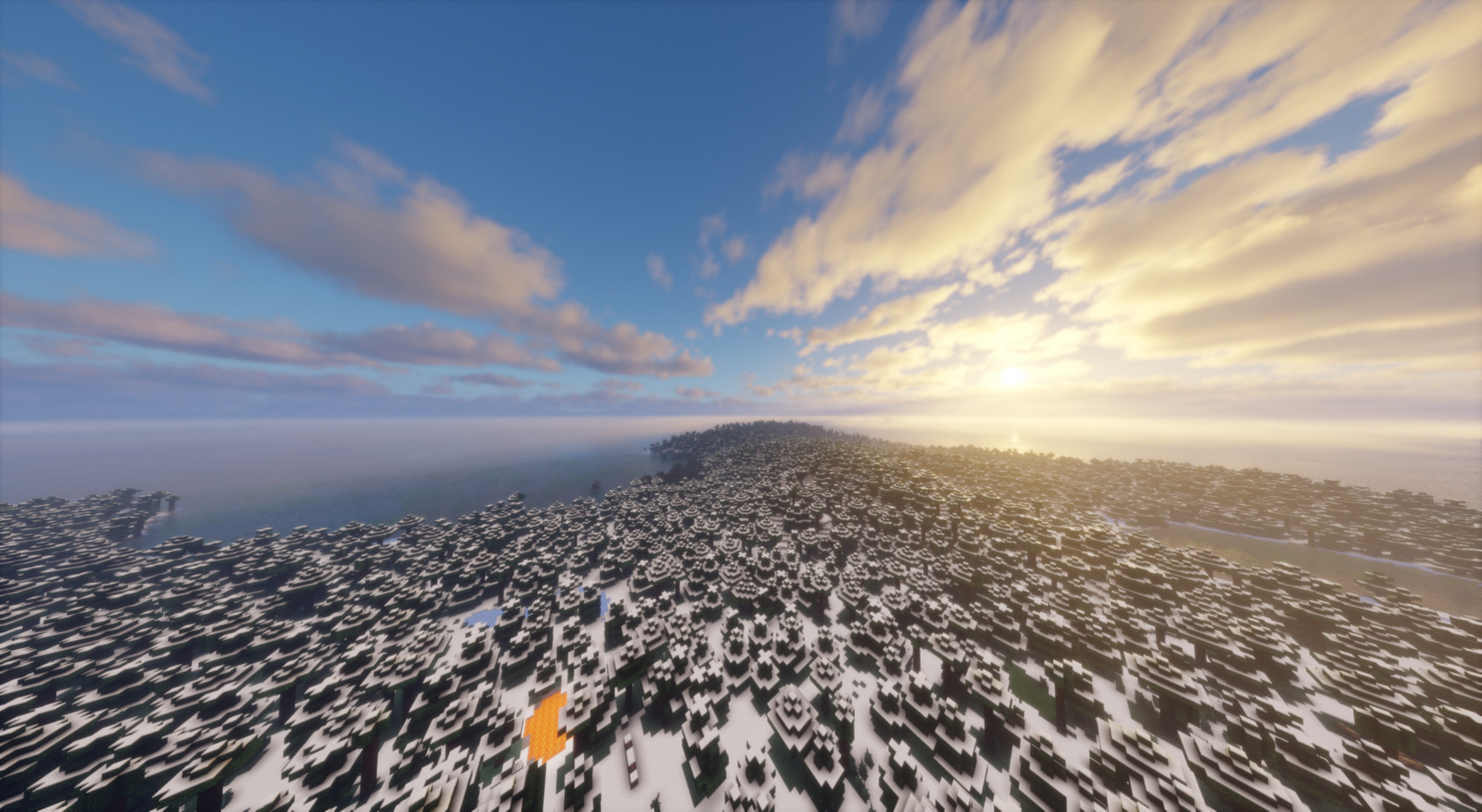}
    \caption*{(c) $+$ hills raised on the island}
  \end{subfigure}\\[3pt]

\begin{subfigure}[t]{0.325\linewidth}
    \centering
    \includegraphics[width=\linewidth]{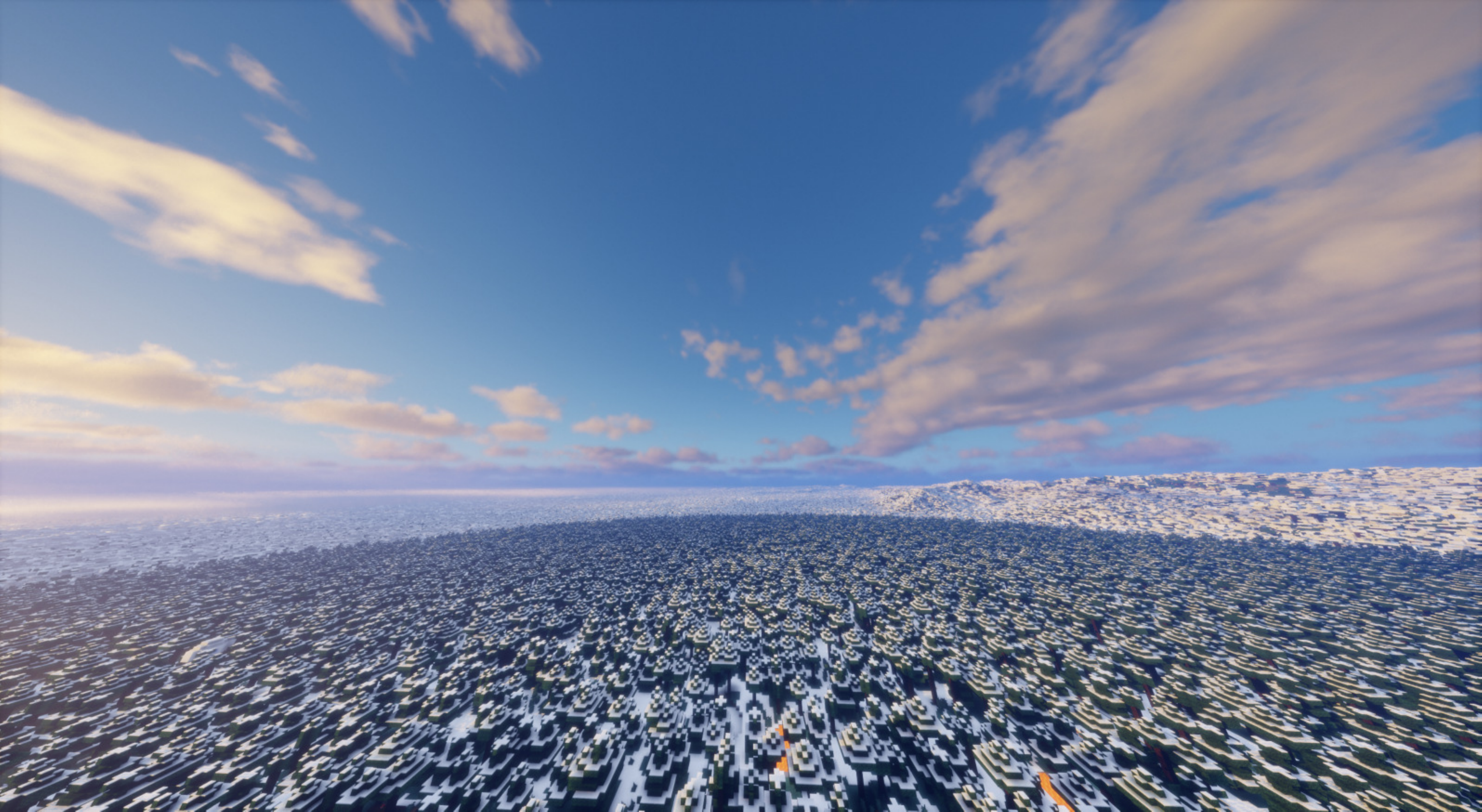}
    \caption*{(d) taiga to a hazy horizon}
  \end{subfigure}\hfill
  \begin{subfigure}[t]{0.325\linewidth}
    \centering
    \includegraphics[width=\linewidth]{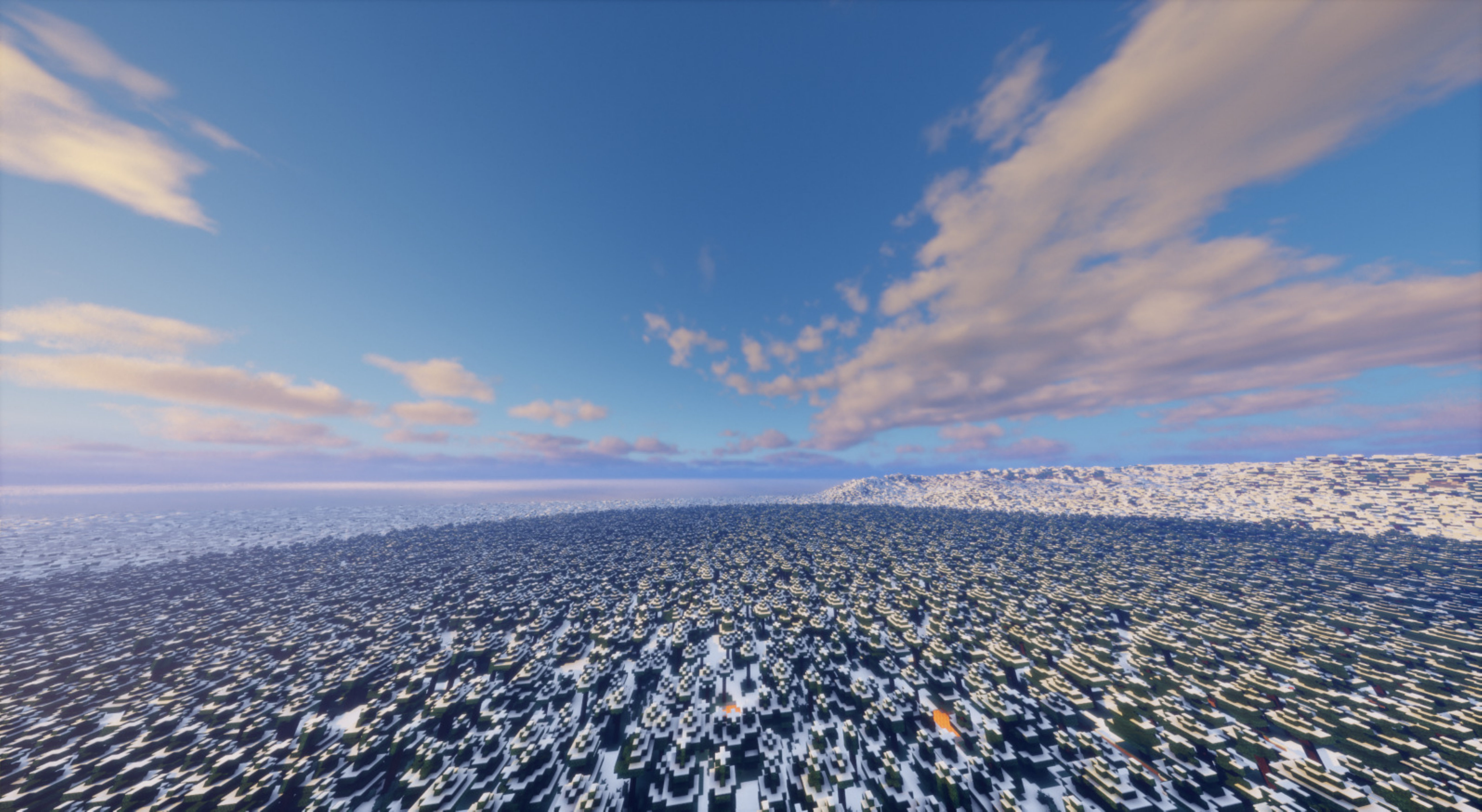}
    \caption*{(d) $+$ lake basin carved}
  \end{subfigure}\hfill
  \begin{subfigure}[t]{0.325\linewidth}
    \centering
    \includegraphics[width=\linewidth]{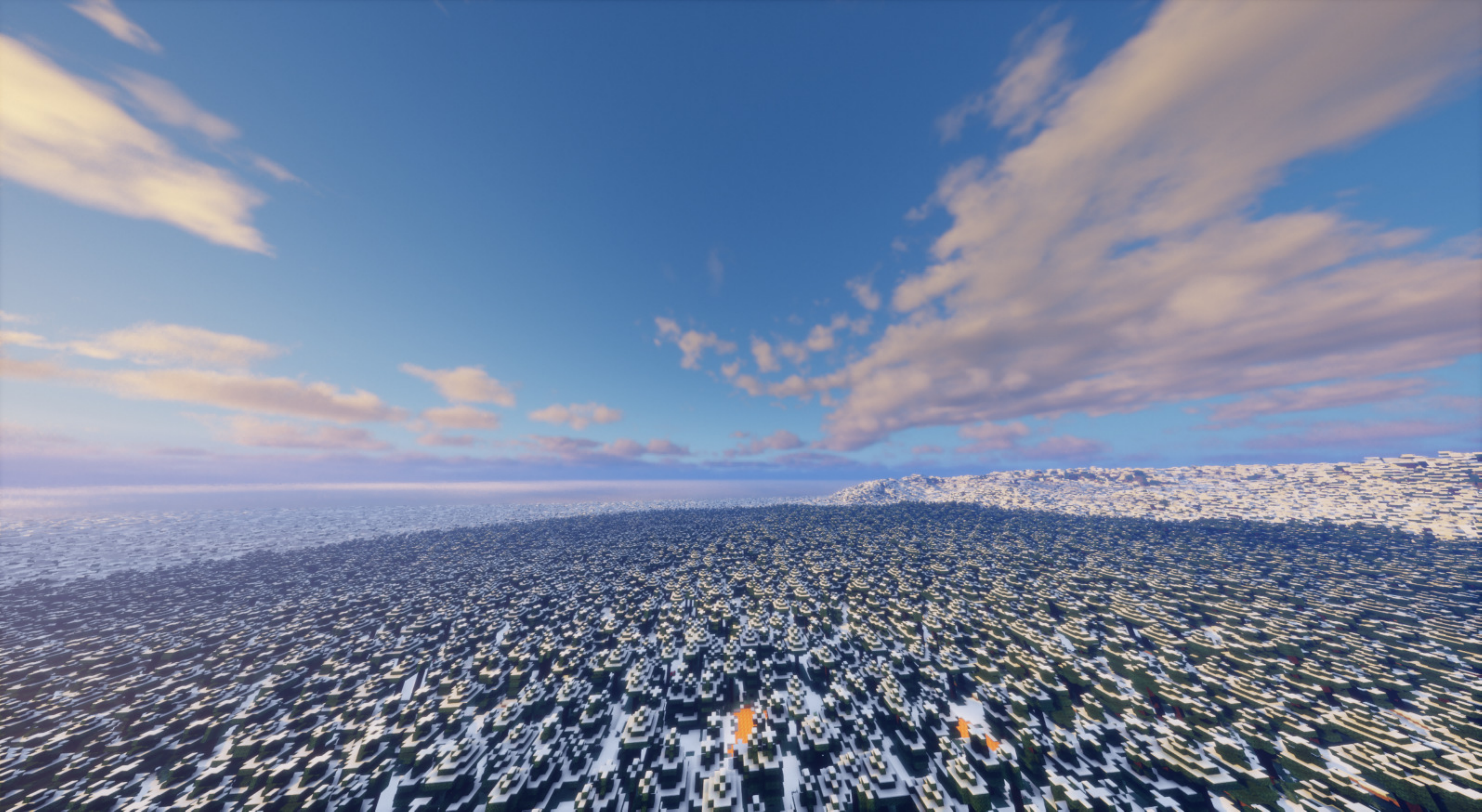}
    \caption*{(d) $+$ basin climate warmed}
  \end{subfigure}

  \caption{Multi-turn edits in the Minecraft world.}
  \label{fig:engine-edits}
\end{figure*}

\begin{figure*}[p]
  \centering
\begin{subfigure}[t]{0.29\linewidth}\centering
    \includegraphics[width=\linewidth]{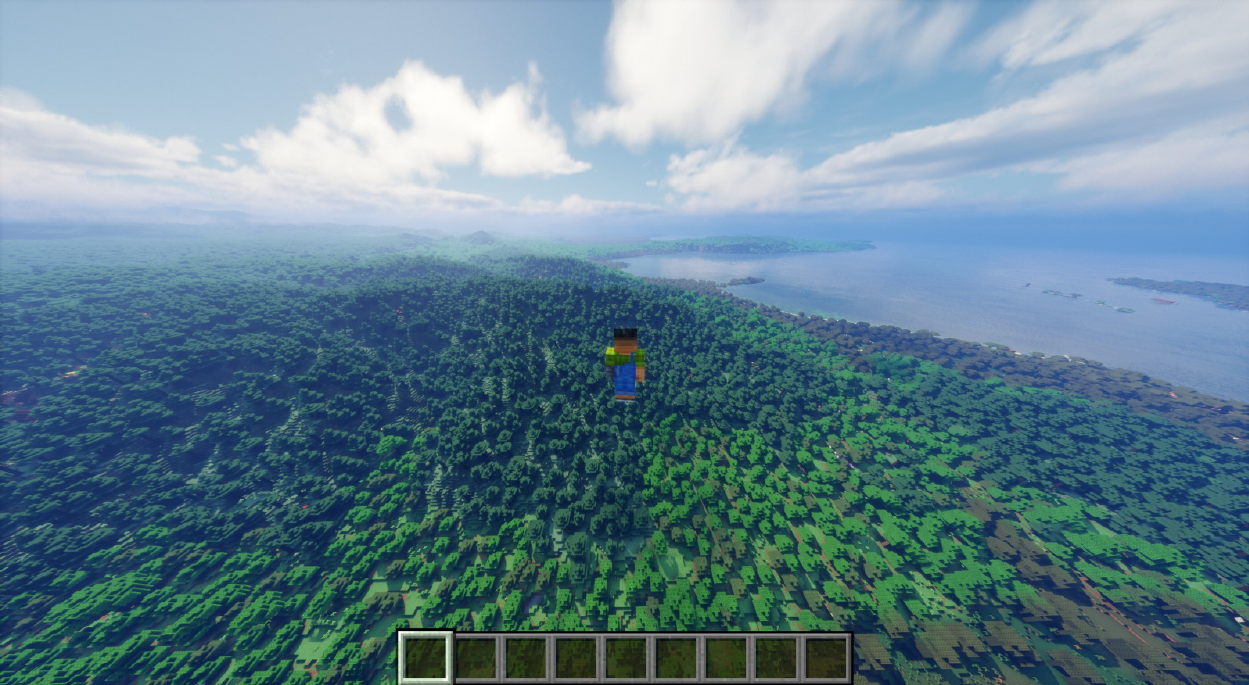}
    \caption*{(a) pristine, aerial}\end{subfigure}\hfill
  \begin{subfigure}[t]{0.29\linewidth}\centering
    \includegraphics[width=\linewidth]{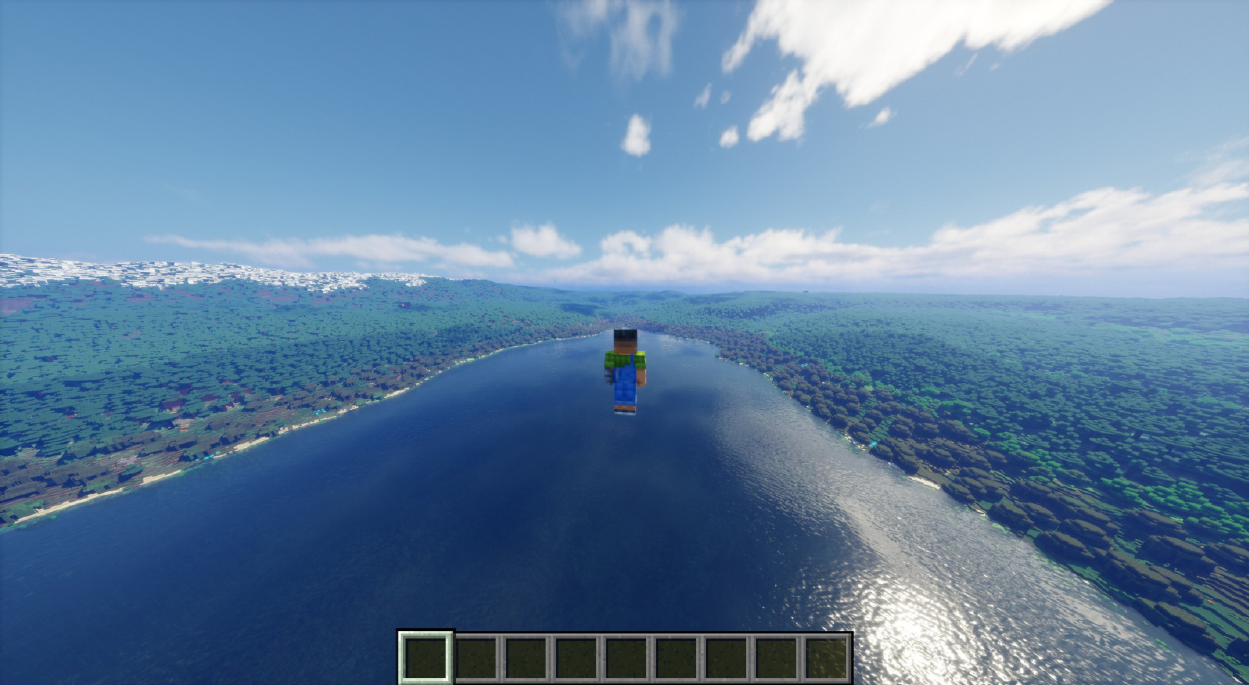}
    \caption*{(b) lake, aerial}\end{subfigure}\hfill
  \begin{subfigure}[t]{0.29\linewidth}\centering
    \includegraphics[width=\linewidth]{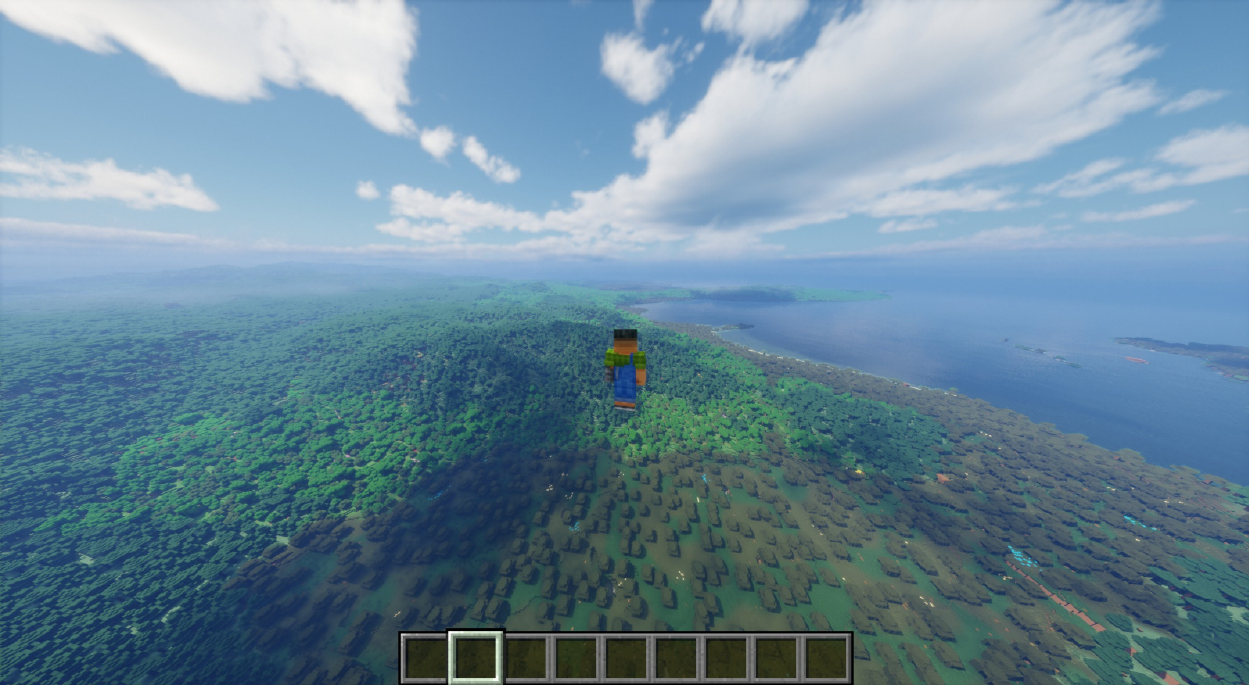}
    \caption*{(c) lower $-300$\,m, aerial}\end{subfigure}\\[3pt]
\begin{subfigure}[t]{0.29\linewidth}\centering
    \includegraphics[width=\linewidth]{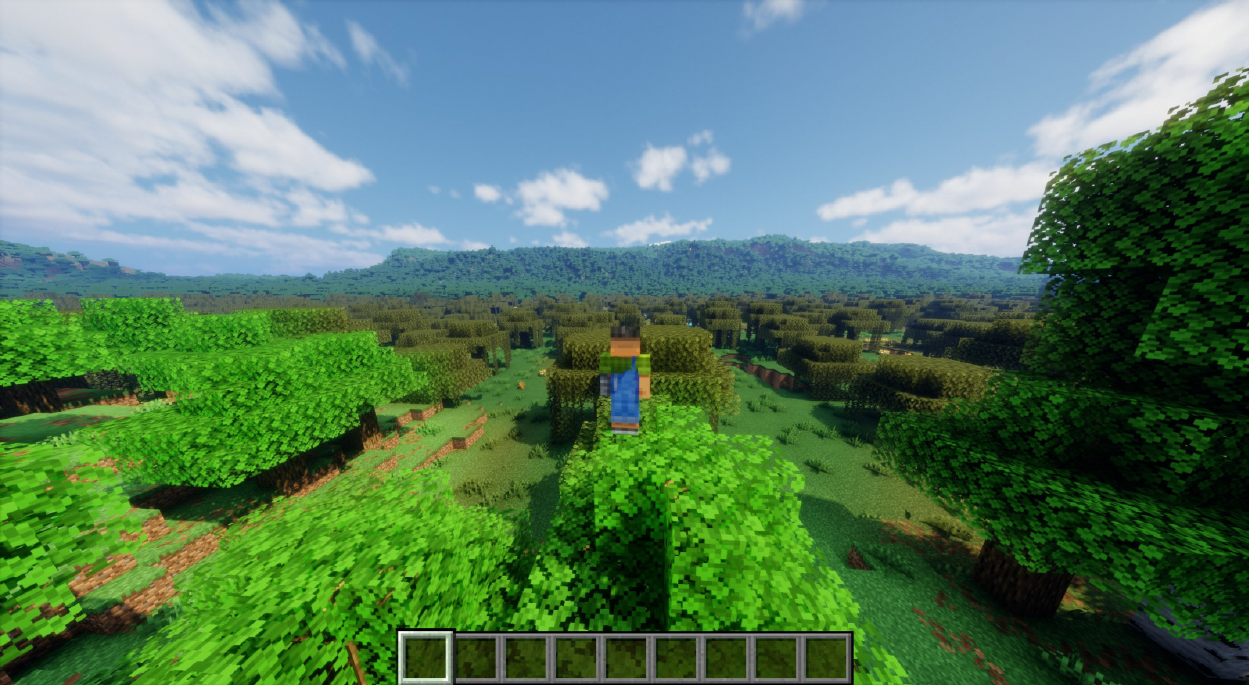}
    \caption*{(d) pristine, ground}\end{subfigure}\hfill
  \begin{subfigure}[t]{0.29\linewidth}\centering
    \includegraphics[width=\linewidth]{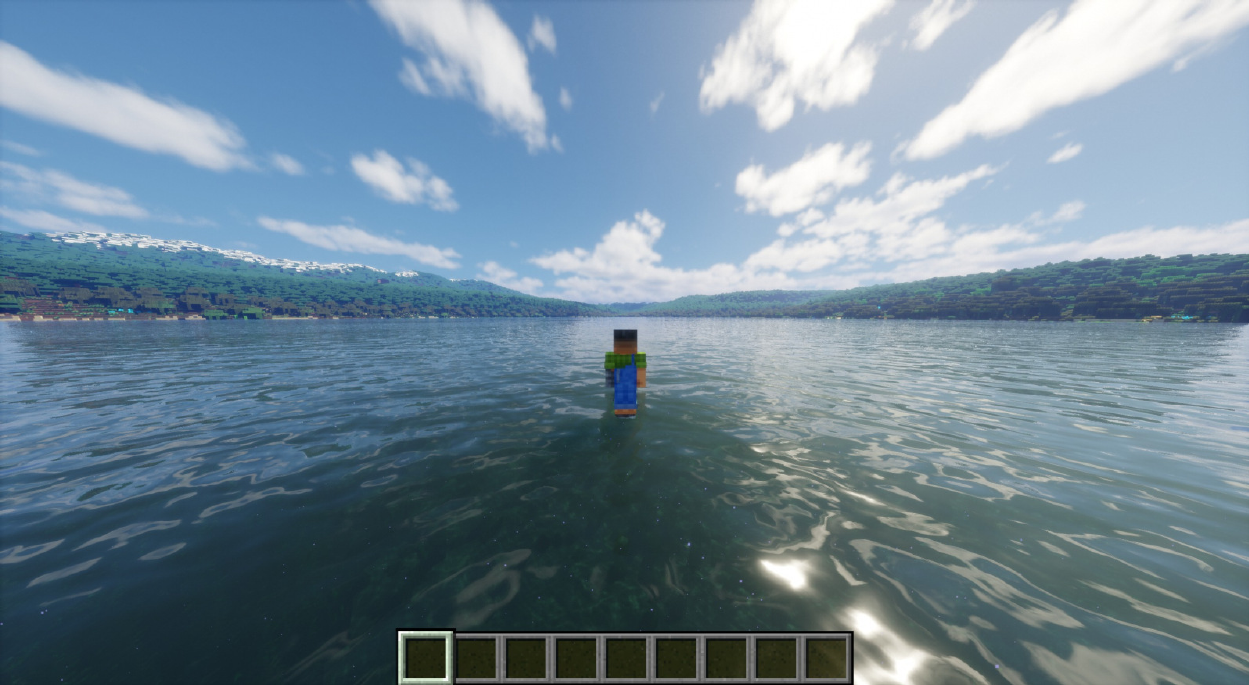}
    \caption*{(e) lake, ground}\end{subfigure}\hfill
  \begin{subfigure}[t]{0.29\linewidth}\centering
    \includegraphics[width=\linewidth]{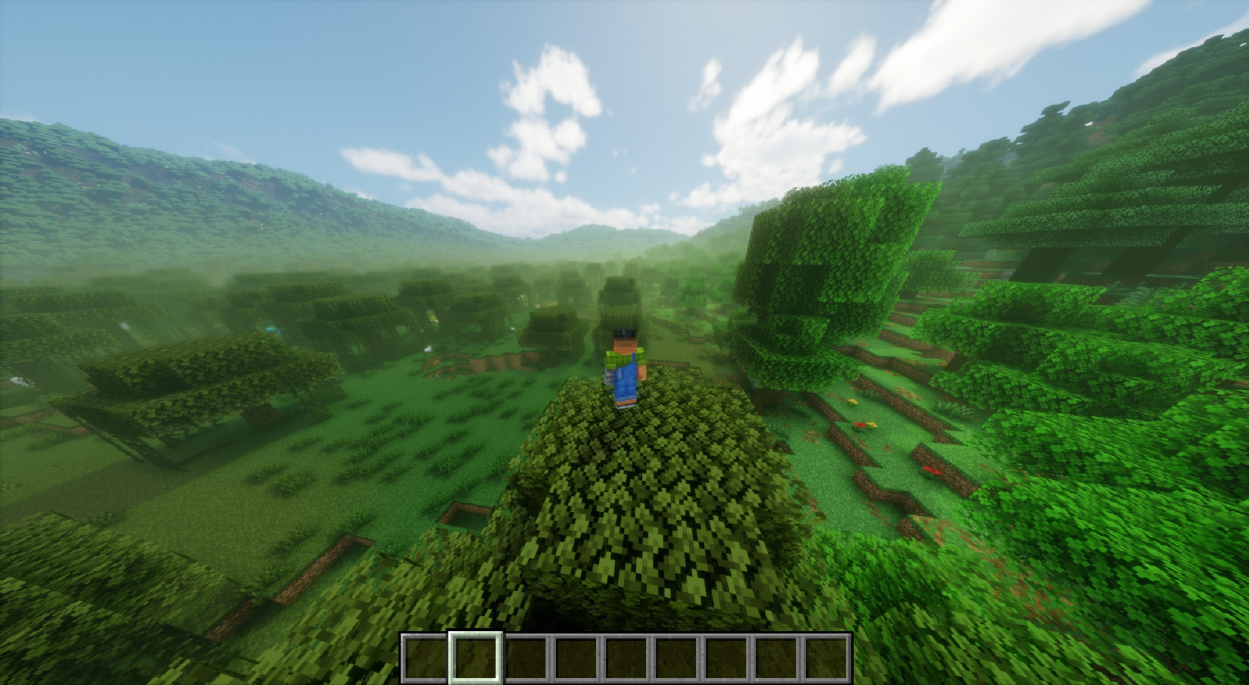}
    \caption*{(f) lower $-300$\,m, ground}\end{subfigure}\\[6pt]
\begin{subfigure}[t]{0.29\linewidth}\centering
    \includegraphics[width=\linewidth]{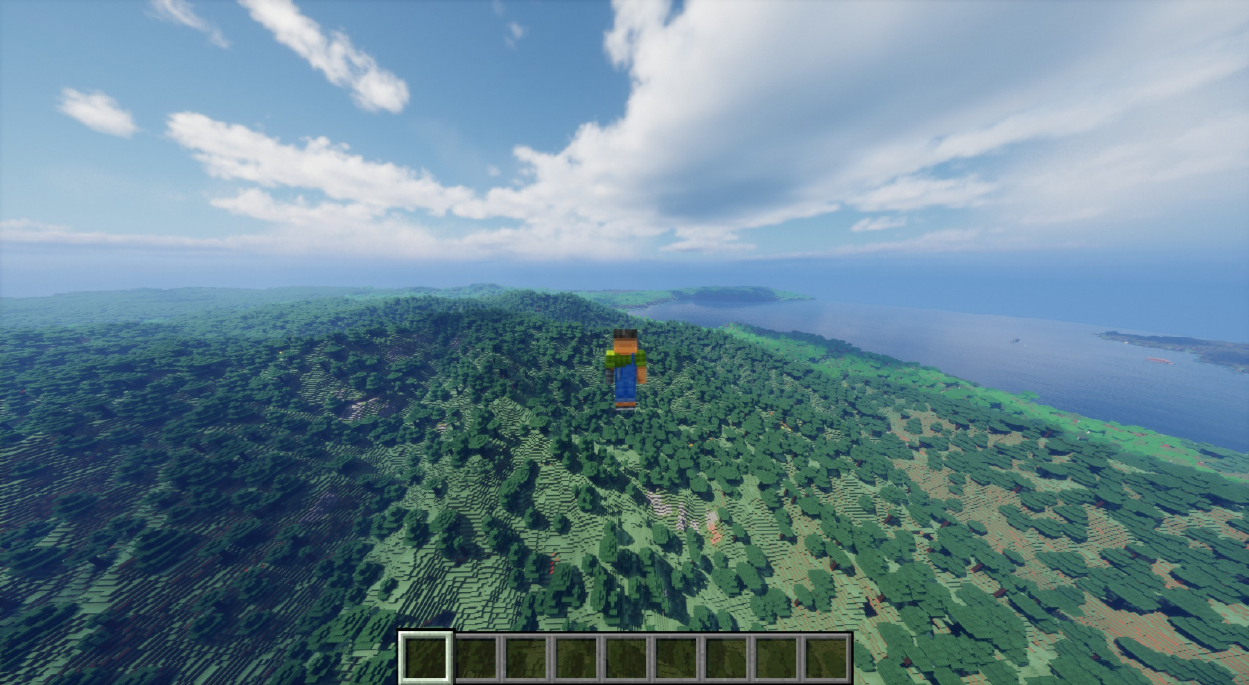}
    \caption*{(g) raise $+1000$\,m, aerial}\end{subfigure}\hfill
  \begin{subfigure}[t]{0.29\linewidth}\centering
    \includegraphics[width=\linewidth]{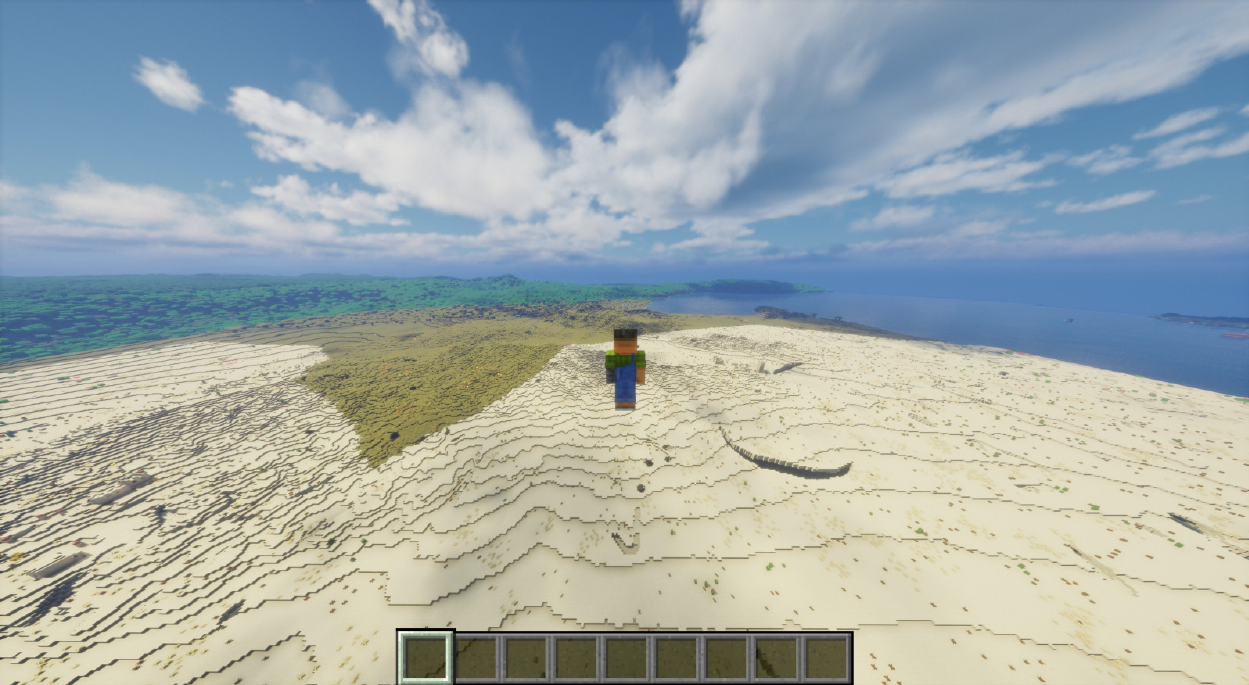}
    \caption*{(h) desert, aerial}\end{subfigure}\hfill
  \begin{subfigure}[t]{0.29\linewidth}\centering
    \includegraphics[width=\linewidth]{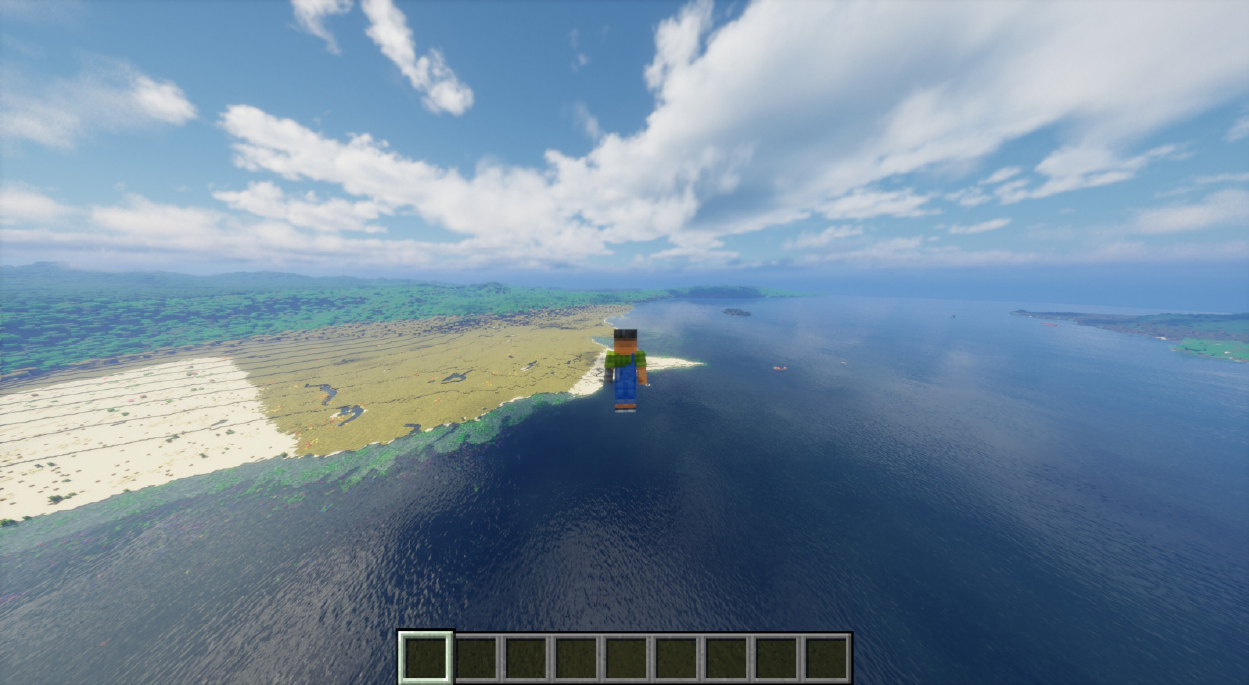}
    \caption*{(i) ordered edits, aerial}\end{subfigure}\\[3pt]
\begin{subfigure}[t]{0.29\linewidth}\centering
    \includegraphics[width=\linewidth]{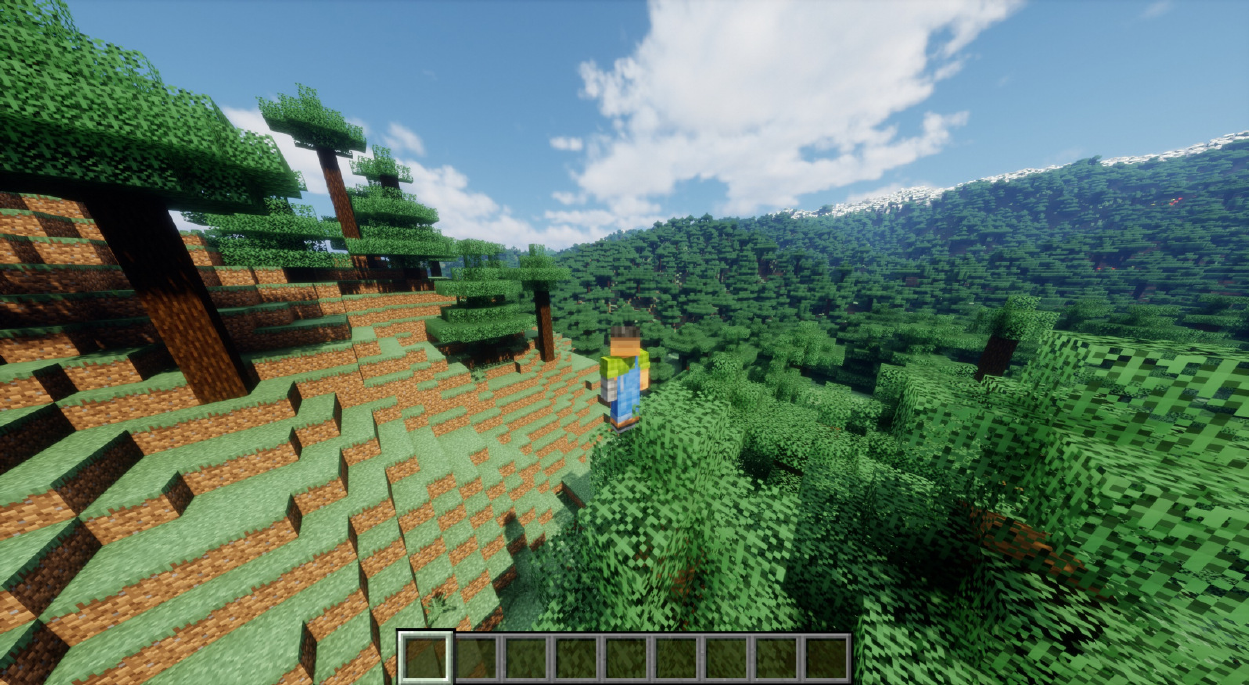}
    \caption*{(j) raise $+1000$\,m, ground}\end{subfigure}\hfill
  \begin{subfigure}[t]{0.29\linewidth}\centering
    \includegraphics[width=\linewidth]{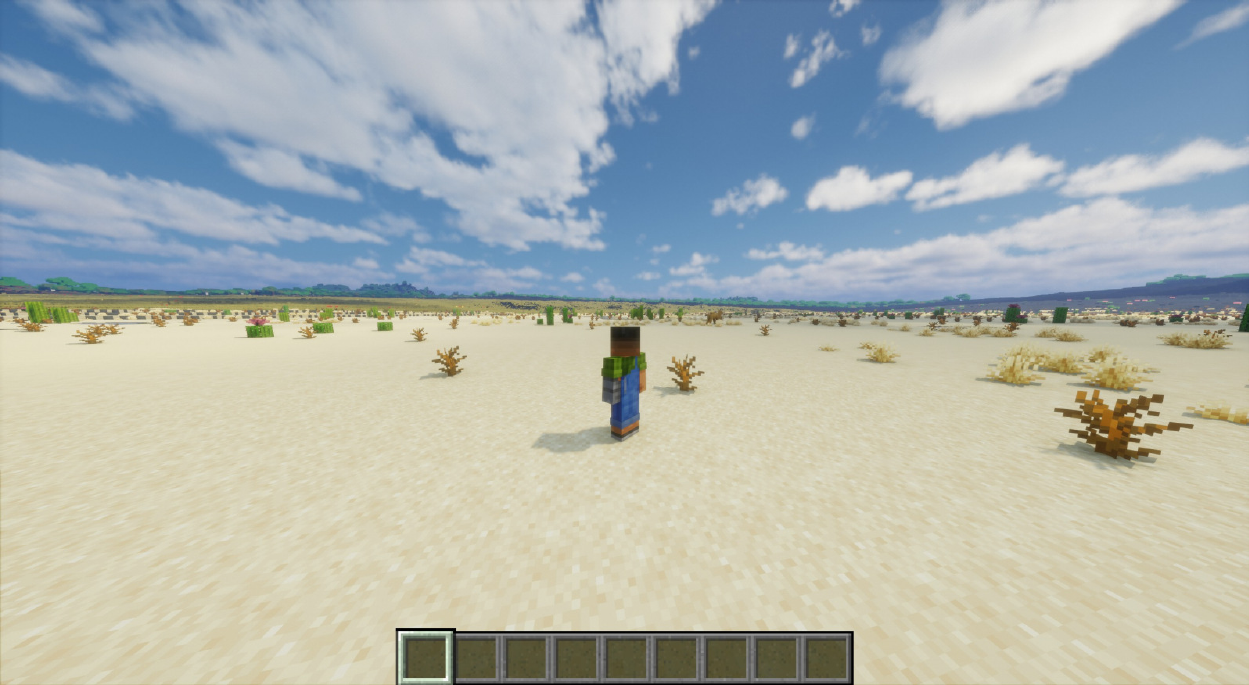}
    \caption*{(k) desert, ground}\end{subfigure}\hfill
  \begin{subfigure}[t]{0.29\linewidth}\centering
    \includegraphics[width=\linewidth]{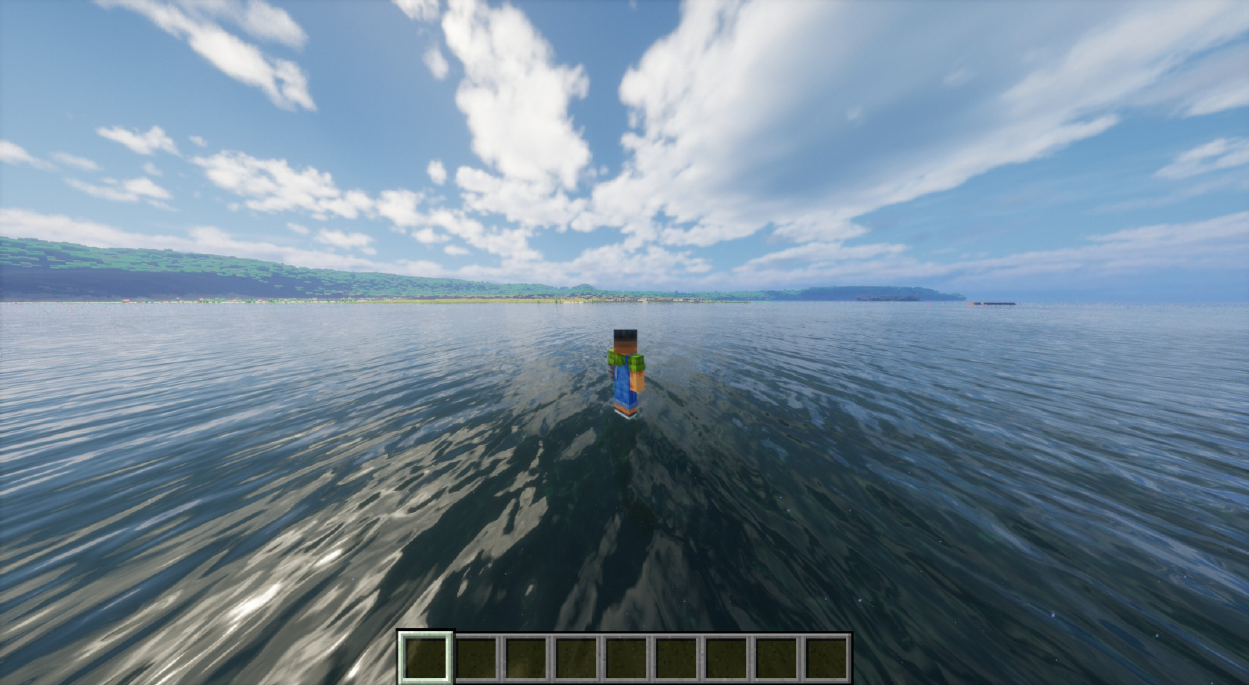}
    \caption*{(l) ordered edits, ground}\end{subfigure}
  \caption{The six worlds for open-world agent exploration: Aerial and ground-level third-person views of the Voyager agent near the shared spawn. All worlds use seed 42 and differ only in their edits.}
  \label{fig:voyager-worlds}
\end{figure*}

\begin{figure*}[p]
  \centering
  \begin{minipage}[t]{0.42\textwidth}
    \centering
    \includegraphics[width=\linewidth]{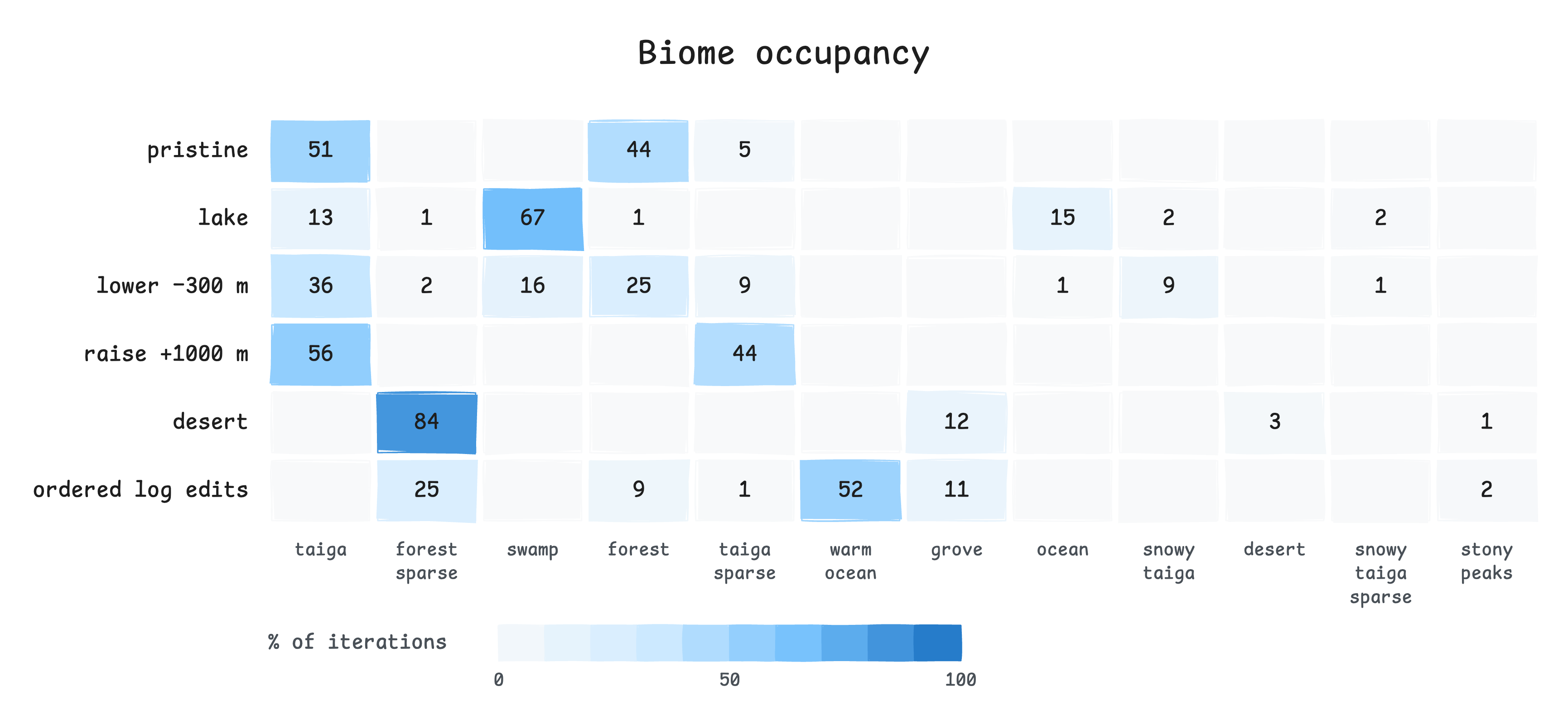}
    \caption{\textbf{Biomes the agent occupies.} Percentage of iterations the agent spends in each biome, per world, over all three trials.}
    \label{fig:voyager-biomes}
  \end{minipage}\hfill
  \begin{minipage}[t]{0.42\textwidth}
    \centering
    \includegraphics[width=\linewidth]{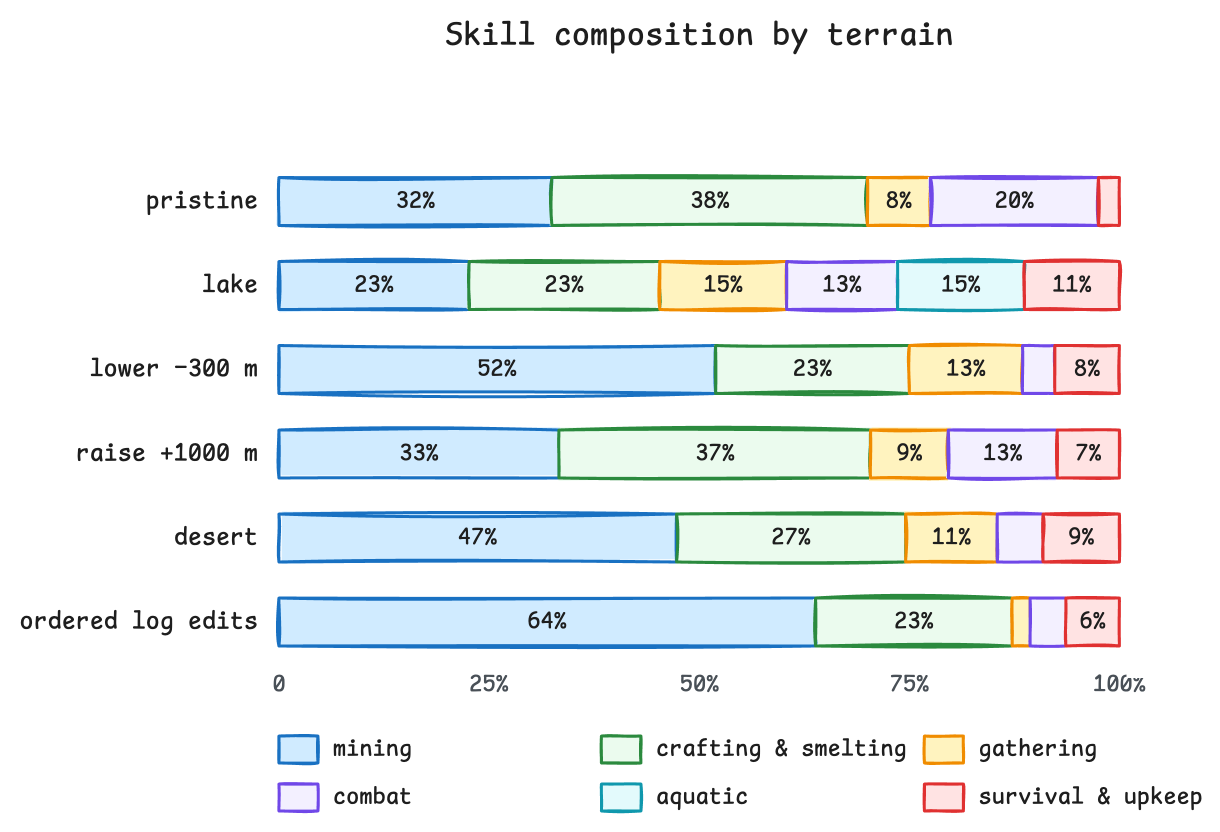}
    \caption{Skills the agent learns: Share of learned skills in each category, per world; $n$ is the number of skills.}
    \label{fig:voyager-skills}
  \end{minipage}
\end{figure*}

\subsection{Editing during play}
\label{sec:appendix-ingame}
Players can edit the world while playing by typing a request into the chat box, for example \texttt{!edit create a lake 100 m deep, radius 25 km} as seen in Figure \ref{fig:mc_ingame_edit}. The mod intercepts messages that begin with \texttt{!edit}, so they are not broadcast as chat, and sends the text to the server's \texttt{POST /nl\_edit} together with the player's position, converted from blocks to world kilometres, as the edit centre. The server interprets the request and language model extracts only what the request states. Requests are processed one at a time, so each is resolved against the log produced by the previous one. We add a chunk rewriter to the agent that updates already generated chunks inside the returned footprint in place, as players come within range of them: for each column it moves the natural surface to the new height, leaves player-placed blocks untouched, and replants vegetation where the biome has changed, working outward from the player at six chunks per tick, making the edits gradual.

\section{Evaluation}
\label{sec:appendix-agent-eval}

\subsection{Agent setup}
\label{sec:appendix-agent-setup}
The six worlds share seed 42 and spawn coordinates $(3109,88,2569)$. Each condition has three 160-iteration trials with initially empty inventories and skill libraries. GPT-4.1 performs curriculum generation, code generation, and verification; GPT-4.1-mini produces skill descriptions and answers curriculum questions. Skill descriptions are embedded with \texttt{text-embedding-ada-002}. An iteration includes task selection, program generation, execution, and verification. Skill families merge programs for the same action and target that differ only in quantity, version suffix, or naming (Section~\ref{sec:metrics}).

\section{Results}
\label{sec:appendix-agent-results}

\subsection{Sequential world examples}
\label{sec:appendix-mc-sequence}
Figure~\ref{fig:engine-edits} follows four sites across three states of one growing edit log: the pristine world, six initial edits, and six refinements. The fixed views show geometric and climate edits in the game environment.

\subsection{Open-ended exploration}
\label{sec:appendix-exploration}
Different edits change different aspects of the agent's behaviour (Table~\ref{tab:voyager}). Four of the five edits increase the number of distinct skills, most strongly the lake (30.7 to 45.3) and the 300\,m lowering (44.3). Every edit increases the maximum distance from spawn, from 4.2\,km in the unedited world to up to 21.4\,km with the ordered edits. All four single-edit worlds reach iron tools 39--48\% sooner than the unedited world, and diamond tools are reached only in edited worlds. Figure~\ref{fig:voyager-worlds} shows the agent at the spawn in each world generated.

\subsection{Biome distribution in edited worlds}
\label{sec:appendix-biomes}
Edits change which biomes the agent spends its time in (Figure~\ref{fig:voyager-biomes}). In the unedited world the agent stays almost entirely in taiga (51\% of iterations) and forest (44\%). The lake converts most of the area into swamp (67\%) and ocean (15\%). The 300\,m lowering mixes taiga, forest, and swamp, and the raise keeps the agent in taiga while shifting it toward sparse taiga (44\%). The desert edit replaces closed woodland with sparse forest (84\%) and grove, and the ordered edits leave the agent mostly in warm ocean (52\%). Each edit therefore changes not only the shape of the terrain but also the vegetation the agent encounters.

\subsection{Skill distribution}
\label{sec:appendix-skills}
Figure~\ref{fig:voyager-skills} shows the share of learned skills by category. In the unedited world, crafting and smelting (38\%) and mining (32\%) lead with 20\% combat. Mining rises to 52\% with the 300\,m lowering, 47\% in the desert, and 64\% with the ordered edits. The lake is the only world with the aquatic skills (15\%), and the raise stays close to the unedited mix (33\% mining, 37\% crafting and smelting).

\subsection{Skill-library transfer}
\label{sec:appendix-transfer}
The transfer study gives the agent a golden-sword goal, an empty inventory, and either a pristine-world or ordered-edit skill library, with a fifty-iteration budget. Both libraries succeed in all three trials (Table~\ref{tab:transfer}). Mean goal-reaching iterations are 27.7 and 18.3, respectively.

\FloatBarrier
 
\end{document}